\documentclass{article}
\usepackage{spconf,amsmath,amssymb,graphicx,hyperref,booktabs}

\title{Finite-Corpus Bias in Extrapolated Fréchet Audio Distance}
\name{Aris J. Aristorenas}
\address{Stanford University, USA\\
aaris824@stanford.edu}

\begin{document}
\ninept
\maketitle
\begin{abstract}
Fr\'echet Audio Distance (FAD) uses finite collections of audio embeddings, and FAD$_\infty$ extrapolates scores to reduce sample-size bias. However, resampling embeddings from a fixed corpus does not supply additional independent recordings, and multiple embeddings from the same recording may be dependent. Using controlled synthetic data and real ESC-50 embeddings with known population targets, we show that frame-level FAD$_\infty$ retains substantial finite-corpus bias, even when repeated resampling improves the extrapolation fit. On ESC-50 embeddings, recording-level bootstrap correction reduces RMSE from $0.7740$ for FAD$_\infty$ to $0.2670$ at $K=128$ recordings, with similar gains at larger budgets. We further show that estimation accuracy varies substantially with recording allocation at a fixed embedding count. Although recording-level correction reduces estimation error, it does not consistently improve close FAD rankings. These results support accounting for recording structure when correcting finite-corpus FAD estimates and interpreting comparisons across recording budgets.
\end{abstract}
%

\section{Introduction}
\label{sec:intro}

Fr\'echet Audio Distance (FAD) is widely used to evaluate generated audio by comparing distributions of embeddings extracted from reference and evaluation audio \cite{kilgour2018fr,ghosal2023text,xue2024auffusion,huang2023make,he2025ritta}. In practice, these distributions are estimated from finite collections of recordings, with each recording often contributing multiple embedding vectors \cite{kilgour2018fr}. The number of observed embeddings can therefore greatly exceed the number of independent recordings from which they originate \cite{huang2023noise2music,gui2024adapting}. FAD$_\infty$ addresses sample-size bias through extrapolation \cite{gui2024adapting}, but increasing the number of embeddings resampled from a fixed corpus does not supply additional independent recordings.

We study how accurately frame-level FAD$_\infty$ estimates population FAD when the available corpus contains a finite number of recordings. We first use controlled embedding distributions with known population FAD to isolate the effect of within-recording dependence, then repeat the analysis using real ESC-50 embeddings with a fixed finite-population target. We further separate recording count from total embedding count and examine whether estimation errors alter pairwise FAD rankings under equal and unequal recording budgets.

Across these settings, we compare ordinary FAD, FAD$_\infty$ extrapolation, and bootstrap corrections performed at either the embedding or recording level. Our results show that substantial finite-corpus bias remains in FAD$_\infty$, even when repeated resampling improves the extrapolation fit. At a fixed embedding count, estimation accuracy also varies substantially with recording allocation. Applying bootstrap bias correction at the recording level reduces estimation error in the dependent settings, but does not consistently improve close rankings. These findings characterize residual error in the tested FAD$_\infty$ procedure, demonstrate the importance of recording allocation, and establish both the benefits and limitations of recording-level correction.

\textbf{Related Works.} Heusel et al. introduced the Fr\'echet Inception Distance (FID) for evaluating generated images \cite{heusel2017gans}. Gui et al. introduced FAD$_\infty$, adapting the FID$_\infty$ extrapolation approach to reduce sample-size bias in FAD by fitting scores over multiple subsample sizes and extrapolating to infinite sample size \cite{gui2024adapting}. Chong and Forsyth showed that FID exhibits model-dependent finite-sample bias and proposed FID$_\infty$, which extrapolates scores to infinite sample size to obtain an effectively unbiased estimate \cite{chong2020effectively}. Lucic et al. examined the bias and variance of finite-sample FID estimates \cite{lucic2018gans}, while Bi\'nkowski et al. demonstrated that finite-sample estimation can reverse FID rankings even when sample sizes are equal \cite{binkowski2018demystifying}. Rippl et al. derived asymptotic distributions for empirical Gaussian Wasserstein distance estimators under independent sampling \cite{rippl2016limit}. FAD has been adopted as an objective evaluation metric across a range of text-to-music and text-to-audio generation systems \cite{huang2023noise2music,copet2023simple,liu2023audioldm,agostinelli2023musiclm,kreuk2022audiogen}. However, the FAD$_\infty$ procedure operates at the embedding level and does not explicitly account for dependence among multiple embeddings extracted from the same recording \cite{gui2024adapting}. For clustered data, Field and Welsh examined bootstrap procedures that account for dependence by resampling entire groups of observations \cite{field2007bootstrapping}. Chung et al. proposed Kernel Audio Distance (KAD), a Maximum Mean Discrepancy (MMD)-based alternative to FAD designed to avoid Gaussian assumptions and finite-sample bias while improving sample efficiency \cite{chung2025kad}. Bi\'nkowski et al. introduced Kernel Inception Distance (KID), an MMD-based alternative to FID \cite{binkowski2018demystifying}. Related work has also explored KID and other MMD-based distribution distances for audio and music evaluation \cite{nistal2021comparing,nistal2024diff,novack2025presto}. However, these approaches do not explicitly study how dependence among multiple embeddings from the same recording affects finite-sample estimation, or whether recording count rather than embedding count should define the effective sampling unit.

\section{Methods}
\label{sec:methods}

\textbf{Controlled dependence model.}
We first consider a controlled setting where the true population FAD is known analytically, using a random-effects model for within-recording dependence \cite{field2007bootstrapping}. Let $K$ denote the number of recordings, $T$ the number of embeddings extracted per recording, and $d$ the embedding dimension. For recording $k$ and embedding $t$, we generate
$\mathbf{x}_{k,t}=\boldsymbol{\delta}+s\left(\sqrt{\rho}\,\mathbf{u}_k+\sqrt{1-\rho}\,\boldsymbol{\epsilon}_{k,t}\right)$,
where $\mathbf{u}_k,\boldsymbol{\epsilon}_{k,t}\sim\mathcal{N}(\mathbf{0},I_d)$ are independent, $\boldsymbol{\delta}\in\mathbb{R}^d$ controls a mean shift, $s>0$ controls scale, and $\rho\in[0,1)$ controls dependence between embeddings from the same recording. When $\rho=0$, embeddings are independent. For $\rho>0$, embeddings from the same recording are correlated through the shared latent term $\mathbf{u}_k$; in our dependent setting, we use $\rho=0.75$.

The reference distribution is fixed as $\mathcal{N}(\mathbf{0},I_d)$, while the evaluation distribution has mean $\boldsymbol{\delta}$ and covariance $s^2I_d$. This gives a population FAD of $D_{\mathrm{true}}=\|\boldsymbol{\delta}\|_2^2+d(s-1)^2$. We evaluate three cases: a null setting with $\boldsymbol{\delta}=\mathbf{0}$ and $s=1$, a mean-shift setting with $\boldsymbol{\delta}\neq\mathbf{0}$ and $s=1$, and a scale-shift setting with $\boldsymbol{\delta}=\mathbf{0}$ and $s\neq1$. We use $\boldsymbol{\delta}=(0.5,0,\ldots,0)$ for the mean-shift case and $s=1.2$ for the scale-shift case. Each case is evaluated under independent embeddings $(\rho=0)$ and strong within-recording dependence $(\rho=0.75)$. For every configuration, finite samples are used to estimate FAD using the four estimators described next. Appendix~\ref{app:dependence} provides the mathematical derivations of the properties of this model and its population FAD.

\textbf{FAD estimators.} Let $\mathcal{R}$ and $\mathcal{X}$ denote the reference and evaluation embedding sets, with empirical means $\boldsymbol{\mu}_{r}$ and $\boldsymbol{\mu}_{x}$ and covariance matrices $\Sigma_{r}$ and $\Sigma_{x}$. The Fr\'echet Audio Distance is based on the Fr\'echet distance between multivariate normal distributions \cite{dowson1982frechet,kilgour2018fr} and is given by
\begin{align}
D(\mathcal{R},\mathcal{X})=
\|\boldsymbol{\mu}_{r}-\boldsymbol{\mu}_{x}\|_2^2+
\mathrm{Tr}\left(
\Sigma_{r}+\Sigma_{x}
-2(\Sigma_{r}\Sigma_{x})^{1/2}
\right).
\end{align}
The reference statistics remain fixed for all estimators. The ordinary estimator $\widehat{D}_{\mathrm{FAD}}$ uses the empirical mean and covariance of all available evaluation embeddings.

For \textbf{FAD$_\infty$}, following the extrapolation approach in \cite{chong2020effectively,gui2024adapting}, we sample individual embeddings with replacement from $\mathcal{X}$ at 25 sizes $n_j$ obtained by converting linearly spaced values from $500$ through $N$ to integers, where $N$ is the available embedding count. The main experiments use one resample per size. We fit
$\widehat{D}(n_j)=\beta_0+\beta_1/n_j+\epsilon_j$
by ordinary least squares and take
$\widehat{D}_{\infty}=\hat{\beta}_0$, corresponding to $1/n\rightarrow0$. This procedure extrapolates the resampled embedding count while the observed recording corpus remains fixed. Appendix~\ref{app:extrapolation} examines the limiting behaviour of this procedure and its implications for finite-corpus bias.

Let $\mathcal{X}^{*(b)}_{\mathrm{frame}}$ denote bootstrap replicate $b$, formed by sampling $N$ individual embeddings with replacement from $\mathcal{X}$. Let $\mathcal{X}^{*(b)}_{\mathrm{rec}}$ instead be formed by sampling $K$ recording groups with replacement from the $K$ observed groups and retaining all embeddings in each selected group. Both schemes use $B=100$ replicates and the bias correction defined below. Recording-level resampling preserves the grouping of embeddings within each recording, following the cluster bootstrap approach described in \cite{field2007bootstrapping}. Corrected and extrapolated estimates are not clipped to zero.

\textbf{Bootstrap bias correction.}
For either bootstrap scheme, let $D_{\mathrm{sample}}$ denote the FAD computed from the observed sample and $D_{\mathrm{emp}}$ the FAD obtained by treating that same sample as an empirical population, using covariance denominator $N$. Thus, $D_{\mathrm{emp}}$ is computed from the available observations and does not require the known benchmark target. Let $D_{\mathrm{boot}}^{(b)}$ denote the FAD from bootstrap replicate $b$. Following the bootstrap approach to bias estimation \cite{efron1992bootstrap}, we use
\begin{align}
\widehat{D}_{\mathrm{BC}}
=
D_{\mathrm{sample}}
+
D_{\mathrm{emp}}
-
\frac{1}{B}\sum_{b=1}^{B}D_{\mathrm{boot}}^{(b)}.
\end{align}
For the real-audio experiments, $D_{\mathrm{sample}}$ and $D_{\mathrm{boot}}^{(b)}$ use evaluation covariance denominator $N-1$. The primary synthetic experiments use denominator $N$ throughout, so the correction reduces to $2D_{\mathrm{sample}}-\frac{1}{B}\sum_b D_{\mathrm{boot}}^{(b)}$. Reference statistics remain unchanged. Appendix~\ref{app:bootstrap} provides the derivation of the bias correction equation and examines the properties of the two bootstrap resampling schemes.

\textbf{Real-audio finite-sample benchmark.} We next evaluate the same estimators using real audio embeddings from ESC-50 \cite{piczak2015esc}. Before splitting, we retain one recording per source identifier, keeping the lexicographically first filename. Folds 1--2 form the fixed reference population $\mathcal{R}$, while folds 3--5 form the evaluation population $\mathcal{E}$, with no shared sources. Each recording is mapped using the pretrained VGGish audio encoder \cite{hershey2017cnn} to $T=5$ embeddings $\mathbf{x}_{k,t}\in\mathbb{R}^{128}$, without PCA or quantization.

We calculate the finite-population target $D_{\mathrm{true}}=\mathrm{FAD}(\mathcal{R},\mathcal{E})$ directly from the complete populations, using population covariance denominators. This target is not extrapolated. For each trial, $K$ recordings are sampled with replacement from $\mathcal{E}$ and all $T$ embeddings from each selected recording are retained, giving $N=KT$ evaluation embeddings. Thus, $K$ counts recording draws, which may include repeated recordings. All four estimators use the same sampled data. The reference remains fixed across trials, so the benchmark measures evaluation-sampling error conditional on that reference.

\textbf{Recording count versus embedding count.} We next separate the effects of recording count and embedding count on finite-sample FAD estimation. Let $K$ denote the number of recording draws and $T$ the number of embeddings retained per draw, giving $N=KT$ evaluation embeddings.

We first fix the total embedding budget $N$ and vary $(K,T)$ while maintaining $KT=N$. This tests whether embedding count alone adequately characterizes estimation accuracy. We then fix $K$ and increase $T$ to measure the benefit of retaining additional embeddings from the sampled recordings.

Recordings are drawn with replacement from $\mathcal{E}$. For each draw, we randomly permute its five embeddings and retain the first $T$, selecting without replacement within that draw. Within each trial, allocations share recording-draw prefixes and embedding permutations to support paired comparisons. This preserves the marginal embedding distribution and the same finite-population target across allocations. All four estimators use the resulting samples.

Under the synthetic dependence model, using the covariance structure of a random-effects model \cite{field2007bootstrapping}, the covariance of the embedding mean is
$\mathrm{Cov}(\bar{\mathbf{x}})=s^2[1+(T-1)\rho]I_d/(KT)$.
For fixed $N=KT$, increasing $T$ therefore increases mean-estimation variance when $\rho>0$. This motivates examining recording allocation, but does not directly specify the variance or RMSE of FAD. Appendix~\ref{app:allocation} examines the effects of recording and embedding counts on mean-estimation variance and the mean-related contribution to FAD bias.

\textbf{Finite-sample FAD ranking reliability.} Finite-sample estimation has previously been shown to affect FID rankings \cite{binkowski2018demystifying}. We finally examine how finite-sample estimation affects comparisons between evaluation populations. Let $\mathcal{E}_A$ and $\mathcal{E}_B$ denote two evaluation populations with population FADs $D_A$ and $D_B$ relative to the same fixed reference population $\mathcal{R}$. Their true FAD gap is defined as: $\Delta_{A,B}=D_B-D_A$. For finite samples drawn independently from the two populations, let $\widehat{D}_A$ and $\widehat{D}_B$ denote the corresponding FAD estimates under a given estimator. The estimated gap is $\widehat{\Delta}_{A,B}=\widehat{D}_B-\widehat{D}_A$, with gap error $e_{A,B}=\widehat{\Delta}_{A,B}-\Delta_{A,B}$. We treat $|\widehat{\Delta}_{A,B}|\leq\epsilon$ as a tie, with $\epsilon=10^{-10}$. A ranking reversal occurs when the estimated and true gaps have opposite signs, $\widehat{\Delta}_{A,B}\Delta_{A,B}<0$, and $|\widehat{\Delta}_{A,B}|>\epsilon$. Ranking failure is defined as either a reversal or a tie. We evaluate both equal and unequal recording budgets for the two populations. This allows us to test whether differences in finite-sample recording count can alter the estimated ordering even when the underlying population FADs are fixed. The four estimators are applied independently to each population sample before computing $\widehat{\Delta}_{A,B}$. Appendix~\ref{app:ranking} examines the conditions for ranking reversal and the relationship between FAD estimation accuracy and ranking reliability.

\textbf{Evaluation criteria.} We use $M=100$ trials for the main experiments and measure estimator error using bias and root mean squared error (RMSE). For estimator $\widehat{D}^{(i)}$ and known target $D_{\mathrm{true}}$, bias is $\mathrm{Bias}=\frac{1}{M}\sum_{i=1}^{M}(\widehat{D}^{(i)}-D_{\mathrm{true}})$ and RMSE is $\mathrm{RMSE}=\sqrt{\frac{1}{M}\sum_{i=1}^{M}(\widehat{D}^{(i)}-D_{\mathrm{true}})^2}$. Bias measures systematic deviation from the target, while RMSE also reflects variability across trials. Estimator comparisons are paired using the same sampled data. For population comparisons, we additionally report gap RMSE and ranking reversal rates, counting ties as ranking failures. Plotted intervals are 95\% Monte Carlo confidence intervals for bias and Wilson intervals \cite{wilson1927probable} for reversal rates; they describe uncertainty across repeated trials.

\section{Experiments \& Results}
\label{sec:experiments}

\begin{figure*}[t]
    \centering
    \includegraphics[width=0.79\textwidth]{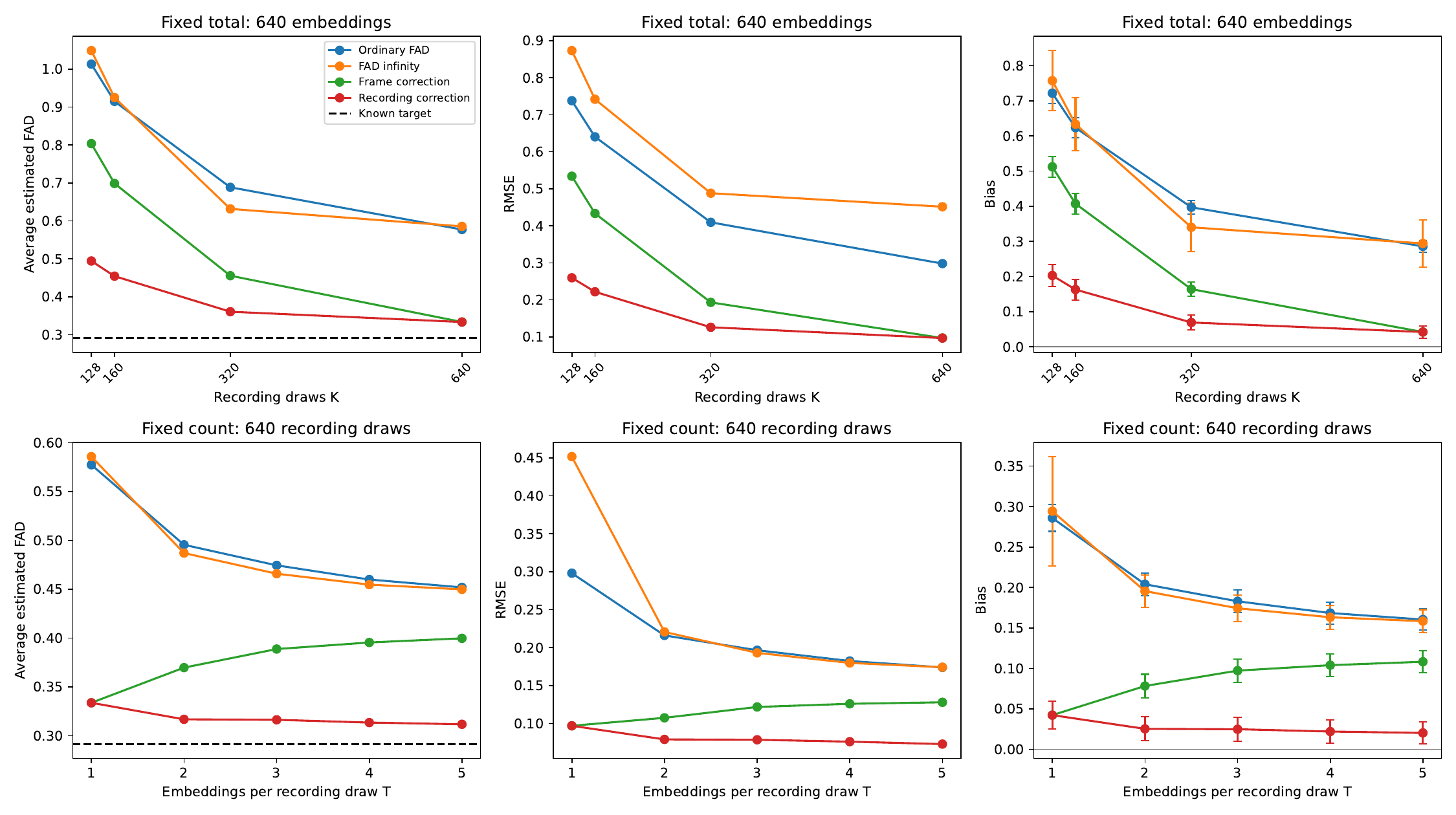}
    \caption{Effect of recording count and embedding count on finite-sample FAD estimation}
    \label{fig:recording_count}
\end{figure*}

\textbf{Effect of within-recording dependence.} We first evaluate the controlled Gaussian model with $d=8$, $T=20$, and $K\in\{32,64,128\}$ under independent embeddings $(\rho=0)$ and strong within-recording dependence $(\rho=0.75)$. Across the null, mean-shift, and scale-shift settings, frame and recording bootstrap corrections perform similarly when $\rho=0$, while ordinary FAD and FAD$_\infty$ retain finite-sample bias. Dependence substantially amplifies this error. Under $\rho=0.75$, recording bootstrap correction gives the lowest RMSE across all nine configurations. In the null setting with $K=64$, where the true FAD is zero, the mean FAD$_\infty$ estimate is $0.2532$, compared with $0.0102$ after recording correction. RMSE is $0.2574$ for ordinary FAD, $0.2614$ for FAD$_\infty$, $0.2386$ for frame correction, and $0.0628$ for recording correction. Thus, frame-level extrapolation retains substantial finite-corpus bias, and accounting for recording structure reduces the error under dependence. The covariance-denominator sensitivity check preserves this pattern in the tested settings.

\textbf{Real-audio validation.} We next examine residual finite-corpus error using real audio. After source deduplication, ESC-50 folds 1--2 provide 613 reference recordings and folds 3--5 provide 911 evaluation recordings. Each recording produces five 128-dimensional VGGish embeddings. The full evaluation population gives $D_{\mathrm{true}}=0.291479$. Using the design effect for clustered observations \cite{gabler1999model}, we obtain an empirical mean-variance design effect of $3.59$, indicating that within-recording dependence increases the total variance of the estimated embedding mean relative to independent embedding draws. Appendix~\ref{app:effective-sample-size} describes the calculation of this quantity.

Over 100 trials, recording bootstrap correction gives the lowest RMSE for every recording budget. At $K=128$, RMSE is $0.7391$ for ordinary FAD, $0.7740$ for FAD$_\infty$, $0.5379$ for frame correction, and $0.2670$ for recording correction. At $K=512$, the corresponding values decrease to $0.2199$, $0.2280$, $0.1607$, and $0.0918$. Substantial bias remains in FAD$_\infty$: at $K=512$, its mean estimate is $0.50279$, compared with the target of $0.29148$, giving a bias of $0.21131$. Recording correction reduces the mean estimate to $0.33017$ and the bias to $0.03869$, but does not eliminate it.

To assess whether noisy extrapolation explains the remaining error, we repeat the FAD$_\infty$ calculation at $K=256$ over 20 trials, increasing resamples per fitting size from one to 20. Mean regression $R^2$ increases from $0.248$ to $0.871$, while RMSE decreases only from $0.4288$ to $0.4196$. The mean estimate remains well above the target, changing from $0.6954$ to $0.6903$. Thus, a smoother extrapolation fit does not resolve the finite-corpus bias in this setting. These results extend the evidence of residual FAD$_\infty$ bias to real audio embeddings and show that recording-level correction substantially reduces estimation error. Table~\ref{tab:exp2-results} summarizes the RMSE across recording budgets.

\begin{table}[h]
  \caption{RMSE of finite-sample FAD estimators on the real-audio benchmark. Lower is better. Recording bootstrap correction achieves the lowest RMSE at every recording budget.}
  \label{tab:exp2-results}
  \centering
  \begin{tabular}{lcccc}
    \toprule
    $K$ & Ordinary FAD & FAD$_\infty$ & Frame BC & Recording BC \\
    \midrule
    128 & $0.7391$ & $0.7740$ & $0.5379$ & $\mathbf{0.2670}$ \\
    256 & $0.4276$ & $0.4337$ & $0.3197$ & $\mathbf{0.1796}$ \\
    512 & $0.2199$ & $0.2280$ & $0.1607$ & $\mathbf{0.0918}$ \\
    \bottomrule
  \end{tabular}
\end{table}

\textbf{Recording allocation affects estimation accuracy.} We next hold the total number of embeddings fixed at $N=640$ and compare allocations $(K,T)\in\{(128,5),(160,4),(320,2),(640,1)\}$. Despite identical $N$, RMSE decreases for all four estimators as the number of recording draws increases. For recording bootstrap correction, RMSE relative to the $(128,5)$ allocation decreases to $0.854$, $0.485$, and $0.373$ for $(160,4)$, $(320,2)$, and $(640,1)$, respectively. FAD$_\infty$ also remains sensitive to recording allocation, with RMSE decreasing from $0.8732$ to $0.4516$ between the endpoint allocations.

We then fix $K=640$ and increase $T$ from one to five. Recording bootstrap RMSE decreases to $0.751$ of its $T=1$ value at $T=5$, showing that additional embeddings from existing recordings still improve estimation. Frame bootstrap correction instead becomes less accurate, reaching an RMSE ratio of $1.320$ at $T=5$. At $T=1$, the two resampling schemes are equivalent, and we use the same bootstrap replicate scores for both corrections. Consequently, the corrected estimates coincide exactly. Together, these results show that embedding count alone does not adequately characterize finite-corpus FAD accuracy. Recording allocation affects the error retained by FAD$_\infty$ and the benefit of bootstrap correction, while additional within-recording embeddings can still provide useful information. Figure~\ref{fig:recording_count} summarizes both comparisons.

\begin{figure*}[t]
    \centering
    \includegraphics[width=0.79\textwidth]{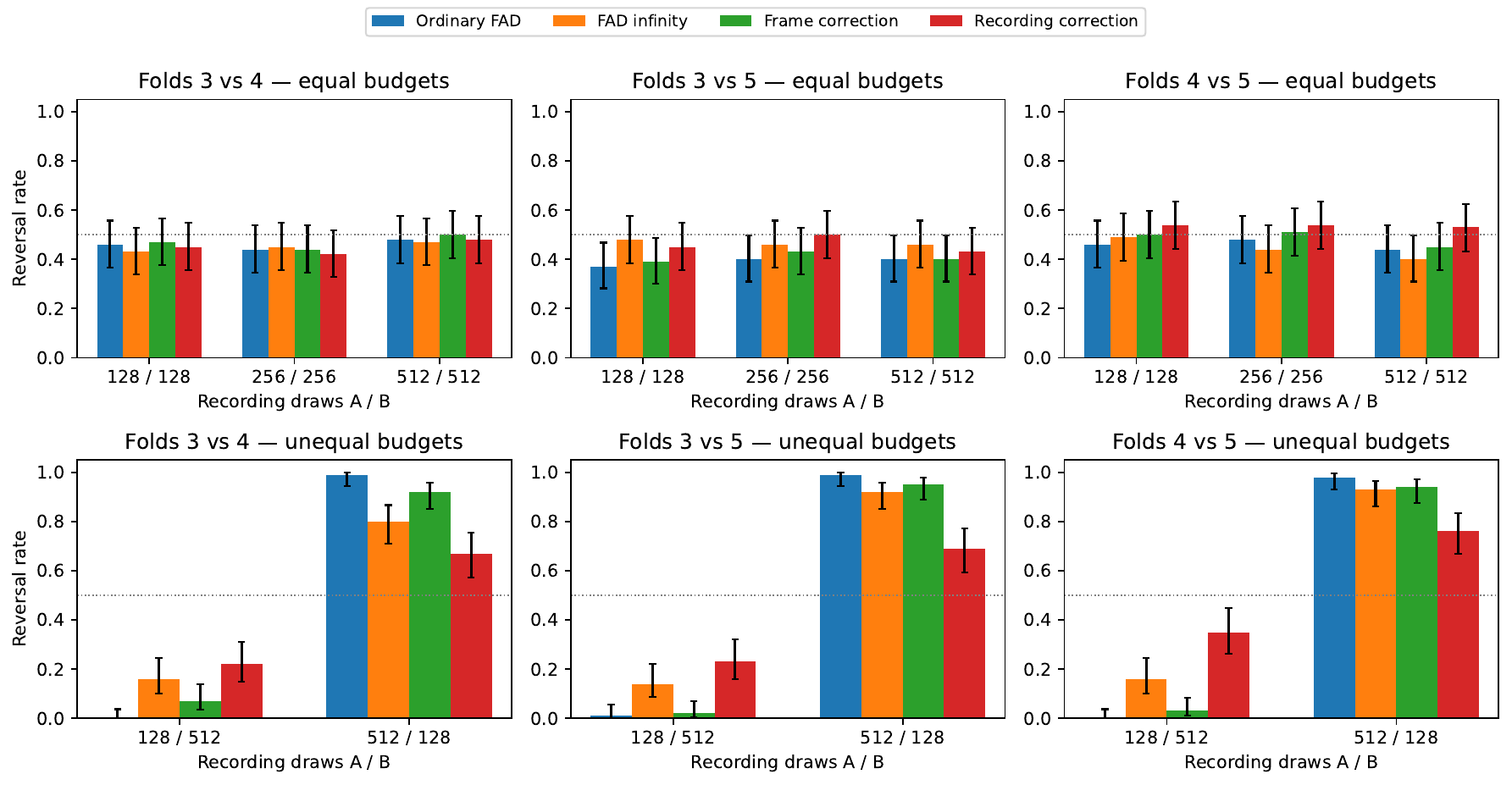}
    \caption{Ranking reversal rates under equal and unequal recording budgets}
    \label{fig:ranking_reversal}
\end{figure*}

\textbf{Close FAD rankings are sample-size sensitive.} Motivated by the finite-sample FID ranking reversals demonstrated in \cite{binkowski2018demystifying}, we evaluate pairwise comparisons among three held-out ESC-50 populations with population FADs $D_3=0.51130$, $D_4=0.50487$, and $D_5=0.49554$, giving the true ordering $D_5<D_4<D_3$. These gaps range from approximately $0.0064$ to $0.0158$, providing a stress test for finite-sample rankings. Under equal recording budgets, reversal rates remain high for all estimators, frequently between $40\%$ and $50\%$, and recording correction does not consistently improve ranking accuracy.

Unequal recording budgets can reverse the direction of bias in the estimated FAD gap. For the $3$ versus $4$ comparison, ordinary FAD produces $0\%$ reversals with budgets $(128,512)$ and $99\%$ with $(512,128)$. Recording correction changes these rates to $22\%$ and $67\%$, respectively. It therefore reduces the asymmetry while worsening ranking accuracy in the first allocation and improving it in the second. Across all six unequal-budget comparisons, recording correction reduces gap RMSE by approximately $44$--$51\%$ relative to ordinary FAD. It also gives the lowest individual-score RMSE for every evaluated population and budget. These improvements do not guarantee a lower probability of ranking reversal: reducing estimation error can remove bias that happened to favor the correct ordering. Figure~\ref{fig:ranking_reversal} shows both the instability of close rankings under equal budgets and their sensitivity to unequal recording counts.

\section{Discussion}

The central finding of this work is that frame-level FAD$_\infty$ can retain substantial bias relative to the population target when computed from a finite recording corpus. Extrapolation varies the number of embeddings resampled from the observed corpus, while the recordings supplying those embeddings remain fixed. It therefore does not reproduce the acquisition of additional independent recordings. The smoother-fit control reinforces this point: repeated resampling substantially improves the regression fit without resolving the error relative to the population target. A well-fitted extrapolation curve is therefore insufficient evidence that the resulting estimate accurately represents population FAD.


Recording-level correction applies bootstrap bias estimation to groups of embeddings that were sampled together, following the principles of cluster bootstrap resampling \cite{field2007bootstrapping}. Its benefit follows from preserving this observed grouping when resampling the corpus. In the dependent synthetic settings and the tested real-audio configurations with multiple embeddings per recording, it substantially reduces estimation error relative to frame-level correction. Residual bias remains after correction, and the results do not establish a universally unbiased estimator. Additional embeddings from existing recordings can still improve accuracy, but their number alone does not characterize the information available for estimation.

Previous studies have demonstrated that finite-sample bias can affect FID comparisons \cite{chong2020effectively,binkowski2018demystifying}. Our ranking experiment establishes a further limit. Lower individual-score RMSE does not guarantee more reliable ordering of closely matched populations. Unequal recording budgets can introduce gap bias large enough to dominate the true difference, and correction can remove bias that happened to favor the correct ordering. Recording correction reduces unequal-budget gap error in our comparisons, yet reversal rates remain substantial and sometimes increase. FAD evaluations should therefore report recording counts alongside embedding counts and, where possible, match recording budgets. Matching budgets reduces one source of distortion but does not establish that a small observed gap is reliable.

These findings are conditional on the tested sampling procedure and reference statistics. The real-audio experiments use one corpus and encoder, equal-duration recordings, and known finite-population targets; they do not measure uncertainty from sampling a new reference corpus or establish behavior for actual generator outputs. Extending the analysis to generated audio, additional encoders, and variable recording lengths would test how broadly the observed bias and correction benefits carry over to practical model evaluation.

\section{Conclusion}

Frame-level FAD$_\infty$ retains substantial finite-corpus bias in our controlled synthetic and real-audio evaluations, even when repeated resampling improves the extrapolation fit. Estimation accuracy also depends on recording allocation at a fixed embedding count. Recording-level bootstrap correction substantially reduces error in the dependent settings, but residual bias remains and improved score estimation does not guarantee more reliable close rankings. These findings support accounting for recording structure when correcting FAD estimates and interpreting comparisons across recording budgets.



\bibliographystyle{IEEEbib}
\bibliography{strings,refs}

\begin{thebibliography}{10}

\bibitem{kilgour2018fr}
Kevin Kilgour, Mauricio Zuluaga, Dominik Roblek, and Matthew Sharifi,
\newblock ``Fr{\'e}chet audio distance: A metric for evaluating music
  enhancement algorithms,''
\newblock {\em arXiv preprint arXiv:1812.08466}, 2018.

\bibitem{ghosal2023text}
Deepanway Ghosal, Navonil Majumder, Ambuj Mehrish, and Soujanya Poria,
\newblock ``Text-to-audio generation using instruction guided latent diffusion
  model,''
\newblock in {\em Proceedings of the 31st ACM international conference on
  multimedia}, 2023, pp. 3590--3598.

\bibitem{xue2024auffusion}
Jinlong Xue, Yayue Deng, Yingming Gao, and Ya~Li,
\newblock ``Auffusion: Leveraging the power of diffusion and large language
  models for text-to-audio generation,''
\newblock {\em IEEE/ACM Transactions on Audio, Speech, and Language
  Processing}, vol. 32, pp. 4700--4712, 2024.

\bibitem{huang2023make}
Rongjie Huang, Jiawei Huang, Dongchao Yang, Yi~Ren, Luping Liu, Mingze Li,
  Zhenhui Ye, Jinglin Liu, Xiang Yin, and Zhou Zhao,
\newblock ``Make-an-audio: Text-to-audio generation with prompt-enhanced
  diffusion models,''
\newblock in {\em International conference on machine learning}. PMLR, 2023,
  pp. 13916--13932.

\bibitem{he2025ritta}
Yuhang He, Yash Jain, Xubo Liu, Andrew Markham, and Vibhav Vineet,
\newblock ``Ritta: Modeling event relations in text-to-audio generation,''
\newblock in {\em Proceedings of the 2025 Conference on Empirical Methods in
  Natural Language Processing}, 2025, pp. 3497--3511.

\bibitem{huang2023noise2music}
Qingqing Huang, Daniel~S Park, Tao Wang, Timo~I Denk, Andy Ly, Nanxin Chen,
  Zhengdong Zhang, Zhishuai Zhang, Jiahui Yu, Christian Frank, et~al.,
\newblock ``Noise2music: Text-conditioned music generation with diffusion
  models,''
\newblock {\em arXiv preprint arXiv:2302.03917}, 2023.

\bibitem{gui2024adapting}
Azalea Gui, Hannes Gamper, Sebastian Braun, and Dimitra Emmanouilidou,
\newblock ``Adapting frechet audio distance for generative music evaluation,''
\newblock in {\em ICASSP 2024-2024 IEEE international conference on acoustics,
  speech and signal processing (ICASSP)}. IEEE, 2024, pp. 1331--1335.

\bibitem{heusel2017gans}
Martin Heusel, Hubert Ramsauer, Thomas Unterthiner, Bernhard Nessler, and Sepp
  Hochreiter,
\newblock ``Gans trained by a two time-scale update rule converge to a local
  nash equilibrium,''
\newblock {\em Advances in neural information processing systems}, vol. 30,
  2017.

\bibitem{chong2020effectively}
Min~Jin Chong and David Forsyth,
\newblock ``Effectively unbiased fid and inception score and where to find
  them,''
\newblock in {\em 2020 IEEE/CVF Conference on Computer Vision and Pattern
  Recognition (CVPR)}. IEEE, 2020, pp. 6069--6078.

\bibitem{lucic2018gans}
Mario Lucic, Karol Kurach, Marcin Michalski, Sylvain Gelly, and Olivier
  Bousquet,
\newblock ``Are gans created equal? a large-scale study,''
\newblock {\em Advances in neural information processing systems}, vol. 31,
  2018.

\bibitem{binkowski2018demystifying}
Miko{\l}aj Bi{\'n}kowski, Danica~J Sutherland, Michael Arbel, and Arthur
  Gretton,
\newblock ``Demystifying mmd gans,''
\newblock {\em arXiv preprint arXiv:1801.01401}, 2018.

\bibitem{rippl2016limit}
Thomas Rippl, Axel Munk, and Anja Sturm,
\newblock ``Limit laws of the empirical wasserstein distance: Gaussian
  distributions,''
\newblock {\em Journal of Multivariate Analysis}, vol. 151, pp. 90--109, 2016.

\bibitem{copet2023simple}
Jade Copet, Felix Kreuk, Itai Gat, Tal Remez, David Kant, Gabriel Synnaeve,
  Yossi Adi, and Alexandre D{\'e}fossez,
\newblock ``Simple and controllable music generation,''
\newblock {\em Advances in neural information processing systems}, vol. 36, pp.
  47704--47720, 2023.

\bibitem{liu2023audioldm}
Haohe Liu, Zehua Chen, Yi~Yuan, Xinhao Mei, Xubo Liu, Danilo Mandic, Wenwu
  Wang, and Mark~D Plumbley,
\newblock ``Audioldm: Text-to-audio generation with latent diffusion models,''
\newblock {\em arXiv preprint arXiv:2301.12503}, 2023.

\bibitem{agostinelli2023musiclm}
Andrea Agostinelli, Timo~I. Denk, Zal{\'a}n Borsos, Jesse Engel, Mauro
  Verzetti, Antoine Caillon, Qingqing Huang, Aren Jansen, Adam Roberts, Marco
  Tagliasacchi, Matt Sharifi, Neil Zeghidour, and Christian Frank,
\newblock ``{MusicLM}: Generating music from text,''
\newblock {\em arXiv preprint arXiv:2301.11325}, 2023.

\bibitem{kreuk2022audiogen}
Felix Kreuk, Gabriel Synnaeve, Adam Polyak, Uriel Singer, Alexandre
  D{\'e}fossez, Jade Copet, Devi Parikh, Yaniv Taigman, and Yossi Adi,
\newblock ``Audiogen: Textually guided audio generation,''
\newblock {\em arXiv preprint arXiv:2209.15352}, 2022.

\bibitem{field2007bootstrapping}
Christopher~A Field and Alan~H Welsh,
\newblock ``Bootstrapping clustered data,''
\newblock {\em Journal of the Royal Statistical Society Series B: Statistical
  Methodology}, vol. 69, no. 3, pp. 369--390, 2007.

\bibitem{chung2025kad}
Yoonjin Chung, Pilsun Eu, Junwon Lee, Keunwoo Choi, Juhan Nam, and Ben~Sangbae
  Chon,
\newblock ``Kad: No more fad! an effective and efficient evaluation metric for
  audio generation,''
\newblock {\em arXiv preprint arXiv:2502.15602}, 2025.

\bibitem{nistal2021comparing}
Javier Nistal, Stefan Lattner, and Ga{\"e}l Richard,
\newblock ``Comparing representations for audio synthesis using generative
  adversarial networks,''
\newblock in {\em 2020 28th European Signal Processing Conference (EUSIPCO)}.
  IEEE, 2021, pp. 161--165.

\bibitem{nistal2024diff}
Javier Nistal, Marco Pasini, Cyran Aouameur, Maarten Grachten, and Stefan
  Lattner,
\newblock ``Diff-a-riff: Musical accompaniment co-creation via latent diffusion
  models,''
\newblock {\em arXiv preprint arXiv:2406.08384}, 2024.

\bibitem{novack2025presto}
Zachary Novack, Ge~Zhu, Jonah Casebeer, Julian McAuley, Taylor
  Berg-Kirkpatrick, and Nicholas~J Bryan,
\newblock ``Presto! distilling steps and layers for accelerating music
  generation,''
\newblock in {\em International Conference on Learning Representations}, 2025,
  vol. 2025, pp. 50924--50948.

\bibitem{dowson1982frechet}
David~C Dowson and B.~V. Landau,
\newblock ``The fr{\'e}chet distance between multivariate normal
  distributions,''
\newblock {\em Journal of multivariate analysis}, vol. 12, no. 3, pp. 450--455,
  1982.

\bibitem{efron1992bootstrap}
Bradley Efron,
\newblock ``Bootstrap methods: another look at the jackknife,''
\newblock in {\em Breakthroughs in statistics: Methodology and distribution},
  pp. 569--593. Springer, 1992.

\bibitem{piczak2015esc}
Karol~J Piczak,
\newblock ``Esc: Dataset for environmental sound classification,''
\newblock in {\em Proceedings of the 23rd ACM international conference on
  Multimedia}, 2015, pp. 1015--1018.

\bibitem{hershey2017cnn}
Shawn Hershey, Sourish Chaudhuri, Daniel~PW Ellis, Jort~F Gemmeke, Aren Jansen,
  R~Channing Moore, Manoj Plakal, Devin Platt, Rif~A Saurous, Bryan Seybold,
  et~al.,
\newblock ``Cnn architectures for large-scale audio classification,''
\newblock in {\em 2017 ieee international conference on acoustics, speech and
  signal processing (icassp)}. IEEE, 2017, pp. 131--135.

\bibitem{wilson1927probable}
Edwin~B Wilson,
\newblock ``Probable inference, the law of succession, and statistical
  inference,''
\newblock {\em Journal of the American Statistical Association}, vol. 22, no.
  158, pp. 209--212, 1927.

\bibitem{gabler1999model}
Siegfried Gabler, Sabine H{\"a}der, and Partha Lahiri,
\newblock ``A model based justification of kish's formula for design effects
  for weighting and clustering,''
\newblock {\em Survey Methodology}, vol. 25, pp. 105--106, 1999.

\end{thebibliography}

\clearpage

\twocolumn[
    \begin{center}
        {\Large\bfseries Appendix\par}
        \vspace{1em}
    \end{center}
]

\appendix
\numberwithin{equation}{section}


\section{Properties of the Controlled Dependence Model}
\label{app:dependence}

\subsection{Marginal Distribution of the Embeddings}
\label{app:marginal}

Recall from Section~\ref{sec:methods} that the synthetic 
embeddings were generated according to the following 
random-effects model for clustered observations 
\cite{field2007bootstrapping}:

\begin{equation} 
    \mathbf{x}_{k,t}
    = \boldsymbol{\delta}
    + s\left(
        \sqrt{\rho}\,\mathbf{u}_k
        + \sqrt{1-\rho}\,\boldsymbol{\epsilon}_{k,t}
    \right),
    \label{eq:app-dependence-model}
\end{equation}

where $k=1,\ldots,K$ denotes the recording index, 
$t=1,\ldots,T$ denotes the embedding index within a recording, 
and $\mathbf{u}_k$ and $\boldsymbol{\epsilon}_{k,t}$ are 
independent random vectors with distributions given by:

\begin{equation}
    \mathbf{u}_k \sim \mathcal{N}(\mathbf{0},I_d),
    \qquad
    \boldsymbol{\epsilon}_{k,t}
    \sim \mathcal{N}(\mathbf{0},I_d).
\end{equation}

The purpose of introducing $\rho$ into the model is to 
control the dependence between embeddings from the same 
recording without changing the marginal distribution from 
which each embedding is drawn. To show this, we first 
consider the expected value of $\mathbf{x}_{k,t}$.

By linearity of expectation, we have:

\begin{align}
    \mathbb{E}[\mathbf{x}_{k,t}]
    &= \mathbb{E}\left[
        \boldsymbol{\delta}
        + s\left(
            \sqrt{\rho}\,\mathbf{u}_k
            + \sqrt{1-\rho}\,\boldsymbol{\epsilon}_{k,t}
        \right)
    \right] \\
    &= \boldsymbol{\delta}
    + s\sqrt{\rho}\,\mathbb{E}[\mathbf{u}_k]
    + s\sqrt{1-\rho}\,
        \mathbb{E}[\boldsymbol{\epsilon}_{k,t}].
\end{align}

Since both random vectors have a mean of $\mathbf{0}$, 
this reduces to:

\begin{equation}
    \mathbb{E}[\mathbf{x}_{k,t}]
    = \boldsymbol{\delta}.
    \label{eq:app-marginal-mean}
\end{equation}

Next, consider the covariance matrix of $\mathbf{x}_{k,t}$, 
which by definition is:

\begin{equation}
    \operatorname{Cov}(\mathbf{x}_{k,t})
    =
    \mathbb{E}\left[
        (\mathbf{x}_{k,t}-\boldsymbol{\delta})
        (\mathbf{x}_{k,t}-\boldsymbol{\delta})^\top
    \right].
\end{equation}

Substituting the expression for $\mathbf{x}_{k,t}$ from 
(\ref{eq:app-dependence-model}) gives:

\begin{align}
    \operatorname{Cov}(\mathbf{x}_{k,t})
    &= s^2\mathbb{E}\left[
        \left(
            \sqrt{\rho}\,\mathbf{u}_k
            + \sqrt{1-\rho}\,\boldsymbol{\epsilon}_{k,t}
        \right)
        \left(
            \sqrt{\rho}\,\mathbf{u}_k
            + \sqrt{1-\rho}\,\boldsymbol{\epsilon}_{k,t}
        \right)^\top
    \right].
\end{align}

Expanding the terms within the expectation gives:

\begin{align}
    \operatorname{Cov}(\mathbf{x}_{k,t})
    = s^2\Big(
        &\rho\,\mathbb{E}[\mathbf{u}_k\mathbf{u}_k^\top]
        \nonumber\\
        &+ \sqrt{\rho(1-\rho)}\,
        \mathbb{E}[
            \mathbf{u}_k\boldsymbol{\epsilon}_{k,t}^\top
        ]
        \nonumber\\
        &+ \sqrt{\rho(1-\rho)}\,
        \mathbb{E}[
            \boldsymbol{\epsilon}_{k,t}\mathbf{u}_k^\top
        ]
        \nonumber\\
        &+ (1-\rho)\,
        \mathbb{E}[
            \boldsymbol{\epsilon}_{k,t}
            \boldsymbol{\epsilon}_{k,t}^\top
        ]
    \Big).
\end{align}

The second and third terms are zero due to the independence 
of $\mathbf{u}_k$ and $\boldsymbol{\epsilon}_{k,t}$, and 
the fact that both have zero mean. For example:

\begin{align}
    \mathbb{E}[
        \mathbf{u}_k\boldsymbol{\epsilon}_{k,t}^\top
    ]
    &= \mathbb{E}[\mathbf{u}_k]\,
       \mathbb{E}[\boldsymbol{\epsilon}_{k,t}]^\top \\
    &= \mathbf{0}_{d\times d}.
\end{align}

Furthermore, since both random vectors have zero mean 
and covariance matrix $I_d$, we have:

\begin{equation}
    \mathbb{E}[\mathbf{u}_k\mathbf{u}_k^\top]
    =
    \mathbb{E}[
        \boldsymbol{\epsilon}_{k,t}
        \boldsymbol{\epsilon}_{k,t}^\top
    ]
    = I_d.
\end{equation}

Therefore, the covariance expression reduces to:

\begin{align}
    \operatorname{Cov}(\mathbf{x}_{k,t})
    &= s^2\left(\rho I_d+(1-\rho)I_d\right) \\
    &= s^2\left(\rho+1-\rho\right)I_d \\
    &= s^2I_d.
    \label{eq:app-marginal-covariance}
\end{align}

Since $\mathbf{x}_{k,t}$ is an affine transformation of 
independent Gaussian random vectors, it is also Gaussian. 
Using the mean vector and covariance matrix obtained in 
(\ref{eq:app-marginal-mean}) and 
(\ref{eq:app-marginal-covariance}), respectively, we have:

\begin{equation}
    \boxed{
        \mathbf{x}_{k,t}
        \sim \mathcal{N}(\boldsymbol{\delta},s^2I_d)
    }.
    \label{eq:app-marginal-distribution}
\end{equation}

Notice that neither of the parameters of this distribution 
depends on $\rho$. Therefore, for fixed $\boldsymbol{\delta}$ 
and $s$, the population FAD relative to the fixed reference 
distribution is the same for both $\rho=0$ and $\rho=0.75$. 
This allows us to examine the effect of within-recording 
dependence on FAD estimation error while keeping the 
quantity that we are trying to estimate unchanged.

\subsection{Within-Recording and Between-Recording Covariance}
\label{app:recording-covariance}

Having obtained the marginal distribution of 
$\mathbf{x}_{k,t}$, we now consider the covariance 
between two embeddings. There are two cases of interest: 
embeddings which originate from the same recording, and 
embeddings which originate from different recordings.

First, consider two embeddings $\mathbf{x}_{k,t}$ 
and $\mathbf{x}_{k,t'}$ from recording $k$, where 
$t \neq t'$. From the model in 
(\ref{eq:app-dependence-model}), we have:

\begin{align}
    \mathbf{x}_{k,t}
    &= \boldsymbol{\delta}
    + s\left(
        \sqrt{\rho}\,\mathbf{u}_k
        + \sqrt{1-\rho}\,\boldsymbol{\epsilon}_{k,t}
    \right), \\
    \mathbf{x}_{k,t'}
    &= \boldsymbol{\delta}
    + s\left(
        \sqrt{\rho}\,\mathbf{u}_k
        + \sqrt{1-\rho}\,\boldsymbol{\epsilon}_{k,t'}
    \right).
\end{align}

Notice that the term $\mathbf{u}_k$ is common to both 
embeddings, while the terms $\boldsymbol{\epsilon}_{k,t}$ 
and $\boldsymbol{\epsilon}_{k,t'}$ are independent.

From (\ref{eq:app-marginal-mean}), the expected value of 
both embeddings is $\boldsymbol{\delta}$. Therefore, 
the covariance between the two embeddings is given by:

\begin{equation}
\begin{aligned}
    &\operatorname{Cov}(\mathbf{x}_{k,t},\mathbf{x}_{k,t'}) \\
    &\quad =
    \mathbb{E}\left[
        (\mathbf{x}_{k,t}-\boldsymbol{\delta})
        (\mathbf{x}_{k,t'}-\boldsymbol{\delta})^\top
    \right].
\end{aligned}
\end{equation}

Substituting for both embeddings gives:

\begin{equation}
\begin{aligned}
    &\operatorname{Cov}(\mathbf{x}_{k,t},\mathbf{x}_{k,t'}) \\
    &= s^2\mathbb{E}\Big[
        \left(
            \sqrt{\rho}\,\mathbf{u}_k
            + \sqrt{1-\rho}\,\boldsymbol{\epsilon}_{k,t}
        \right) \\
    &\qquad\qquad \cdot
        \left(
            \sqrt{\rho}\,\mathbf{u}_k
            + \sqrt{1-\rho}\,\boldsymbol{\epsilon}_{k,t'}
        \right)^\top
    \Big].
\end{aligned}
\end{equation}

Expanding the terms within the expectation, and applying 
linearity of expectation, gives:

\begin{equation}
\begin{aligned}
    &\operatorname{Cov}(\mathbf{x}_{k,t},\mathbf{x}_{k,t'}) \\
    &= s^2\Big(
        \rho\,\mathbb{E}[\mathbf{u}_k\mathbf{u}_k^\top] \\
    &\quad + \sqrt{\rho(1-\rho)}\,
        \mathbb{E}[
            \mathbf{u}_k\boldsymbol{\epsilon}_{k,t'}^\top
        ] \\
    &\quad + \sqrt{\rho(1-\rho)}\,
        \mathbb{E}[
            \boldsymbol{\epsilon}_{k,t}\mathbf{u}_k^\top
        ] \\
    &\quad + (1-\rho)\,
        \mathbb{E}[
            \boldsymbol{\epsilon}_{k,t}
            \boldsymbol{\epsilon}_{k,t'}^\top
        ]
    \Big).
\end{aligned}
\end{equation}

As in Appendix~\ref{app:marginal}, the second and third 
terms are zero due to independence and zero means. 
Since $t \neq t'$, the fourth term is also zero:

\begin{equation}
\begin{aligned}
    \mathbb{E}[
        \boldsymbol{\epsilon}_{k,t}
        \boldsymbol{\epsilon}_{k,t'}^\top
    ]
    &= \mathbb{E}[\boldsymbol{\epsilon}_{k,t}]
       \mathbb{E}[\boldsymbol{\epsilon}_{k,t'}]^\top \\
    &= \mathbf{0}_{d\times d}.
\end{aligned}
\end{equation}

Therefore, only the first term remains. Since 
$\mathbb{E}[\mathbf{u}_k\mathbf{u}_k^\top]=I_d$, 
we obtain:

\begin{equation}
\begin{aligned}
    \operatorname{Cov}(\mathbf{x}_{k,t},\mathbf{x}_{k,t'})
    &= s^2\rho\,
       \mathbb{E}[\mathbf{u}_k\mathbf{u}_k^\top] \\
    &= s^2\rho I_d.
\end{aligned}
\label{eq:app-within-recording-covariance}
\end{equation}

Next, consider the case of two embeddings which originate 
from different recordings, namely $\mathbf{x}_{k,t}$ and 
$\mathbf{x}_{k',t'}$, where $k \neq k'$. In this case, 
the embeddings no longer share a common random vector 
$\mathbf{u}_k$. Following the same procedure as above, 
we have:

\begin{equation}
\begin{aligned}
    &\operatorname{Cov}(\mathbf{x}_{k,t},\mathbf{x}_{k',t'}) \\
    &= s^2\Big(
        \rho\,\mathbb{E}[\mathbf{u}_k\mathbf{u}_{k'}^\top] \\
    &\quad + \sqrt{\rho(1-\rho)}\,
        \mathbb{E}[
            \mathbf{u}_k\boldsymbol{\epsilon}_{k',t'}^\top
        ] \\
    &\quad + \sqrt{\rho(1-\rho)}\,
        \mathbb{E}[
            \boldsymbol{\epsilon}_{k,t}\mathbf{u}_{k'}^\top
        ] \\
    &\quad + (1-\rho)\,
        \mathbb{E}[
            \boldsymbol{\epsilon}_{k,t}
            \boldsymbol{\epsilon}_{k',t'}^\top
        ]
    \Big).
\end{aligned}
\end{equation}

Since the underlying Gaussian random vectors are sampled 
independently across recordings and have zero means, 
all four terms are zero. Therefore:

\begin{equation}
    \operatorname{Cov}(\mathbf{x}_{k,t},\mathbf{x}_{k',t'})
    = \mathbf{0}_{d\times d},
    \qquad k \neq k'.
    \label{eq:app-between-recording-covariance}
\end{equation}

Combining these results with the marginal covariance 
obtained in (\ref{eq:app-marginal-covariance}), we obtain 
the following multivariate form of the covariance 
structure for clustered observations 
\cite{gabler1999model}:

\begin{equation}
    \operatorname{Cov}(\mathbf{x}_{k,t},\mathbf{x}_{k',t'})
    =
    \begin{cases}
        s^2I_d, & k=k',\ t=t', \\
        s^2\rho I_d, & k=k',\ t\neq t', \\
        \mathbf{0}_{d\times d}, & k\neq k'.
    \end{cases}
    \label{eq:app-general-covariance}
\end{equation}

Since the embeddings are jointly Gaussian, when 
$\rho=0$, all embeddings are independent. For $\rho>0$, 
embeddings within a recording are correlated, while 
embeddings from different recordings remain independent. 
Together with the result of Appendix~\ref{app:marginal}, 
this shows that we can vary the dependence between 
embeddings within a recording without changing the 
marginal distribution of the embeddings.

The results of Appendices~\ref{app:marginal} and 
\ref{app:recording-covariance} therefore provide the 
mathematical justification for the design of the 
synthetic experiment, where we vary within-recording 
dependence through $\rho$ while keeping the true 
population FAD fixed.

\subsection{Population Fr\'echet Audio Distance}
\label{app:population-fad}

Recall that in the controlled experiment, the reference 
distribution is fixed as $\mathcal{N}(\mathbf{0},I_d)$, 
while from (\ref{eq:app-marginal-distribution}), the 
marginal distribution of the evaluation embeddings is 
$\mathcal{N}(\boldsymbol{\delta},s^2I_d)$. Since both 
distributions are known, we can obtain an analytical 
expression for the population FAD without having to 
estimate either of the distributions from sampled data.

The squared Fr\'echet distance between two Gaussian distributions 
with mean vectors $\boldsymbol{\mu}_r$ and 
$\boldsymbol{\mu}_x$, and covariance matrices $\Sigma_r$ 
and $\Sigma_x$, is given by \cite{dowson1982frechet}:

\begin{equation}
\begin{aligned}
    D_{\mathrm{true}}
    &= \|\boldsymbol{\mu}_r
        -\boldsymbol{\mu}_x\|_2^2 \\
    &\quad + \operatorname{Tr}\left(
        \Sigma_r+\Sigma_x
        -2(\Sigma_r\Sigma_x)^{1/2}
    \right).
\end{aligned}
\end{equation}

For the reference and evaluation distributions in this 
experiment, we have:

\begin{equation}
\begin{aligned}
    \boldsymbol{\mu}_r &= \mathbf{0},
    &\Sigma_r &= I_d, \\
    \boldsymbol{\mu}_x &= \boldsymbol{\delta},
    &\Sigma_x &= s^2I_d.
\end{aligned}
\end{equation}

Consider first the squared difference between the two 
mean vectors. Substituting for the population means gives:

\begin{equation}
\begin{aligned}
    \|\boldsymbol{\mu}_r-\boldsymbol{\mu}_x\|_2^2
    &= \|\mathbf{0}-\boldsymbol{\delta}\|_2^2 \\
    &= (-\boldsymbol{\delta})^\top
        (-\boldsymbol{\delta}) \\
    &= \boldsymbol{\delta}^\top\boldsymbol{\delta} \\
    &= \|\boldsymbol{\delta}\|_2^2.
\end{aligned}
\end{equation}

Next, consider the term involving the product of the two 
covariance matrices. Substitution gives:

\begin{equation}
\begin{aligned}
    \Sigma_r\Sigma_x
    &= I_d(s^2I_d) \\
    &= s^2I_d.
\end{aligned}
\end{equation}

Since $s>0$, the principal matrix square root of this 
product is given by:

\begin{equation}
    (\Sigma_r\Sigma_x)^{1/2}
    = (s^2I_d)^{1/2}
    = sI_d.
\end{equation}

We can therefore simplify the covariance term of the population FAD as follows:

\begin{equation}
\begin{aligned}
    &\operatorname{Tr}\left(
        \Sigma_r+\Sigma_x
        -2(\Sigma_r\Sigma_x)^{1/2}
    \right) \\
    &= \operatorname{Tr}\left(
        I_d+s^2I_d-2sI_d
    \right) \\
    &= \operatorname{Tr}\left(
        (1+s^2-2s)I_d
    \right) \\
    &= \operatorname{Tr}\left(
        (s-1)^2I_d
    \right) \\
    &= (s-1)^2\operatorname{Tr}(I_d).
\end{aligned}
\end{equation}

Recall that the trace of a matrix is the sum of its 
diagonal elements. Since $I_d$ is a $d\times d$ identity 
matrix, we have:

\begin{equation}
    \operatorname{Tr}(I_d)
    = \sum_{i=1}^{d}1
    = d.
\end{equation}

Combining the two terms, we obtain the following 
expression for the population FAD:

\begin{equation}
    \boxed{
        D_{\mathrm{true}}
        = \|\boldsymbol{\delta}\|_2^2+d(s-1)^2
    }.
    \label{eq:app-population-fad}
\end{equation}

Notice that the first term is governed entirely by the 
mean shift $\boldsymbol{\delta}$, while the second term 
is governed by the scale parameter $s$ and the embedding 
dimension $d$. Furthermore, neither term depends on 
$\rho$, $K$, or $T$.

For the three cases considered in the controlled experiment 
($d=8$), substitution into (\ref{eq:app-population-fad}) gives 
population FAD values of $0$, $0.25$, and $0.32$ for the null, 
mean-shift, and scale-shift settings, respectively. These 
values serve as ground truth for evaluating the four 
estimators.


\section{Finite-Corpus Extrapolation}
\label{app:extrapolation}

\subsection{Empirical Distribution of a Finite Corpus}
\label{app:empirical-distribution}

Suppose that we have a corpus of $K$ recordings, where 
each recording is represented by $T$ embeddings of 
dimension $d$. The total number of embeddings in the 
corpus is therefore $N=KT$. For convenience, we can 
re-index the embeddings as follows:

\begin{equation}
    \mathcal{X}
    = \{\mathbf{x}_1,\mathbf{x}_2,\ldots,\mathbf{x}_N\},
    \qquad \mathbf{x}_i\in\mathbb{R}^d,
\end{equation}

where each index $i$ corresponds to a recording and 
embedding index $(k,t)$ through:

\begin{equation}
    i=(k-1)T+t.
\end{equation}

Let $P$ denote the marginal population distribution 
from which the embeddings originate. Since we only 
have access to a finite number of recordings, we 
consider the empirical distribution of the available 
embeddings, denoted by $\widehat{P}_N$. Following the 
empirical distribution formulation used in bootstrap 
resampling \cite{efron1992bootstrap}, this is given by:

\begin{equation}
    \widehat{P}_N
    = \frac{1}{N}\sum_{i=1}^{N}
        \delta_{\mathbf{x}_i},
    \label{eq:app-empirical-distribution}
\end{equation}

where $\delta_{\mathbf{x}_i}$ denotes a unit point mass 
at $\mathbf{x}_i$ (not to be confused with the mean shift 
parameter $\boldsymbol{\delta}$ used in 
Appendix~\ref{app:dependence}). Equivalently, in terms 
of the original recording and embedding indices, we have:

\begin{equation}
    \widehat{P}_N
    = \frac{1}{KT}
        \sum_{k=1}^{K}\sum_{t=1}^{T}
        \delta_{\mathbf{x}_{k,t}}.
\end{equation}

Now consider a random vector $\mathbf{Y}$ obtained by 
sampling one embedding uniformly from $\mathcal{X}$ 
with replacement. Conditional on the observed corpus, 
each of the $N$ embedding indices has a probability 
of $1/N$ of being selected. Therefore:

\begin{equation}
    \mathbf{Y}\mid\mathcal{X}
    \sim \widehat{P}_N.
    \label{eq:app-resampling-distribution}
\end{equation}

We now consider the mean and covariance matrix of 
this distribution. By definition, the conditional 
expected value of $\mathbf{Y}$ is given by:

\begin{equation}
\begin{aligned}
    \mathbb{E}[\mathbf{Y}\mid\mathcal{X}]
    &= \sum_{i=1}^{N}\frac{1}{N}\mathbf{x}_i \\
    &= \frac{1}{N}\sum_{i=1}^{N}\mathbf{x}_i \\
    &= \bar{\mathbf{x}},
\end{aligned}
\label{eq:app-empirical-mean}
\end{equation}

where $\bar{\mathbf{x}}$ is the sample mean vector 
of the original corpus.

Next, consider the conditional covariance matrix 
of $\mathbf{Y}$:

\begin{equation}
\begin{aligned}
    &\operatorname{Cov}(\mathbf{Y}\mid\mathcal{X}) \\
    &\quad =
    \mathbb{E}\left[
        (\mathbf{Y}-\bar{\mathbf{x}})
        (\mathbf{Y}-\bar{\mathbf{x}})^\top
        \mid\mathcal{X}
    \right].
\end{aligned}
\end{equation}

Since each embedding index has an equal probability 
of being sampled, this reduces to:

\begin{equation}
\begin{aligned}
    &\operatorname{Cov}(\mathbf{Y}\mid\mathcal{X}) \\
    &\quad =
    \frac{1}{N}\sum_{i=1}^{N}
        (\mathbf{x}_i-\bar{\mathbf{x}})
        (\mathbf{x}_i-\bar{\mathbf{x}})^\top.
\end{aligned}
\end{equation}

We denote this covariance matrix by:

\begin{equation}
    \Sigma_{\mathrm{emp}}
    = \frac{1}{N}\sum_{i=1}^{N}
        (\mathbf{x}_i-\bar{\mathbf{x}})
        (\mathbf{x}_i-\bar{\mathbf{x}})^\top.
    \label{eq:app-empirical-covariance}
\end{equation}

Notice that the denominator here is $N$ rather than 
$N-1$. This is because we are calculating the 
covariance matrix of the empirical distribution 
itself, rather than estimating the covariance 
matrix of the original population.

Using the results of 
(\ref{eq:app-empirical-mean}) and 
(\ref{eq:app-empirical-covariance}), we can calculate 
the FAD of the empirical distribution relative to 
the fixed reference as follows:

\begin{equation}
\begin{aligned}
    D_{\mathrm{emp}}
    &= \|\boldsymbol{\mu}_r-\bar{\mathbf{x}}\|_2^2 \\
    &\quad + \operatorname{Tr}\left(
        \Sigma_r+\Sigma_{\mathrm{emp}}
        -2(\Sigma_r\Sigma_{\mathrm{emp}})^{1/2}
    \right).
\end{aligned}
\label{eq:app-empirical-fad}
\end{equation}

The reason for defining this quantity is that when 
we sample embeddings with replacement as part of 
the FAD$_\infty$ procedure, we are sampling from 
$\widehat{P}_N$, rather than directly from $P$. 
Furthermore, increasing the number of embeddings 
resampled from $\mathcal{X}$ does not change 
$\widehat{P}_N$ or its mean and covariance matrix. 
We next consider the implications of this as the 
number of resampled embeddings tends to infinity.

\subsection{Conditional Infinite-Sample Limit}
\label{app:conditional-limit}

Recall that in the FAD$_\infty$ procedure, individual 
embeddings are sampled with replacement from the available 
corpus \cite{gui2024adapting}. Let $n$ denote the number of resampled embeddings, 
and let $N=KT$ denote the number of embeddings in the 
original corpus. Of interest here is the case where 
$n\rightarrow\infty$ while $N$ remains fixed.

Consider a sequence of random vectors 
$\mathbf{Y}_1,\mathbf{Y}_2,\ldots$, sampled independently 
with replacement from $\mathcal{X}$. From 
(\ref{eq:app-resampling-distribution}), we have:

\begin{equation}
    \mathbf{Y}_j\mid\mathcal{X}
    \overset{\mathrm{i.i.d.}}{\sim}\widehat{P}_N.
\end{equation}

The sample mean vector obtained from the first $n$ 
resampled embeddings is given by:

\begin{equation}
    \bar{\mathbf{Y}}_n
    = \frac{1}{n}\sum_{j=1}^{n}\mathbf{Y}_j.
    \label{eq:app-resampled-mean}
\end{equation}

Since the empirical distribution has finite support, 
all of its moments are finite. Therefore, by the strong 
law of large numbers applied conditional on the observed 
corpus, we have:

\begin{equation}
\begin{aligned}
    \lim_{n\rightarrow\infty}\bar{\mathbf{Y}}_n
    &= \mathbb{E}[\mathbf{Y}\mid\mathcal{X}] \\
    &= \bar{\mathbf{x}}
    \qquad \text{a.s.}
\end{aligned}
\label{eq:app-resampled-mean-limit}
\end{equation}

where the second equality follows from 
(\ref{eq:app-empirical-mean}).

Next, consider the covariance matrix calculated from 
the $n$ resampled embeddings using denominator $n$:

\begin{equation}
    S_n = \frac{1}{n}\sum_{j=1}^{n}
    (\mathbf{Y}_j-\bar{\mathbf{Y}}_n)
    (\mathbf{Y}_j-\bar{\mathbf{Y}}_n)^\top.
    \label{eq:app-resampled-covariance}
\end{equation}

Expanding the terms within the summation gives:

\begin{equation}
\begin{aligned}
    S_n
    = \frac{1}{n}\sum_{j=1}^{n}\Big(
        &\mathbf{Y}_j\mathbf{Y}_j^\top
        -\mathbf{Y}_j\bar{\mathbf{Y}}_n^\top \\
        &-\bar{\mathbf{Y}}_n\mathbf{Y}_j^\top
        +\bar{\mathbf{Y}}_n\bar{\mathbf{Y}}_n^\top
    \Big).
\end{aligned}
\end{equation}

Since $\bar{\mathbf{Y}}_n$ does not depend on the 
summation index $j$, we can factor it out of the 
second and third terms. The fourth term is also 
independent of $j$. This gives:

\begin{equation}
\begin{aligned}
    S_n
    &= \frac{1}{n}\sum_{j=1}^{n}
        \mathbf{Y}_j\mathbf{Y}_j^\top \\
    &\quad -
        \left(\frac{1}{n}\sum_{j=1}^{n}\mathbf{Y}_j\right)
        \bar{\mathbf{Y}}_n^\top \\
    &\quad -
        \bar{\mathbf{Y}}_n
        \left(\frac{1}{n}\sum_{j=1}^{n}
        \mathbf{Y}_j^\top\right) \\
    &\quad +
        \bar{\mathbf{Y}}_n\bar{\mathbf{Y}}_n^\top.
\end{aligned}
\end{equation}

Notice that the expressions within the parentheses 
in the second and third terms are just the sample 
mean vector and its transpose, respectively. 
Therefore, this reduces to:

\begin{equation}
\begin{aligned}
    S_n
    &= \frac{1}{n}\sum_{j=1}^{n}
        \mathbf{Y}_j\mathbf{Y}_j^\top
        -\bar{\mathbf{Y}}_n\bar{\mathbf{Y}}_n^\top \\
    &\quad -\bar{\mathbf{Y}}_n\bar{\mathbf{Y}}_n^\top
        +\bar{\mathbf{Y}}_n\bar{\mathbf{Y}}_n^\top \\
    &= \frac{1}{n}\sum_{j=1}^{n}
        \mathbf{Y}_j\mathbf{Y}_j^\top
        -\bar{\mathbf{Y}}_n\bar{\mathbf{Y}}_n^\top.
\end{aligned}
\label{eq:app-resampled-covariance-expanded}
\end{equation}

We now consider the limit of each of these two terms 
as $n\rightarrow\infty$. Applying the strong law 
of large numbers to each element of the matrix 
$\mathbf{Y}_j\mathbf{Y}_j^\top$ gives:

\begin{equation}
\begin{aligned}
    &\lim_{n\rightarrow\infty}
        \frac{1}{n}\sum_{j=1}^{n}
        \mathbf{Y}_j\mathbf{Y}_j^\top \\
    &\quad =
        \mathbb{E}[\mathbf{Y}\mathbf{Y}^\top
        \mid\mathcal{X}]
        \qquad \text{a.s.}
\end{aligned}
\end{equation}

Furthermore, from (\ref{eq:app-resampled-mean-limit}) 
and continuity of matrix multiplication, we have:

\begin{equation}
    \lim_{n\rightarrow\infty}
    \bar{\mathbf{Y}}_n\bar{\mathbf{Y}}_n^\top
    = \bar{\mathbf{x}}\bar{\mathbf{x}}^\top
    \qquad \text{a.s.}
\end{equation}

Substituting these two results into 
(\ref{eq:app-resampled-covariance-expanded}) gives:

\begin{equation}
\begin{aligned}
    \lim_{n\rightarrow\infty}S_n
    &= \mathbb{E}[\mathbf{Y}\mathbf{Y}^\top
        \mid\mathcal{X}]
        -\bar{\mathbf{x}}\bar{\mathbf{x}}^\top \\
    &= \operatorname{Cov}(\mathbf{Y}\mid\mathcal{X}) \\
    &= \Sigma_{\mathrm{emp}}
        \qquad \text{a.s.}
\end{aligned}
\label{eq:app-resampled-covariance-limit}
\end{equation}

The last equality follows from 
(\ref{eq:app-empirical-covariance}).

Note that the same limiting covariance matrix is 
obtained when using denominator $n-1$ instead of 
$n$. If we denote this covariance matrix by 
$\widetilde{S}_n$, then:

\begin{equation}
\begin{aligned}
    \widetilde{S}_n
    &= \frac{1}{n-1}\sum_{j=1}^{n}
        (\mathbf{Y}_j-\bar{\mathbf{Y}}_n)
        (\mathbf{Y}_j-\bar{\mathbf{Y}}_n)^\top \\
    &= \frac{n}{n-1}S_n.
\end{aligned}
\end{equation}

Since:

\begin{equation}
    \lim_{n\rightarrow\infty}\frac{n}{n-1}=1,
\end{equation}

it follows that:

\begin{equation}
    \lim_{n\rightarrow\infty}\widetilde{S}_n
    = \Sigma_{\mathrm{emp}}
    \qquad \text{a.s.}
\end{equation}

Therefore, the choice of covariance denominator 
does not affect the limit. Note that a.s. denotes almost-sure convergence.

What we have shown up to this point is that the mean 
and covariance matrix calculated from the resampled 
embeddings converge to the mean and covariance matrix 
of the original finite corpus. We can now consider 
the implications of these results on FAD.

Let $\widehat{D}(n)$ denote the FAD calculated from 
the $n$ resampled embeddings relative to the fixed 
reference distribution. Using the equivalent symmetric 
form of the covariance term \cite{rippl2016limit}, we have:

\begin{equation}
\begin{aligned}
    \widehat{D}(n)
    &= \|\boldsymbol{\mu}_r-\bar{\mathbf{Y}}_n\|_2^2 \\
    &\quad + \operatorname{Tr}\Big(
        \Sigma_r+S_n \\
    &\qquad -
        2(\Sigma_r^{1/2}S_n\Sigma_r^{1/2})^{1/2}
    \Big).
\end{aligned}
\label{eq:app-resampled-fad}
\end{equation}

The squared Euclidean norm, trace, and principal 
matrix square root on the space of symmetric positive 
semidefinite matrices are continuous. Therefore, using 
(\ref{eq:app-resampled-mean-limit}) and 
(\ref{eq:app-resampled-covariance-limit}), we obtain:

\begin{equation}
\begin{aligned}
    \lim_{n\rightarrow\infty}\widehat{D}(n)
    &= \|\boldsymbol{\mu}_r-\bar{\mathbf{x}}\|_2^2 \\
    &\quad + \operatorname{Tr}\Big(
        \Sigma_r+\Sigma_{\mathrm{emp}} \\
    &\qquad -
        2(\Sigma_r^{1/2}\Sigma_{\mathrm{emp}}
        \Sigma_r^{1/2})^{1/2}
    \Big) \\
    &= D_{\mathrm{emp}}
        \qquad \text{a.s.}
\end{aligned}
\end{equation}

The last equality follows from the definition of 
$D_{\mathrm{emp}}$ in 
(\ref{eq:app-empirical-fad}), expressed in its 
equivalent symmetric form.

Hence, conditional on the observed corpus:

\begin{equation}
    \boxed{
        \widehat{D}(n)
        \xrightarrow[n\rightarrow\infty]{\mathrm{a.s.}}
        D_{\mathrm{emp}}
    }.
    \label{eq:app-conditional-fad-limit}
\end{equation}

The implication of this result is that even if we 
were to resample an infinite number of embeddings 
from the available corpus, the resulting FAD would 
converge to the FAD of that corpus, which is not 
necessarily the population FAD that we are trying 
to estimate. Increasing $n$ does not introduce 
any new independent recordings.

Note that this result concerns the limiting FAD 
calculated from resampled embeddings, and does not 
establish that the intercept estimated by the finite 
regression in FAD$_\infty$ is equal to 
$D_{\mathrm{emp}}$. There may therefore be an 
additional error introduced by the extrapolation 
procedure itself, which we consider in the following 
section.

\subsection{Extrapolation Error and Finite-Corpus Error}
\label{app:error-decomposition}

Recall that in the FAD$_\infty$ procedure, following the 
extrapolation approach in \cite{chong2020effectively,gui2024adapting}, 
we calculate FAD at several resampling sizes $n_j$, and 
fit a linear model of the form:

\begin{equation}
    \widehat{D}(n_j)
    = \beta_0 + \frac{\beta_1}{n_j} + \epsilon_j.
\end{equation}

The extrapolated FAD is then given by the estimated 
intercept:

\begin{equation}
    \widehat{D}_\infty = \widehat{\beta}_0.
\end{equation}

From (\ref{eq:app-conditional-fad-limit}), we found 
that the limiting value of $\widehat{D}(n)$, conditional 
on the observed corpus, is $D_{\mathrm{emp}}$. 
Therefore, there are two sources of error to consider 
when comparing $\widehat{D}_\infty$ with the true 
population FAD.

Let the total estimation error be denoted by:

\begin{equation}
    e_{\mathrm{total}}
    = \widehat{D}_\infty-D_{\mathrm{true}}.
\end{equation}

By adding and subtracting $D_{\mathrm{emp}}$, we can 
re-write this expression as:

\begin{equation}
\begin{aligned}
    e_{\mathrm{total}}
    &= \widehat{D}_\infty-D_{\mathrm{emp}}
       +D_{\mathrm{emp}}-D_{\mathrm{true}} \\
    &= (\widehat{D}_\infty-D_{\mathrm{emp}})
       +(D_{\mathrm{emp}}-D_{\mathrm{true}}).
\end{aligned}
\end{equation}

We denote the first term by $e_{\mathrm{ext}}$, 
representing the extrapolation error:

\begin{equation}
    e_{\mathrm{ext}}
    = \widehat{D}_\infty-D_{\mathrm{emp}}.
    \label{eq:app-extrapolation-error}
\end{equation}

The second term, denoted by $e_{\mathrm{corpus}}$, 
represents the finite-corpus error:

\begin{equation}
    e_{\mathrm{corpus}}
    = D_{\mathrm{emp}}-D_{\mathrm{true}}.
    \label{eq:app-finite-corpus-error}
\end{equation}

Therefore, the total estimation error can be 
expressed as:

\begin{equation}
    \boxed{
        e_{\mathrm{total}}
        = e_{\mathrm{ext}}+e_{\mathrm{corpus}}
    }.
    \label{eq:app-total-error}
\end{equation}

Now consider the case where the extrapolation procedure 
recovers the limiting value of FAD exactly. In this 
case, we have:

\begin{equation}
    \widehat{D}_\infty=D_{\mathrm{emp}},
\end{equation}

and therefore:

\begin{equation}
\begin{aligned}
    e_{\mathrm{ext}}
    &= D_{\mathrm{emp}}-D_{\mathrm{emp}} \\
    &= 0.
\end{aligned}
\end{equation}

Substitution into (\ref{eq:app-total-error}) gives:

\begin{equation}
\begin{aligned}
    e_{\mathrm{total}}
    &= 0+e_{\mathrm{corpus}} \\
    &= D_{\mathrm{emp}}-D_{\mathrm{true}}.
\end{aligned}
\label{eq:app-perfect-extrapolation-error}
\end{equation}

Notice that even in this case, the total estimation 
error is not necessarily zero. This is because the 
second term in (\ref{eq:app-total-error}) originates 
from the observed corpus itself, and not from the 
procedure used to extrapolate FAD.

We can also consider the implications of this 
decomposition on the bias of FAD$_\infty$. Taking 
the expectation of both sides of 
(\ref{eq:app-total-error}) gives:

\begin{equation}
\begin{aligned}
    \mathbb{E}[e_{\mathrm{total}}]
    &= \mathbb{E}[e_{\mathrm{ext}}
        +e_{\mathrm{corpus}}] \\
    &= \mathbb{E}[e_{\mathrm{ext}}]
        +\mathbb{E}[e_{\mathrm{corpus}}].
\end{aligned}
\end{equation}

Since $D_{\mathrm{true}}$ is fixed across trials, 
we can express the bias as:

\begin{equation}
\begin{aligned}
    \operatorname{Bias}(\widehat{D}_\infty)
    &= \mathbb{E}[\widehat{D}_\infty]
        -D_{\mathrm{true}} \\
    &= \mathbb{E}[\widehat{D}_\infty-D_{\mathrm{emp}}] \\
    &\quad +\mathbb{E}[D_{\mathrm{emp}}]
        -D_{\mathrm{true}}.
\end{aligned}
\label{eq:app-extrapolation-bias-decomposition}
\end{equation}

Here, the expectation is taken over repeated sampling 
of the recording corpus, as well as the resampling 
procedure used to estimate $\widehat{D}_\infty$.

It is therefore possible to reduce the first component 
of the bias through improvements to the extrapolation 
procedure, while the second component remains 
unchanged if the procedure used to obtain the original 
corpus remains unchanged. Furthermore, the two 
components need not have the same sign, and so reducing 
the magnitude of the extrapolation error does not 
necessarily reduce the magnitude of the total error.

This decomposition is of interest when interpreting 
the experimental results where multiple resamples 
are used at each fitting size. Although repeated 
resampling may improve the fit of the linear model, 
it does not change the empirical distribution from 
which the embeddings are sampled, and therefore does 
not change $D_{\mathrm{emp}}$.

\subsection{Known Finite-Population Target}
\label{app:finite-population}

In the controlled experiment, we were able to obtain 
the population FAD analytically since the reference 
and evaluation distributions were both known. For the 
case of real audio embeddings, however, we do not know 
the underlying probability distributions. To address 
this, we consider a finite population of recordings 
whose embeddings are all available to us.

Let $\mathcal{R}$ and $\mathcal{E}$ denote the complete 
reference and evaluation populations, respectively. 
Furthermore, let $K_r$ and $K_e$ denote the number of 
recordings in each of these populations. Since each 
recording is represented by $T$ embeddings, the total 
number of embeddings in each population is given by:

\begin{equation}
    N_r=K_rT, \qquad N_e=K_eT.
\end{equation}

Let $\mathbf{r}_{k,t}$ and $\mathbf{e}_{k,t}$ denote 
the embeddings in the reference and evaluation 
populations, respectively. Since all embeddings 
in both populations are available, we can calculate 
their population mean vectors directly:

\begin{equation}
\begin{aligned}
    \boldsymbol{\mu}_r
    &= \frac{1}{K_rT}
        \sum_{k=1}^{K_r}\sum_{t=1}^{T}
        \mathbf{r}_{k,t}, \\
    \boldsymbol{\mu}_e
    &= \frac{1}{K_eT}
        \sum_{k=1}^{K_e}\sum_{t=1}^{T}
        \mathbf{e}_{k,t}.
\end{aligned}
\label{eq:app-finite-population-means}
\end{equation}

Similarly, the population covariance matrices are 
given by:

\begin{equation}
\begin{aligned}
    \Sigma_r
    &= \frac{1}{K_rT}
        \sum_{k=1}^{K_r}\sum_{t=1}^{T}
        (\mathbf{r}_{k,t}-\boldsymbol{\mu}_r) \\
    &\qquad \cdot
        (\mathbf{r}_{k,t}-\boldsymbol{\mu}_r)^\top,
\end{aligned}
\end{equation}

and:

\begin{equation}
\begin{aligned}
    \Sigma_e
    &= \frac{1}{K_eT}
        \sum_{k=1}^{K_e}\sum_{t=1}^{T}
        (\mathbf{e}_{k,t}-\boldsymbol{\mu}_e) \\
    &\qquad \cdot
        (\mathbf{e}_{k,t}-\boldsymbol{\mu}_e)^\top.
\end{aligned}
\label{eq:app-finite-population-covariance}
\end{equation}

Notice that we use population covariance denominators 
since we are treating $\mathcal{R}$ and $\mathcal{E}$ 
as the complete populations for this experiment.

Using these four quantities, we calculate the 
finite-population FAD as:

\begin{equation}
\begin{aligned}
    D_{\mathrm{true}}
    &= \|\boldsymbol{\mu}_r-\boldsymbol{\mu}_e\|_2^2 \\
    &\quad + \operatorname{Tr}\left(
        \Sigma_r+\Sigma_e
        -2(\Sigma_r\Sigma_e)^{1/2}
    \right).
\end{aligned}
\label{eq:app-finite-population-fad}
\end{equation}

For the purposes of evaluating the four estimators, 
we now sample from $\mathcal{E}$. Let $J_k$ denote 
the index of the recording selected on the $k$-th 
draw. Since recordings are sampled uniformly with 
replacement, we have:

\begin{equation}
    \mathbb{P}(J_k=j)=\frac{1}{K_e},
    \qquad j=1,\ldots,K_e.
\end{equation}

The recording indices $J_1,\ldots,J_K$ are drawn 
independently. For each recording drawn, we retain 
all $T$ of its embeddings. The embeddings in the 
resulting sample $\mathcal{X}$ are therefore given by:

\begin{equation}
    \mathbf{x}_{k,t}=\mathbf{e}_{J_k,t},
    \qquad
    \begin{aligned}
        k&=1,\ldots,K,\\
        t&=1,\ldots,T.
    \end{aligned}
\end{equation}

The sample mean of the evaluation embeddings is 
then given by:

\begin{equation}
\begin{aligned}
    \bar{\mathbf{x}}
    &= \frac{1}{KT}
        \sum_{k=1}^{K}\sum_{t=1}^{T}
        \mathbf{x}_{k,t} \\
    &= \frac{1}{KT}
        \sum_{k=1}^{K}\sum_{t=1}^{T}
        \mathbf{e}_{J_k,t}.
\end{aligned}
\end{equation}

Similarly, the covariance matrix of the empirical 
distribution associated with this sample is:

\begin{equation}
\begin{aligned}
    \Sigma_{\mathrm{emp}}
    &= \frac{1}{KT}
        \sum_{k=1}^{K}\sum_{t=1}^{T}
        (\mathbf{x}_{k,t}-\bar{\mathbf{x}}) \\
    &\qquad \cdot
        (\mathbf{x}_{k,t}-\bar{\mathbf{x}})^\top.
\end{aligned}
\end{equation}

Recall from Appendix~\ref{app:empirical-distribution} 
that the FAD of this empirical distribution is given by:

\begin{equation}
\begin{aligned}
    D_{\mathrm{emp}}
    &= \|\boldsymbol{\mu}_r-\bar{\mathbf{x}}\|_2^2 \\
    &\quad + \operatorname{Tr}\left(
        \Sigma_r+\Sigma_{\mathrm{emp}}
        -2(\Sigma_r\Sigma_{\mathrm{emp}})^{1/2}
    \right).
\end{aligned}
\end{equation}

The difference between $D_{\mathrm{true}}$ and 
$D_{\mathrm{emp}}$ in this experiment therefore 
originates from sampling recordings from 
$\mathcal{E}$. The reference mean and covariance 
matrix remain fixed throughout.

Furthermore, recall from 
(\ref{eq:app-conditional-fad-limit}) that increasing 
the number of embeddings resampled from 
$\mathcal{X}$ gives:

\begin{equation}
    \widehat{D}(n)
    \xrightarrow[n\rightarrow\infty]{\mathrm{a.s.}}
    D_{\mathrm{emp}}.
\end{equation}

Consequently, the same error decomposition developed 
in (\ref{eq:app-total-error}) applies to this 
experiment:

\begin{equation}
\begin{aligned}
    \widehat{D}_\infty-D_{\mathrm{true}}
    &= (\widehat{D}_\infty-D_{\mathrm{emp}}) \\
    &\quad +(D_{\mathrm{emp}}-D_{\mathrm{true}}).
\end{aligned}
\end{equation}

For the real-audio experiment using ESC-50 \cite{piczak2015esc}, 
following source deduplication, we have $K_r=613$, $K_e=911$, 
$T=5$, and $d=128$. Substitution of the population 
mean vectors and covariance matrices into 
(\ref{eq:app-finite-population-fad}) gives a 
finite-population FAD of $0.291479$.

The rationale for constructing the experiment in 
this way is that we can evaluate the accuracy of 
the four estimators using real audio embeddings 
without requiring knowledge of their underlying 
probability distributions. As with the controlled 
experiment, the target remains fixed across trials, 
and is obtained independently of the four 
estimation procedures.


\section{Bootstrap Bias Correction}
\label{app:bootstrap}

\subsection{Derivation of Bootstrap Bias Correction}
\label{app:bootstrap-derivation}

Recall that the bias of an estimator can be expressed 
as the difference between the expected value of the 
estimator and the true value of the quantity being 
estimated. Let $D_{\mathrm{sample}}$ denote the ordinary 
FAD calculated from the observed corpus $\mathcal{X}$. 
The bias of this estimator is given by:

\begin{equation}
    b = \mathbb{E}[D_{\mathrm{sample}}]
        -D_{\mathrm{true}}.
    \label{eq:app-ordinary-fad-bias}
\end{equation}

If the bias were known, we could correct 
$D_{\mathrm{sample}}$ by subtracting $b$ from it. 
Denoting this corrected estimator by $D_{\mathrm{corr}}$, 
we have:

\begin{equation}
    D_{\mathrm{corr}}
    = D_{\mathrm{sample}}-b.
\end{equation}

Taking the expected value of both sides gives:

\begin{equation}
\begin{aligned}
    \mathbb{E}[D_{\mathrm{corr}}]
    &= \mathbb{E}[D_{\mathrm{sample}}-b] \\
    &= \mathbb{E}[D_{\mathrm{sample}}]-b \\
    &= \mathbb{E}[D_{\mathrm{sample}}] \\
    &\quad -
        \left(
            \mathbb{E}[D_{\mathrm{sample}}]
            -D_{\mathrm{true}}
        \right) \\
    &= D_{\mathrm{true}}.
\end{aligned}
\end{equation}

Therefore, if the true bias were known, the resulting 
estimator would be unbiased. The problem however is 
that in practice we do not know $D_{\mathrm{true}}$ 
or the expected value of $D_{\mathrm{sample}}$. 
The purpose of the bootstrap procedure is to obtain 
an estimate of this bias using only the observed 
corpus \cite{efron1992bootstrap}.

Recall from Appendix~\ref{app:empirical-distribution} 
that we can treat the observed corpus as an empirical 
population, whose FAD relative to the fixed reference 
is given by $D_{\mathrm{emp}}$. We now generate samples 
from this empirical population using a specified 
bootstrap resampling scheme.

Let $\mathcal{X}^{*(b)}$ denote the $b$-th bootstrap 
replicate of the observed corpus, and let 
$D_{\mathrm{boot}}^{(b)}$ denote the FAD calculated 
from this replicate. The bootstrap analogue of 
(\ref{eq:app-ordinary-fad-bias}) is then given by:

\begin{equation}
    b^*(\mathcal{X})
    = \mathbb{E}_*[D_{\mathrm{boot}}\mid\mathcal{X}]
        -D_{\mathrm{emp}},
    \label{eq:app-conditional-bootstrap-bias}
\end{equation}

where $\mathbb{E}_*$ denotes expectation with respect 
to the bootstrap resampling procedure, conditional 
on the observed corpus.

Notice that in 
(\ref{eq:app-conditional-bootstrap-bias}), the role 
of $D_{\mathrm{true}}$ in 
(\ref{eq:app-ordinary-fad-bias}) is now taken by 
$D_{\mathrm{emp}}$. Unlike $D_{\mathrm{true}}$, 
$D_{\mathrm{emp}}$ can be calculated directly from 
the available embeddings.

To estimate the first term in 
(\ref{eq:app-conditional-bootstrap-bias}), we 
generate $B$ bootstrap replicates and calculate 
the average of their FAD values:

\begin{equation}
    \bar{D}_{\mathrm{boot}}
    = \frac{1}{B}\sum_{b=1}^{B}
        D_{\mathrm{boot}}^{(b)}.
    \label{eq:app-bootstrap-average}
\end{equation}

Substituting this average for the conditional 
expectation in 
(\ref{eq:app-conditional-bootstrap-bias}) gives 
the following estimate of the bootstrap bias:

\begin{equation}
    \widehat{b}_{\mathrm{boot}}
    = \frac{1}{B}\sum_{b=1}^{B}
        D_{\mathrm{boot}}^{(b)}
        -D_{\mathrm{emp}}.
    \label{eq:app-bootstrap-bias-estimate}
\end{equation}

We can now apply the same correction procedure 
described earlier, except that we subtract the 
estimated bias rather than the true bias. Denoting 
the resulting estimator by $\widehat{D}_{\mathrm{BC}}$, 
we have:

\begin{equation}
\begin{aligned}
    \widehat{D}_{\mathrm{BC}}
    &= D_{\mathrm{sample}}
        -\widehat{b}_{\mathrm{boot}} \\
    &= D_{\mathrm{sample}}
        -\left(
            \frac{1}{B}\sum_{b=1}^{B}
                D_{\mathrm{boot}}^{(b)}
            -D_{\mathrm{emp}}
        \right) \\
    &= D_{\mathrm{sample}}+D_{\mathrm{emp}}
        -\frac{1}{B}\sum_{b=1}^{B}
            D_{\mathrm{boot}}^{(b)}.
\end{aligned}
\end{equation}

Therefore, we obtain:

\begin{equation}
    \boxed{
        \widehat{D}_{\mathrm{BC}}
        = D_{\mathrm{sample}}+D_{\mathrm{emp}}
        -\frac{1}{B}\sum_{b=1}^{B}
            D_{\mathrm{boot}}^{(b)}
    }.
    \label{eq:app-bootstrap-correction}
\end{equation}

This is the expression used for bootstrap bias 
correction in the main paper.

To examine the bias of the corrected estimator, 
we take the expectation of both sides of 
$\widehat{D}_{\mathrm{BC}}
=D_{\mathrm{sample}}-\widehat{b}_{\mathrm{boot}}$:

\begin{equation}
\begin{aligned}
    \mathbb{E}[\widehat{D}_{\mathrm{BC}}]
    &= \mathbb{E}[D_{\mathrm{sample}}]
        -\mathbb{E}[\widehat{b}_{\mathrm{boot}}].
\end{aligned}
\end{equation}

Subtracting $D_{\mathrm{true}}$ from both sides gives:

\begin{equation}
\begin{aligned}
    \operatorname{Bias}(\widehat{D}_{\mathrm{BC}})
    &= \mathbb{E}[D_{\mathrm{sample}}]
        -D_{\mathrm{true}} \\
    &\quad -\mathbb{E}[\widehat{b}_{\mathrm{boot}}] \\
    &= b-\mathbb{E}[\widehat{b}_{\mathrm{boot}}].
\end{aligned}
\label{eq:app-remaining-bootstrap-bias}
\end{equation}

The expectation here is taken over both the sampling 
of the original corpus and the subsequent bootstrap 
resampling procedure. It follows that the corrected 
estimator is unbiased if:

\begin{equation}
    \mathbb{E}[\widehat{b}_{\mathrm{boot}}]=b.
\end{equation}

There is no guarantee however that the bootstrap 
procedure will satisfy this condition.

Of interest in this study is how the choice of 
resampling unit affects the estimation of the bias. 
In particular, we consider two cases: resampling 
individual embeddings, and resampling entire 
recordings. Although the expression for the 
corrected estimator is the same in both cases, 
the distributions of the bootstrap replicates 
need not be the same when there is dependence 
between embeddings from the same recording. 
We examine these two resampling procedures in 
the following sections.

\subsection{Frame-Level Bootstrap}
\label{app:frame-bootstrap}

Recall that the observed corpus $\mathcal{X}$ consists 
of $K$ recordings, each containing $T$ embeddings, 
giving a total of $N=KT$ embeddings. In the frame-level 
bootstrap, we sample $N$ individual embeddings with 
replacement from $\mathcal{X}$, following the ordinary 
nonparametric bootstrap procedure \cite{efron1992bootstrap}.

Let $I_j^{(b)}$ denote the index of the embedding 
selected on the $j$-th draw of bootstrap replicate 
$b$. Since each embedding has an equal probability 
of being selected, we have:

\begin{equation}
    \mathbb{P}_*(I_j^{(b)}=i\mid\mathcal{X})
    = \frac{1}{N},
    \qquad i=1,\ldots,N.
\end{equation}

The indices $I_1^{(b)},\ldots,I_N^{(b)}$ are drawn 
independently. Denoting the resulting embeddings by:

\begin{equation}
    \mathbf{Y}_j^{*(b)}=\mathbf{x}_{I_j^{(b)}},
    \qquad j=1,\ldots,N,
\end{equation}

the $b$-th bootstrap replicate can be expressed as:

\begin{equation}
    \mathcal{X}_{\mathrm{frame}}^{*(b)}
    = (\mathbf{Y}_1^{*(b)},\ldots,
       \mathbf{Y}_N^{*(b)}).
\end{equation}

From the results of 
Appendix~\ref{app:empirical-distribution}, 
the conditional mean and covariance matrix of each 
resampled embedding are given by:

\begin{equation}
    \mathbb{E}_*[\mathbf{Y}_j^{*(b)}\mid\mathcal{X}]
    = \bar{\mathbf{x}},
\end{equation}

and:

\begin{equation}
    \operatorname{Cov}_*
    (\mathbf{Y}_j^{*(b)}\mid\mathcal{X})
    = \Sigma_{\mathrm{emp}}.
\end{equation}

Furthermore, since the embedding indices are sampled 
independently, the conditional covariance between any 
two different draws is zero:

\begin{equation}
    \operatorname{Cov}_*
    (\mathbf{Y}_j^{*(b)},\mathbf{Y}_{l}^{*(b)}
    \mid\mathcal{X})
    = \mathbf{0}_{d\times d},
    \qquad j\neq l.
    \label{eq:app-frame-cross-covariance}
\end{equation}

We can therefore express the conditional covariance 
between any two draws within a bootstrap replicate as:

\begin{equation}
    \operatorname{Cov}_*
    (\mathbf{Y}_j^{*(b)},\mathbf{Y}_{l}^{*(b)}
    \mid\mathcal{X})
    =
    \begin{cases}
        \Sigma_{\mathrm{emp}}, & j=l, \\
        \mathbf{0}_{d\times d}, & j\neq l.
    \end{cases}
\end{equation}

Of interest now is the covariance matrix of the 
mean vector calculated from the bootstrap replicate. 
The mean vector is given by:

\begin{equation}
    \bar{\mathbf{Y}}_{\mathrm{frame}}^{*(b)}
    = \frac{1}{N}\sum_{j=1}^{N}
        \mathbf{Y}_j^{*(b)}.
\end{equation}

First, consider its conditional expected value:

\begin{equation}
\begin{aligned}
    &\mathbb{E}_*[
        \bar{\mathbf{Y}}_{\mathrm{frame}}^{*(b)}
        \mid\mathcal{X}] \\
    &= \frac{1}{N}\sum_{j=1}^{N}
        \mathbb{E}_*[
            \mathbf{Y}_j^{*(b)}\mid\mathcal{X}] \\
    &= \frac{1}{N}\sum_{j=1}^{N}
        \bar{\mathbf{x}} \\
    &= \bar{\mathbf{x}}.
\end{aligned}
\end{equation}

Next, consider the conditional covariance matrix 
of this mean vector:

\begin{equation}
\begin{aligned}
    &\operatorname{Cov}_*
    (\bar{\mathbf{Y}}_{\mathrm{frame}}^{*(b)}
    \mid\mathcal{X}) \\
    &= \operatorname{Cov}_*
        \left(
            \frac{1}{N}\sum_{j=1}^{N}
            \mathbf{Y}_j^{*(b)}
            \mid\mathcal{X}
        \right) \\
    &= \frac{1}{N^2}
        \sum_{j=1}^{N}\sum_{l=1}^{N}
        \operatorname{Cov}_*
        (\mathbf{Y}_j^{*(b)},\mathbf{Y}_l^{*(b)}
        \mid\mathcal{X}).
\end{aligned}
\end{equation}

We can separate the terms in the double summation 
into those where $j=l$, and those where $j\neq l$. 
This gives:

\begin{equation}
\begin{aligned}
    &\operatorname{Cov}_*
    (\bar{\mathbf{Y}}_{\mathrm{frame}}^{*(b)}
    \mid\mathcal{X}) \\
    &= \frac{1}{N^2}\Bigg(
        \sum_{j=1}^{N}
        \operatorname{Cov}_*
        (\mathbf{Y}_j^{*(b)}\mid\mathcal{X}) \\
    &\qquad +
        \sum_{j=1}^{N}
        \sum_{\substack{l=1\\l\neq j}}^{N}
        \operatorname{Cov}_*
        (\mathbf{Y}_j^{*(b)},\mathbf{Y}_l^{*(b)}
        \mid\mathcal{X})
    \Bigg).
\end{aligned}
\end{equation}

From (\ref{eq:app-frame-cross-covariance}), all terms 
in the second summation are zero. Furthermore, each 
of the $N$ terms in the first summation is equal 
to $\Sigma_{\mathrm{emp}}$. Therefore:

\begin{equation}
\begin{aligned}
    &\operatorname{Cov}_*
    (\bar{\mathbf{Y}}_{\mathrm{frame}}^{*(b)}
    \mid\mathcal{X}) \\
    &= \frac{1}{N^2}\sum_{j=1}^{N}
        \Sigma_{\mathrm{emp}} \\
    &= \frac{N}{N^2}\Sigma_{\mathrm{emp}} \\
    &= \frac{1}{N}\Sigma_{\mathrm{emp}}.
\end{aligned}
\end{equation}

Since $N=KT$, we can also express this result in 
terms of the number of recordings and the number 
of embeddings per recording:

\begin{equation}
    \boxed{
        \operatorname{Cov}_*
        (\bar{\mathbf{Y}}_{\mathrm{frame}}^{*(b)}
        \mid\mathcal{X})
        = \frac{\Sigma_{\mathrm{emp}}}{KT}
    }.
    \label{eq:app-frame-bootstrap-mean-covariance}
\end{equation}

Recall from (\ref{eq:app-general-covariance}) that 
in the controlled dependence model, the covariance 
between two different embeddings from the same 
recording is $s^2\rho I_d$. In contrast, in the 
frame-level bootstrap, the conditional covariance 
between any two different draws is zero, regardless 
of which recordings the selected embeddings originate 
from.

Therefore, although the frame-level bootstrap samples 
from the empirical distribution of the embeddings, 
it does not reproduce the dependence between 
embeddings from the same recording.

For each of the $B$ bootstrap replicates, we calculate 
FAD relative to the fixed reference, denoted by:

\begin{equation}
    D_{\mathrm{frame}}^{*(b)}
    = D(\mathcal{R},\mathcal{X}_{\mathrm{frame}}^{*(b)}).
\end{equation}

Substitution into the general bias correction 
expression in (\ref{eq:app-bootstrap-correction}) 
gives the frame-level corrected estimator:

\begin{equation}
\begin{aligned}
    \widehat{D}_{\mathrm{frame}}
    &= D_{\mathrm{sample}}+D_{\mathrm{emp}} \\
    &\quad -\frac{1}{B}\sum_{b=1}^{B}
        D_{\mathrm{frame}}^{*(b)}.
\end{aligned}
\label{eq:app-frame-bootstrap-correction}
\end{equation}

The concern with this approach is that the original 
corpus was obtained by sampling recordings, whereas 
the bootstrap replicates are obtained by sampling 
individual embeddings. When there is dependence 
between embeddings within a recording, these two 
sampling procedures need not produce the same 
sampling variability. This motivates the second 
resampling scheme considered in this study, where 
the recording rather than the individual embedding 
is used as the resampling unit.

\subsection{Recording-Level Bootstrap}
\label{app:recording-bootstrap}

In contrast to the frame-level bootstrap, we now 
sample entire recordings with replacement from the 
observed corpus $\mathcal{X}$, following the cluster 
bootstrap procedure \cite{field2007bootstrapping}. 
For each recording selected, we retain all $T$ of 
its embeddings.

Let $J_k^{(b)}$ denote the index of the recording 
selected on the $k$-th draw of bootstrap replicate 
$b$. Since each recording has an equal probability 
of being selected, we have:

\begin{equation}
    \mathbb{P}_*(J_k^{(b)}=i\mid\mathcal{X})
    = \frac{1}{K},
    \qquad i=1,\ldots,K.
\end{equation}

The indices $J_1^{(b)},\ldots,J_K^{(b)}$ are drawn 
independently. The embeddings of the $k$-th recording 
drawn are then given by:

\begin{equation}
    \mathbf{Y}_{k,t}^{*(b)}
    = \mathbf{x}_{J_k^{(b)},t},
    \qquad
    \begin{aligned}
        k&=1,\ldots,K,\\
        t&=1,\ldots,T.
    \end{aligned}
\end{equation}

Notice that for a given $k$, the recording index 
$J_k^{(b)}$ is the same for all $T$ embeddings. 
Consequently, the embeddings belonging to a 
particular recording are resampled together.

Before considering the mean vector of the bootstrap 
replicate, let us first define the mean vector of 
the $i$-th recording in the original corpus:

\begin{equation}
    \bar{\mathbf{x}}_i
    = \frac{1}{T}\sum_{t=1}^{T}\mathbf{x}_{i,t}.
    \label{eq:app-recording-mean}
\end{equation}

The mean vector of the original corpus can then 
be expressed as:

\begin{equation}
\begin{aligned}
    \bar{\mathbf{x}}
    &= \frac{1}{KT}
        \sum_{i=1}^{K}\sum_{t=1}^{T}
        \mathbf{x}_{i,t} \\
    &= \frac{1}{K}\sum_{i=1}^{K}
        \left(
            \frac{1}{T}\sum_{t=1}^{T}
            \mathbf{x}_{i,t}
        \right) \\
    &= \frac{1}{K}\sum_{i=1}^{K}
        \bar{\mathbf{x}}_i.
\end{aligned}
\label{eq:app-mean-of-recording-means}
\end{equation}

Similarly, the mean vector of the $k$-th recording 
drawn in bootstrap replicate $b$ is given by:

\begin{equation}
\begin{aligned}
    \bar{\mathbf{Y}}_k^{*(b)}
    &= \frac{1}{T}\sum_{t=1}^{T}
        \mathbf{Y}_{k,t}^{*(b)} \\
    &= \frac{1}{T}\sum_{t=1}^{T}
        \mathbf{x}_{J_k^{(b)},t} \\
    &= \bar{\mathbf{x}}_{J_k^{(b)}}.
\end{aligned}
\end{equation}

Taking the conditional expectation of this expression 
gives:

\begin{equation}
\begin{aligned}
    \mathbb{E}_*[
        \bar{\mathbf{Y}}_k^{*(b)}
        \mid\mathcal{X}]
    &= \sum_{i=1}^{K}
        \bar{\mathbf{x}}_i
        \mathbb{P}_*(J_k^{(b)}=i\mid\mathcal{X}) \\
    &= \frac{1}{K}\sum_{i=1}^{K}
        \bar{\mathbf{x}}_i \\
    &= \bar{\mathbf{x}}.
\end{aligned}
\end{equation}

The conditional covariance matrix of 
$\bar{\mathbf{Y}}_k^{*(b)}$ is therefore:

\begin{equation}
\begin{aligned}
    &\operatorname{Cov}_*
        (\bar{\mathbf{Y}}_k^{*(b)}\mid\mathcal{X}) \\
    &= \mathbb{E}_*\left[
        (\bar{\mathbf{Y}}_k^{*(b)}-\bar{\mathbf{x}})
        \right. \\
    &\qquad \left.
        \cdot
        (\bar{\mathbf{Y}}_k^{*(b)}-\bar{\mathbf{x}})^\top
        \mid\mathcal{X}
    \right] \\
    &= \frac{1}{K}\sum_{i=1}^{K}
        (\bar{\mathbf{x}}_i-\bar{\mathbf{x}})
        (\bar{\mathbf{x}}_i-\bar{\mathbf{x}})^\top.
\end{aligned}
\end{equation}

Let $\Sigma_{\mathrm{rec}}$ denote the empirical 
covariance matrix of the recording mean vectors:

\begin{equation}
    \Sigma_{\mathrm{rec}}
    = \frac{1}{K}\sum_{i=1}^{K}
        (\bar{\mathbf{x}}_i-\bar{\mathbf{x}})
        (\bar{\mathbf{x}}_i-\bar{\mathbf{x}})^\top.
    \label{eq:app-recording-mean-empirical-covariance}
\end{equation}

We now consider the mean vector calculated from 
all $KT$ embeddings in bootstrap replicate $b$:

\begin{equation}
\begin{aligned}
    \bar{\mathbf{Y}}_{\mathrm{rec}}^{*(b)}
    &= \frac{1}{KT}
        \sum_{k=1}^{K}\sum_{t=1}^{T}
        \mathbf{Y}_{k,t}^{*(b)} \\
    &= \frac{1}{K}\sum_{k=1}^{K}
        \left(
            \frac{1}{T}\sum_{t=1}^{T}
            \mathbf{Y}_{k,t}^{*(b)}
        \right) \\
    &= \frac{1}{K}\sum_{k=1}^{K}
        \bar{\mathbf{Y}}_k^{*(b)}.
\end{aligned}
\end{equation}

Its conditional expected value is given by:

\begin{equation}
\begin{aligned}
    &\mathbb{E}_*[
        \bar{\mathbf{Y}}_{\mathrm{rec}}^{*(b)}
        \mid\mathcal{X}] \\
    &= \frac{1}{K}\sum_{k=1}^{K}
        \mathbb{E}_*[
            \bar{\mathbf{Y}}_k^{*(b)}
            \mid\mathcal{X}] \\
    &= \frac{1}{K}\sum_{k=1}^{K}
        \bar{\mathbf{x}} \\
    &= \bar{\mathbf{x}}.
\end{aligned}
\end{equation}

Since recording indices are sampled independently, 
the conditional covariance between the mean vectors 
of two different recording draws is zero:

\begin{equation}
    \operatorname{Cov}_*
    (\bar{\mathbf{Y}}_k^{*(b)},
     \bar{\mathbf{Y}}_l^{*(b)}
     \mid\mathcal{X})
    = \mathbf{0}_{d\times d},
    \qquad k\neq l.
    \label{eq:app-recording-bootstrap-cross-covariance}
\end{equation}

We can now derive the conditional covariance matrix 
of the mean vector of the bootstrap replicate:

\begin{equation}
\begin{aligned}
    &\operatorname{Cov}_*
        (\bar{\mathbf{Y}}_{\mathrm{rec}}^{*(b)}
        \mid\mathcal{X}) \\
    &= \operatorname{Cov}_*
        \left(
            \frac{1}{K}\sum_{k=1}^{K}
            \bar{\mathbf{Y}}_k^{*(b)}
            \mid\mathcal{X}
        \right) \\
    &= \frac{1}{K^2}
        \sum_{k=1}^{K}\sum_{l=1}^{K}
        \operatorname{Cov}_*
        (\bar{\mathbf{Y}}_k^{*(b)},
         \bar{\mathbf{Y}}_l^{*(b)}
         \mid\mathcal{X}).
\end{aligned}
\end{equation}

As in Appendix~\ref{app:frame-bootstrap}, we can 
separate the terms in the double summation into 
those where $k=l$, and those where $k\neq l$:

\begin{equation}
\begin{aligned}
    &\operatorname{Cov}_*
        (\bar{\mathbf{Y}}_{\mathrm{rec}}^{*(b)}
        \mid\mathcal{X}) \\
    &= \frac{1}{K^2}\Bigg(
        \sum_{k=1}^{K}
        \operatorname{Cov}_*
        (\bar{\mathbf{Y}}_k^{*(b)}
        \mid\mathcal{X}) \\
    &\qquad +
        \sum_{k=1}^{K}
        \sum_{\substack{l=1\\l\neq k}}^{K}
        \operatorname{Cov}_*
        (\bar{\mathbf{Y}}_k^{*(b)},
         \bar{\mathbf{Y}}_l^{*(b)}
         \mid\mathcal{X})
    \Bigg).
\end{aligned}
\end{equation}

From (\ref{eq:app-recording-bootstrap-cross-covariance}), 
the terms in the second summation are zero. Each 
term in the first summation is equal to 
$\Sigma_{\mathrm{rec}}$. Therefore:

\begin{equation}
\begin{aligned}
    &\operatorname{Cov}_*
        (\bar{\mathbf{Y}}_{\mathrm{rec}}^{*(b)}
        \mid\mathcal{X}) \\
    &= \frac{1}{K^2}\sum_{k=1}^{K}
        \Sigma_{\mathrm{rec}} \\
    &= \frac{K}{K^2}\Sigma_{\mathrm{rec}} \\
    &= \frac{1}{K}\Sigma_{\mathrm{rec}}.
\end{aligned}
\end{equation}

Thus, we obtain:

\begin{equation}
    \boxed{
        \operatorname{Cov}_*
        (\bar{\mathbf{Y}}_{\mathrm{rec}}^{*(b)}
        \mid\mathcal{X})
        = \frac{\Sigma_{\mathrm{rec}}}{K}
    }.
    \label{eq:app-recording-bootstrap-mean-covariance}
\end{equation}

It is of interest to compare this result with that 
obtained in 
(\ref{eq:app-frame-bootstrap-mean-covariance}) 
for the frame-level bootstrap:

\begin{equation}
\begin{aligned}
    \operatorname{Cov}_*
    (\bar{\mathbf{Y}}_{\mathrm{frame}}^{*(b)}
    \mid\mathcal{X})
    &= \frac{\Sigma_{\mathrm{emp}}}{KT}, \\
    \operatorname{Cov}_*
    (\bar{\mathbf{Y}}_{\mathrm{rec}}^{*(b)}
    \mid\mathcal{X})
    &= \frac{\Sigma_{\mathrm{rec}}}{K}.
\end{aligned}
\label{eq:app-bootstrap-covariance-comparison}
\end{equation}

Although both bootstrap replicates contain the same 
number of embeddings, the covariance matrices of 
their mean vectors are not necessarily equal. In 
the frame-level bootstrap, we use the empirical 
covariance matrix of all individual embeddings, 
whereas in the recording-level bootstrap, we use 
the empirical covariance matrix of the recording 
mean vectors.

Note that $\Sigma_{\mathrm{rec}}$ also depends on 
$T$, since the recording mean vectors are calculated 
using $T$ embeddings. We will examine the effects 
of varying $K$ and $T$ on the covariance of the 
original embedding mean under the controlled 
dependence model in Appendix~\ref{app:allocation}.

For each of the $B$ bootstrap replicates, we calculate 
FAD using all embeddings retained from the selected 
recordings. Let $\mathcal{X}_{\mathrm{rec}}^{*(b)}$ 
denote the resulting bootstrap replicate. Its FAD 
relative to the fixed reference is given by:

\begin{equation}
    D_{\mathrm{rec}}^{*(b)}
    = D(\mathcal{R},\mathcal{X}_{\mathrm{rec}}^{*(b)}).
\end{equation}

Substitution into 
(\ref{eq:app-bootstrap-correction}) gives the 
recording-level corrected estimator:

\begin{equation}
\begin{aligned}
    \widehat{D}_{\mathrm{rec}}
    &= D_{\mathrm{sample}}+D_{\mathrm{emp}} \\
    &\quad -\frac{1}{B}\sum_{b=1}^{B}
        D_{\mathrm{rec}}^{*(b)}.
\end{aligned}
\label{eq:app-recording-bootstrap-correction}
\end{equation}

Since the original corpus was obtained by sampling 
recordings, the recording-level bootstrap more 
closely reproduces the original sampling procedure 
by retaining the embeddings within each recording 
together. Whether this results in a more accurate 
estimate of the finite-corpus bias of FAD is 
examined experimentally in the main paper.

\subsection{Covariance Denominator and Bias Correction}
\label{app:covariance-denominator}

Recall from (\ref{eq:app-empirical-covariance}) that 
the covariance matrix of the empirical distribution 
associated with the observed corpus $\mathcal{X}$ 
is given by:

\begin{equation}
    \Sigma_{\mathrm{emp}}
    = \frac{1}{N}\sum_{i=1}^{N}
        (\mathbf{x}_i-\bar{\mathbf{x}})
        (\mathbf{x}_i-\bar{\mathbf{x}})^\top.
\end{equation}

Here, we use $N$ in the denominator since we are 
treating the observed corpus as an empirical 
population. Now consider the sample covariance 
matrix calculated using denominator $N-1$:

\begin{equation}
    \Sigma_{\mathrm{sample}}
    = \frac{1}{N-1}\sum_{i=1}^{N}
        (\mathbf{x}_i-\bar{\mathbf{x}})
        (\mathbf{x}_i-\bar{\mathbf{x}})^\top.
\end{equation}

For $N>1$, we can express $\Sigma_{\mathrm{sample}}$ 
in terms of $\Sigma_{\mathrm{emp}}$ as follows:

\begin{equation}
\begin{aligned}
    \Sigma_{\mathrm{sample}}
    &= \frac{N}{N-1}
        \left(
            \frac{1}{N}\sum_{i=1}^{N}
            (\mathbf{x}_i-\bar{\mathbf{x}})
            (\mathbf{x}_i-\bar{\mathbf{x}})^\top
        \right) \\
    &= \frac{N}{N-1}\Sigma_{\mathrm{emp}}.
\end{aligned}
\label{eq:app-covariance-denominator-relation}
\end{equation}

Although both covariance matrices are calculated 
using exactly the same embeddings, they differ by 
a multiplicative factor. Since FAD is a function of 
the mean vectors and covariance matrices, the 
resulting FAD values need not be equal.

To examine the effect of this factor on FAD, let:

\begin{equation}
    c_N=\frac{N}{N-1}.
\end{equation}

From (\ref{eq:app-covariance-denominator-relation}), 
we therefore have:

\begin{equation}
    \Sigma_{\mathrm{sample}}
    = c_N\Sigma_{\mathrm{emp}}.
\end{equation}

Using the symmetric form of the covariance term 
\cite{rippl2016limit}, the FAD calculated using the 
empirical covariance matrix is given by:

\begin{equation}
\begin{aligned}
    D_{\mathrm{emp}}
    &= \|\boldsymbol{\mu}_r-\bar{\mathbf{x}}\|_2^2 \\
    &\quad + \operatorname{Tr}\left(
        \Sigma_r+\Sigma_{\mathrm{emp}}
        -2A^{1/2}
    \right),
\end{aligned}
\end{equation}

where we have defined:

\begin{equation}
    A=\Sigma_r^{1/2}
        \Sigma_{\mathrm{emp}}
        \Sigma_r^{1/2}.
\end{equation}

Similarly, the FAD calculated using covariance 
denominator $N-1$ is given by:

\begin{equation}
\begin{aligned}
    D_{\mathrm{sample}}
    &= \|\boldsymbol{\mu}_r-\bar{\mathbf{x}}\|_2^2 \\
    &\quad + \operatorname{Tr}\Big(
        \Sigma_r+\Sigma_{\mathrm{sample}} \\
    &\qquad -2\left(
        \Sigma_r^{1/2}
        \Sigma_{\mathrm{sample}}
        \Sigma_r^{1/2}
        \right)^{1/2}
    \Big).
\end{aligned}
\end{equation}

Substituting 
$\Sigma_{\mathrm{sample}}=c_N\Sigma_{\mathrm{emp}}$ 
into this expression gives:

\begin{equation}
\begin{aligned}
    D_{\mathrm{sample}}
    &= \|\boldsymbol{\mu}_r-\bar{\mathbf{x}}\|_2^2 \\
    &\quad + \operatorname{Tr}\Big(
        \Sigma_r+c_N\Sigma_{\mathrm{emp}} \\
    &\qquad -2\left(
        c_N\Sigma_r^{1/2}
        \Sigma_{\mathrm{emp}}
        \Sigma_r^{1/2}
        \right)^{1/2}
    \Big) \\
    &= \|\boldsymbol{\mu}_r-\bar{\mathbf{x}}\|_2^2 \\
    &\quad + \operatorname{Tr}\left(
        \Sigma_r+c_N\Sigma_{\mathrm{emp}}
        -2(c_NA)^{1/2}
    \right).
\end{aligned}
\end{equation}

Since $c_N$ is a positive scalar and $A$ is positive 
semidefinite, we have:

\begin{equation}
    (c_NA)^{1/2}=\sqrt{c_N}A^{1/2}.
\end{equation}

Therefore:

\begin{equation}
\begin{aligned}
    D_{\mathrm{sample}}
    &= \|\boldsymbol{\mu}_r-\bar{\mathbf{x}}\|_2^2 \\
    &\quad + \operatorname{Tr}\left(
        \Sigma_r+c_N\Sigma_{\mathrm{emp}}
        -2\sqrt{c_N}A^{1/2}
    \right).
\end{aligned}
\end{equation}

We can now calculate the difference between 
$D_{\mathrm{sample}}$ and $D_{\mathrm{emp}}$. 
Notice that the mean-related terms and the reference 
covariance terms cancel, giving:

\begin{equation}
\begin{aligned}
    &D_{\mathrm{sample}}-D_{\mathrm{emp}} \\
    &= \operatorname{Tr}\Big(
        c_N\Sigma_{\mathrm{emp}}
        -2\sqrt{c_N}A^{1/2} \\
    &\qquad -\Sigma_{\mathrm{emp}}+2A^{1/2}
    \Big) \\
    &= \operatorname{Tr}\Big(
        (c_N-1)\Sigma_{\mathrm{emp}} \\
    &\qquad -2(\sqrt{c_N}-1)A^{1/2}
    \Big).
\end{aligned}
\end{equation}

By linearity of the trace, we obtain:

\begin{equation}
\begin{aligned}
    &D_{\mathrm{sample}}-D_{\mathrm{emp}} \\
    &= (c_N-1)\operatorname{Tr}(\Sigma_{\mathrm{emp}}) \\
    &\quad -2(\sqrt{c_N}-1)
        \operatorname{Tr}(A^{1/2}).
\end{aligned}
\label{eq:app-fad-denominator-difference}
\end{equation}

Thus, the change in covariance denominator affects 
the covariance-related contribution to FAD, but 
not the mean-related contribution. Furthermore, 
the difference in (\ref{eq:app-fad-denominator-difference}) 
is not necessarily positive, despite $c_N>1$.

Consider now the general bootstrap bias correction 
expression derived in 
(\ref{eq:app-bootstrap-correction}):

\begin{equation}
    \widehat{D}_{\mathrm{BC}}
    = D_{\mathrm{sample}}+D_{\mathrm{emp}}
        -\frac{1}{B}\sum_{b=1}^{B}
            D_{\mathrm{boot}}^{(b)}.
\end{equation}

In the primary controlled experiments, we use 
covariance denominator $N$ when calculating 
$D_{\mathrm{sample}}$ and $D_{\mathrm{boot}}^{(b)}$. 
Since $D_{\mathrm{emp}}$ also uses denominator $N$, 
we have:

\begin{equation}
    D_{\mathrm{sample}}=D_{\mathrm{emp}}.
\end{equation}

Substitution into the general correction expression 
gives:

\begin{equation}
\begin{aligned}
    \widehat{D}_{\mathrm{BC}}
    &= D_{\mathrm{sample}}+D_{\mathrm{sample}} \\
    &\quad -\frac{1}{B}\sum_{b=1}^{B}
        D_{\mathrm{boot}}^{(b)} \\
    &= 2D_{\mathrm{sample}}
        -\frac{1}{B}\sum_{b=1}^{B}
            D_{\mathrm{boot}}^{(b)}.
\end{aligned}
\label{eq:app-bootstrap-correction-denominator-n}
\end{equation}

For the real-audio experiments, however, we use 
denominator $N-1$ when calculating 
$D_{\mathrm{sample}}$ and $D_{\mathrm{boot}}^{(b)}$, 
while retaining denominator $N$ when calculating 
$D_{\mathrm{emp}}$. Consequently, we cannot in 
general make the substitution 
$D_{\mathrm{emp}}=D_{\mathrm{sample}}$, and must 
instead retain the general expression:

\begin{equation}
    \widehat{D}_{\mathrm{BC}}
    = D_{\mathrm{sample}}+D_{\mathrm{emp}}
        -\frac{1}{B}\sum_{b=1}^{B}
            D_{\mathrm{boot}}^{(b)}.
\end{equation}

Note that although the use of denominator $N-1$ 
gives an unbiased sample covariance estimator under 
independent and identically distributed observations, 
this property does not generally hold in the 
presence of within-recording dependence. Furthermore, 
even an unbiased covariance estimator does not 
necessarily give an unbiased estimate of FAD, due 
to the nonlinear dependence of FAD on the 
covariance matrix.

The general correction expression therefore allows 
us to account for the covariance denominator used 
by the original estimator, while retaining 
$D_{\mathrm{emp}}$ as the FAD of the empirical 
population from which the bootstrap samples are 
drawn.

\subsection{Equivalence for One Embedding per Recording}
\label{app:bootstrap-equivalence}

Consider the case where each recording in the 
observed corpus $\mathcal{X}$ contains only one 
embedding, i.e. $T=1$. The total number of embeddings 
in the corpus is therefore given by:

\begin{equation}
    N=KT=K.
\end{equation}

From Appendix~\ref{app:frame-bootstrap}, the 
frame-level bootstrap consists of sampling $N$ 
individual embeddings with replacement from 
$\mathcal{X}$. The probability of selecting the 
$i$-th embedding on a given draw is:

\begin{equation}
\begin{aligned}
    \mathbb{P}_*(I_j^{(b)}=i\mid\mathcal{X})
    &= \frac{1}{N} \\
    &= \frac{1}{K}.
\end{aligned}
\end{equation}

Similarly, from Appendix~\ref{app:recording-bootstrap}, 
the recording-level bootstrap consists of sampling 
$K$ recordings with replacement. The probability 
of selecting the $i$-th recording on a given draw 
is:

\begin{equation}
    \mathbb{P}_*(J_k^{(b)}=i\mid\mathcal{X})
    = \frac{1}{K}.
\end{equation}

Since each recording contains only one embedding, 
selecting an entire recording is equivalent to 
selecting its corresponding embedding. Furthermore, 
both resampling procedures now consist of $K$ 
independent draws.

For any sequence of indices $i_1,\ldots,i_K$, 
where $i_j\in\{1,\ldots,K\}$, the probability of 
obtaining this sequence under the frame-level 
bootstrap is:

\begin{equation}
\begin{aligned}
    &\mathbb{P}_*(I_1^{(b)}=i_1,\ldots,
        I_K^{(b)}=i_K\mid\mathcal{X}) \\
    &= \prod_{j=1}^{K}
        \mathbb{P}_*(I_j^{(b)}=i_j\mid\mathcal{X}) \\
    &= \prod_{j=1}^{K}\frac{1}{K} \\
    &= \frac{1}{K^K}.
\end{aligned}
\end{equation}

Similarly, under the recording-level bootstrap, 
we have:

\begin{equation}
\begin{aligned}
    &\mathbb{P}_*(J_1^{(b)}=i_1,\ldots,
        J_K^{(b)}=i_K\mid\mathcal{X}) \\
    &= \prod_{k=1}^{K}
        \mathbb{P}_*(J_k^{(b)}=i_k\mid\mathcal{X}) \\
    &= \prod_{k=1}^{K}\frac{1}{K} \\
    &= \frac{1}{K^K}.
\end{aligned}
\end{equation}

Therefore, any sequence of embeddings that can 
be obtained using the frame-level bootstrap can 
also be obtained with the same probability using 
the recording-level bootstrap.

Consequently, conditional on $\mathcal{X}$, the 
two bootstrap replicates are equal in distribution:

\begin{equation}
    \mathcal{X}_{\mathrm{frame}}^{*(b)}
    \overset{d}{=}
    \mathcal{X}_{\mathrm{rec}}^{*(b)}.
    \label{eq:app-bootstrap-replicate-equivalence}
\end{equation}

We can also examine this equivalence using the 
covariance expressions derived in 
Appendices~\ref{app:frame-bootstrap} and 
\ref{app:recording-bootstrap}.

Recall that the mean vector of the $i$-th 
recording is given by:

\begin{equation}
    \bar{\mathbf{x}}_i
    = \frac{1}{T}\sum_{t=1}^{T}\mathbf{x}_{i,t}.
\end{equation}

Substituting $T=1$ gives:

\begin{equation}
\begin{aligned}
    \bar{\mathbf{x}}_i
    &= \frac{1}{1}\sum_{t=1}^{1}\mathbf{x}_{i,t} \\
    &= \mathbf{x}_{i,1}.
\end{aligned}
\end{equation}

Recall from 
(\ref{eq:app-recording-mean-empirical-covariance}) 
that the empirical covariance matrix of the 
recording mean vectors is given by:

\begin{equation}
    \Sigma_{\mathrm{rec}}
    = \frac{1}{K}\sum_{i=1}^{K}
        (\bar{\mathbf{x}}_i-\bar{\mathbf{x}})
        (\bar{\mathbf{x}}_i-\bar{\mathbf{x}})^\top.
\end{equation}

Substituting 
$\bar{\mathbf{x}}_i=\mathbf{x}_{i,1}$ gives:

\begin{equation}
\begin{aligned}
    \Sigma_{\mathrm{rec}}
    &= \frac{1}{K}\sum_{i=1}^{K}
        (\mathbf{x}_{i,1}-\bar{\mathbf{x}})
        (\mathbf{x}_{i,1}-\bar{\mathbf{x}})^\top \\
    &= \Sigma_{\mathrm{emp}},
\end{aligned}
\end{equation}

where the last equality follows from $N=K$.

From (\ref{eq:app-frame-bootstrap-mean-covariance}), 
the conditional covariance matrix of the frame-level 
bootstrap mean is therefore:

\begin{equation}
\begin{aligned}
    \operatorname{Cov}_*
    (\bar{\mathbf{Y}}_{\mathrm{frame}}^{*(b)}
    \mid\mathcal{X})
    &= \frac{\Sigma_{\mathrm{emp}}}{KT} \\
    &= \frac{\Sigma_{\mathrm{emp}}}{K}.
\end{aligned}
\end{equation}

Similarly, from 
(\ref{eq:app-recording-bootstrap-mean-covariance}), 
we obtain:

\begin{equation}
\begin{aligned}
    \operatorname{Cov}_*
    (\bar{\mathbf{Y}}_{\mathrm{rec}}^{*(b)}
    \mid\mathcal{X})
    &= \frac{\Sigma_{\mathrm{rec}}}{K} \\
    &= \frac{\Sigma_{\mathrm{emp}}}{K}.
\end{aligned}
\end{equation}

Therefore, for $T=1$, the conditional covariance 
matrices of the bootstrap means are equal:

\begin{equation}
\begin{aligned}
    &\operatorname{Cov}_*
    (\bar{\mathbf{Y}}_{\mathrm{frame}}^{*(b)}
    \mid\mathcal{X}) \\
    &\quad =
    \operatorname{Cov}_*
    (\bar{\mathbf{Y}}_{\mathrm{rec}}^{*(b)}
    \mid\mathcal{X}).
\end{aligned}
\label{eq:app-bootstrap-covariance-equivalence}
\end{equation}

Furthermore, since FAD is calculated using the 
same fixed reference and covariance denominator 
in both cases, 
(\ref{eq:app-bootstrap-replicate-equivalence}) 
implies that:

\begin{equation}
    D_{\mathrm{frame}}^{*(b)}
    \overset{d}{=}
    D_{\mathrm{rec}}^{*(b)}
\end{equation}

conditional on the observed corpus.

Since $D_{\mathrm{sample}}$ and $D_{\mathrm{emp}}$ 
are also the same for both correction methods, 
independently generating $B$ replicates under 
each scheme gives:

\begin{equation}
    \boxed{
        \widehat{D}_{\mathrm{frame}}
        \overset{d}{=}
        \widehat{D}_{\mathrm{rec}},
        \qquad T=1.
    }
    \label{eq:app-bootstrap-estimator-equivalence}
\end{equation}

Note that the equality in 
(\ref{eq:app-bootstrap-estimator-equivalence}) 
is an equality in distribution. If the same 
sequence of resampling indices is used for both 
methods in each bootstrap replicate, then the 
resulting estimates are also numerically equal:

\begin{equation}
    \widehat{D}_{\mathrm{frame}}
    = \widehat{D}_{\mathrm{rec}},
    \qquad T=1.
\end{equation}

This result explains the equivalence of the two 
resampling schemes at $T=1$ in the recording 
allocation experiments. When each recording 
contains only one embedding, there are no 
within-recording relationships between different 
embeddings for the recording-level bootstrap 
to preserve.


\section{Recording and Embedding Allocation}
\label{app:allocation}

\subsection{Covariance of the Embedding Mean}
\label{app:mean-covariance}

Recall from (\ref{eq:app-dependence-model}) that 
the embeddings in the controlled dependence model 
are given by:

\begin{equation}
    \mathbf{x}_{k,t}
    = \boldsymbol{\delta}
    + s\left(
        \sqrt{\rho}\mathbf{u}_k
        + \sqrt{1-\rho}\boldsymbol{\epsilon}_{k,t}
    \right).
\end{equation}

For a corpus consisting of $K$ recordings, each 
containing $T$ embeddings, the mean vector of 
all embeddings is given by:

\begin{equation}
    \bar{\mathbf{x}}
    = \frac{1}{KT}\sum_{k=1}^{K}
        \sum_{t=1}^{T}\mathbf{x}_{k,t}.
    \label{eq:app-overall-embedding-mean}
\end{equation}

From (\ref{eq:app-marginal-mean}), we know that 
the expected value of each embedding is 
$\boldsymbol{\delta}$. Therefore, taking the 
expectation of (\ref{eq:app-overall-embedding-mean}) 
gives:

\begin{equation}
\begin{aligned}
    \mathbb{E}[\bar{\mathbf{x}}]
    &= \frac{1}{KT}\sum_{k=1}^{K}
        \sum_{t=1}^{T}
        \mathbb{E}[\mathbf{x}_{k,t}] \\
    &= \frac{1}{KT}\sum_{k=1}^{K}
        \sum_{t=1}^{T}\boldsymbol{\delta} \\
    &= \frac{KT}{KT}\boldsymbol{\delta} \\
    &= \boldsymbol{\delta}.
\end{aligned}
\label{eq:app-overall-mean-expectation}
\end{equation}

Thus, the embedding mean is an unbiased estimator 
of the population mean, regardless of the values 
of $K$, $T$, and $\rho$.

We now consider the covariance matrix of 
$\bar{\mathbf{x}}$. From 
(\ref{eq:app-overall-embedding-mean}), we have:

\begin{equation}
\begin{aligned}
    &\operatorname{Cov}(\bar{\mathbf{x}}) \\
    &= \operatorname{Cov}\left(
        \frac{1}{KT}\sum_{k=1}^{K}
        \sum_{t=1}^{T}\mathbf{x}_{k,t}
    \right) \\
    &= \frac{1}{K^2T^2}
        \sum_{k=1}^{K}\sum_{k'=1}^{K}
        \sum_{t=1}^{T}\sum_{t'=1}^{T}
        \operatorname{Cov}
        (\mathbf{x}_{k,t},\mathbf{x}_{k',t'}).
\end{aligned}
\label{eq:app-mean-covariance-expansion}
\end{equation}

Recall from (\ref{eq:app-general-covariance}) 
that the covariance between any two embeddings 
in the controlled dependence model is given by:

\begin{equation}
\begin{aligned}
    &\operatorname{Cov}
        (\mathbf{x}_{k,t},\mathbf{x}_{k',t'}) \\
    &=
    \begin{cases}
        s^2 I_d, & k=k',\ t=t', \\
        s^2\rho I_d, & k=k',\ t\neq t', \\
        \mathbf{0}_{d\times d}, & k\neq k'.
    \end{cases}
\end{aligned}
\end{equation}

We can therefore separate the terms in the 
summation in 
(\ref{eq:app-mean-covariance-expansion}) into 
three cases.

For the first case, where $k=k'$ and $t=t'$, 
we have:

\begin{equation}
\begin{aligned}
    &\sum_{k=1}^{K}\sum_{t=1}^{T}
        \operatorname{Cov}(\mathbf{x}_{k,t}) \\
    &= \sum_{k=1}^{K}\sum_{t=1}^{T}s^2 I_d \\
    &= KTs^2 I_d.
\end{aligned}
\label{eq:app-mean-covariance-diagonal}
\end{equation}

For the second case, where $k=k'$ and $t\neq t'$, 
we have:

\begin{equation}
\begin{aligned}
    &\sum_{k=1}^{K}\sum_{t=1}^{T}
        \sum_{\substack{t'=1\\t'\neq t}}^{T}
        \operatorname{Cov}
        (\mathbf{x}_{k,t},\mathbf{x}_{k,t'}) \\
    &= \sum_{k=1}^{K}\sum_{t=1}^{T}
        \sum_{\substack{t'=1\\t'\neq t}}^{T}
        s^2\rho I_d \\
    &= KT(T-1)s^2\rho I_d.
\end{aligned}
\label{eq:app-mean-covariance-within}
\end{equation}

Notice that for each recording, there are 
$T(T-1)$ ordered pairs of distinct embeddings. 
Since there are $K$ recordings, the total number 
of covariance terms in this case is $KT(T-1)$.

Finally, for the third case, where $k\neq k'$, 
we have:

\begin{equation}
\begin{aligned}
    &\sum_{k=1}^{K}
        \sum_{\substack{k'=1\\k'\neq k}}^{K}
        \sum_{t=1}^{T}\sum_{t'=1}^{T}
        \operatorname{Cov}
        (\mathbf{x}_{k,t},\mathbf{x}_{k',t'}) \\
    &= \mathbf{0}_{d\times d}.
\end{aligned}
\label{eq:app-mean-covariance-between}
\end{equation}

This follows from the independence between 
embeddings belonging to different recordings.

Substituting the results of 
(\ref{eq:app-mean-covariance-diagonal}),
(\ref{eq:app-mean-covariance-within}), and
(\ref{eq:app-mean-covariance-between}) into
(\ref{eq:app-mean-covariance-expansion}) gives:

\begin{equation}
\begin{aligned}
    &\operatorname{Cov}(\bar{\mathbf{x}}) \\
    &= \frac{1}{K^2T^2}\Big(
        KTs^2 I_d \\
    &\qquad +KT(T-1)s^2\rho I_d
        +\mathbf{0}_{d\times d}
    \Big) \\
    &= \frac{KTs^2}{K^2T^2}
        \left[1+(T-1)\rho\right]I_d \\
    &= \frac{s^2}{KT}
        \left[1+(T-1)\rho\right]I_d.
\end{aligned}
\end{equation}

Therefore, we obtain:

\begin{equation}
    \boxed{
        \operatorname{Cov}(\bar{\mathbf{x}})
        = \frac{s^2[1+(T-1)\rho]}{KT}I_d
    }.
    \label{eq:app-original-mean-covariance}
\end{equation}

This is the expression for the covariance of the 
embedding mean given in the main paper, and corresponds 
to the scalar random-effects variance expression 
derived in \cite{field2007bootstrapping}.

Of interest now is the case where there is no 
within-recording dependence, i.e. $\rho=0$. 
Substituting $\rho=0$ into 
(\ref{eq:app-original-mean-covariance}) gives:

\begin{equation}
\begin{aligned}
    \operatorname{Cov}(\bar{\mathbf{x}})
    &= \frac{s^2[1+(T-1)(0)]}{KT}I_d \\
    &= \frac{s^2}{KT}I_d \\
    &= \frac{s^2}{N}I_d.
\end{aligned}
\label{eq:app-independent-mean-covariance}
\end{equation}

In this case, the covariance of the embedding 
mean depends on the total number of embeddings, 
irrespective of how these embeddings are allocated 
among recordings.

When $\rho>0$ and $T>1$, however, the factor 
$1+(T-1)\rho$ in 
(\ref{eq:app-original-mean-covariance}) is greater 
than one. Consequently, for a given number of 
embeddings, the variance of each component of 
the embedding mean is greater than that obtained 
under independent embeddings.

We can also re-write 
(\ref{eq:app-original-mean-covariance}) as follows:

\begin{equation}
\begin{aligned}
    \operatorname{Cov}(\bar{\mathbf{x}})
    &= \frac{s^2}{KT}
        [1+T\rho-\rho]I_d \\
    &= \frac{s^2}{KT}
        [T\rho+(1-\rho)]I_d \\
    &= s^2\left(
        \frac{\rho}{K}
        +\frac{1-\rho}{KT}
    \right)I_d.
\end{aligned}
\label{eq:app-mean-covariance-alternative}
\end{equation}

Notice that in this expression, the first term 
depends on the number of recordings $K$, whereas 
the second term depends on the total number of 
embeddings $KT$. This suggests that increasing 
the number of recordings and increasing the 
number of embeddings within existing recordings 
need not have the same effect on the covariance 
of the estimated mean.

We examine these two cases separately in the 
following sections.

\subsection{Fixed Embedding Budget}
\label{app:fixed-n}

Consider the case where we fix the total number 
of embeddings $N$, while varying the number of 
recordings $K$ and the number of embeddings per 
recording $T$, such that:

\begin{equation}
    N=KT.
\end{equation}

Recall from (\ref{eq:app-original-mean-covariance}) 
that the covariance of the embedding mean is given 
by:

\begin{equation}
    \operatorname{Cov}(\bar{\mathbf{x}})
    = \frac{s^2[1+(T-1)\rho]}{KT}I_d.
\end{equation}

Since $KT=N$, we can re-write this expression as:

\begin{equation}
    \operatorname{Cov}(\bar{\mathbf{x}})
    = \frac{s^2}{N}[1+(T-1)\rho]I_d.
    \label{eq:app-fixed-n-covariance}
\end{equation}

Let us now consider two recording allocations 
$(K_1,T_1)$ and $(K_2,T_2)$, where:

\begin{equation}
    K_1T_1=K_2T_2=N.
\end{equation}

Furthermore, suppose that $K_1>K_2$. Since the 
total number of embeddings is the same for both 
allocations, we have:

\begin{equation}
\begin{aligned}
    T_1 &= \frac{N}{K_1}, \\
    T_2 &= \frac{N}{K_2}.
\end{aligned}
\end{equation}

Therefore, $T_1<T_2$.

Let $\bar{\mathbf{x}}^{(1)}$ and 
$\bar{\mathbf{x}}^{(2)}$ denote the embedding mean 
vectors obtained under the first and second 
allocations, respectively. From 
(\ref{eq:app-fixed-n-covariance}), their covariance 
matrices are given by:

\begin{equation}
\begin{aligned}
    \operatorname{Cov}(\bar{\mathbf{x}}^{(1)})
    &= \frac{s^2}{N}[1+(T_1-1)\rho]I_d, \\
    \operatorname{Cov}(\bar{\mathbf{x}}^{(2)})
    &= \frac{s^2}{N}[1+(T_2-1)\rho]I_d.
\end{aligned}
\end{equation}

We can now calculate the difference between these 
two covariance matrices:

\begin{equation}
\begin{aligned}
    &\operatorname{Cov}(\bar{\mathbf{x}}^{(2)})
    -\operatorname{Cov}(\bar{\mathbf{x}}^{(1)}) \\
    &= \frac{s^2}{N}[1+(T_2-1)\rho]I_d \\
    &\quad -\frac{s^2}{N}[1+(T_1-1)\rho]I_d \\
    &= \frac{s^2}{N}
        [(T_2-1)\rho-(T_1-1)\rho]I_d \\
    &= \frac{s^2\rho}{N}(T_2-T_1)I_d.
\end{aligned}
\label{eq:app-fixed-n-covariance-difference}
\end{equation}

Since $T_2>T_1$, for $\rho>0$ the matrix in 
(\ref{eq:app-fixed-n-covariance-difference}) is 
positive definite. Consequently:

\begin{equation}
    \operatorname{Cov}(\bar{\mathbf{x}}^{(1)})
    \prec
    \operatorname{Cov}(\bar{\mathbf{x}}^{(2)}),
\end{equation}

where $\prec$ denotes the positive definite 
ordering of the covariance matrices.

Therefore, under within-recording dependence, 
the allocation containing more recordings and 
fewer embeddings per recording gives a smaller 
variance for every component of the embedding 
mean, despite both allocations containing 
exactly the same number of embeddings.

Alternatively, we can express the covariance 
in terms of $K$ rather than $T$. Substituting 
$T=N/K$ into (\ref{eq:app-fixed-n-covariance}) 
gives:

\begin{equation}
\begin{aligned}
    \operatorname{Cov}(\bar{\mathbf{x}})
    &= \frac{s^2}{N}
        \left[1+\left(\frac{N}{K}-1\right)
        \rho\right]I_d \\
    &= \frac{s^2}{N}
        \left[1-\rho+\frac{N\rho}{K}\right]I_d \\
    &= s^2\left(
        \frac{1-\rho}{N}+\frac{\rho}{K}
        \right)I_d.
\end{aligned}
\label{eq:app-fixed-n-recording-covariance}
\end{equation}

Notice that when $N$ is fixed, the first term 
in (\ref{eq:app-fixed-n-recording-covariance}) 
remains constant, whereas the second term 
decreases as $K$ increases, provided $\rho>0$.

For the case where there is no within-recording 
dependence, i.e. $\rho=0$, we instead obtain:

\begin{equation}
    \operatorname{Cov}(\bar{\mathbf{x}})
    = \frac{s^2}{N}I_d.
\end{equation}

In this case, all allocations containing the 
same total number of embeddings give the same 
covariance of the embedding mean.

Finally, consider the allocation where each 
recording contains only one embedding. Since 
$T=1$ and $K=N$, substitution into 
(\ref{eq:app-fixed-n-covariance}) gives:

\begin{equation}
\begin{aligned}
    \operatorname{Cov}(\bar{\mathbf{x}})
    &= \frac{s^2}{N}[1+(1-1)\rho]I_d \\
    &= \frac{s^2}{N}I_d.
\end{aligned}
\end{equation}

This allocation therefore minimizes the covariance 
of the embedding mean under the fixed embedding 
budget when $\rho>0$.

These results motivate the first recording 
allocation experiment in the main paper, where 
we fix the total number of embeddings at $N=640$ 
and consider the following allocations:

\begin{equation}
\begin{aligned}
    (K,T)\in\{&(128,5),(160,4),\\
              &(320,2),(640,1)\}.
\end{aligned}
\end{equation}

Although each of these allocations contains 
exactly 640 embeddings, the preceding derivation 
shows why we would expect their mean-estimation 
accuracy to differ in the presence of 
within-recording dependence.

Since FAD depends on both the estimated mean 
vector and covariance matrix, these results 
alone do not establish the ordering of the 
RMSE of the four FAD estimators. We therefore 
examine the effect of these allocations on FAD 
estimation experimentally in the main paper.

\subsection{Fixed Recording Budget}
\label{app:fixed-k}

Consider now the case where the number of 
recordings $K$ is fixed, while the number of 
embeddings per recording $T$ is allowed to vary. 
Unlike the case considered in 
Appendix~\ref{app:fixed-n}, the total number of 
embeddings $N=KT$ is no longer fixed.

Recall from 
(\ref{eq:app-mean-covariance-alternative}) 
that the covariance of the embedding mean can 
be expressed as:

\begin{equation}
    \operatorname{Cov}(\bar{\mathbf{x}})
    = s^2\left(
        \frac{\rho}{K}
        +\frac{1-\rho}{KT}
    \right)I_d.
\end{equation}

Since $K$ is fixed, the first term remains 
constant, while the second term depends on $T$.

Let us consider two embedding allocations 
$(K,T_1)$ and $(K,T_2)$, where $T_2>T_1$. 
Let $\bar{\mathbf{x}}^{(1)}$ and 
$\bar{\mathbf{x}}^{(2)}$ denote their respective 
embedding mean vectors. Their covariance matrices 
are given by:

\begin{equation}
\begin{aligned}
    \operatorname{Cov}(\bar{\mathbf{x}}^{(1)})
    &= s^2\left(
        \frac{\rho}{K}
        +\frac{1-\rho}{KT_1}
    \right)I_d, \\
    \operatorname{Cov}(\bar{\mathbf{x}}^{(2)})
    &= s^2\left(
        \frac{\rho}{K}
        +\frac{1-\rho}{KT_2}
    \right)I_d.
\end{aligned}
\end{equation}

We can calculate the difference between these 
two covariance matrices as follows:

\begin{equation}
\begin{aligned}
    &\operatorname{Cov}(\bar{\mathbf{x}}^{(1)})
    -\operatorname{Cov}(\bar{\mathbf{x}}^{(2)}) \\
    &= s^2\left(
        \frac{\rho}{K}
        +\frac{1-\rho}{KT_1}
    \right)I_d \\
    &\quad -s^2\left(
        \frac{\rho}{K}
        +\frac{1-\rho}{KT_2}
    \right)I_d \\
    &= s^2\left(
        \frac{1-\rho}{KT_1}
        -\frac{1-\rho}{KT_2}
    \right)I_d \\
    &= \frac{s^2(1-\rho)}{K}
        \left(\frac{1}{T_1}-\frac{1}{T_2}\right)I_d \\
    &= \frac{s^2(1-\rho)(T_2-T_1)}
        {KT_1T_2}I_d.
\end{aligned}
\label{eq:app-fixed-k-covariance-difference}
\end{equation}

Since $T_2>T_1$ and $\rho\in[0,1)$, the matrix 
in (\ref{eq:app-fixed-k-covariance-difference}) 
is positive definite. Therefore:

\begin{equation}
    \operatorname{Cov}(\bar{\mathbf{x}}^{(2)})
    \prec
    \operatorname{Cov}(\bar{\mathbf{x}}^{(1)}).
\end{equation}

Thus, even when there is dependence between 
embeddings from the same recording, increasing 
the number of embeddings per recording reduces 
the covariance of the embedding mean under the 
controlled dependence model.

Of interest now is how much the covariance 
decreases as we retain additional embeddings 
from each recording. Consider the two cases 
where $T_1=T$ and $T_2=T+1$. Substituting 
these values into 
(\ref{eq:app-fixed-k-covariance-difference}) gives:

\begin{equation}
\begin{aligned}
    &\operatorname{Cov}(\bar{\mathbf{x}}^{(1)})
    -\operatorname{Cov}(\bar{\mathbf{x}}^{(2)}) \\
    &= \frac{s^2(1-\rho)[(T+1)-T]}
        {KT(T+1)}I_d \\
    &= \frac{s^2(1-\rho)}
        {KT(T+1)}I_d.
\end{aligned}
\label{eq:app-fixed-k-incremental-reduction}
\end{equation}

Notice that as $T$ increases, the reduction in 
covariance obtained by retaining one additional 
embedding from each recording becomes smaller.

To examine the limiting case, consider what 
happens to the covariance of the embedding mean 
as $T$ approaches infinity while $K$ remains 
fixed:

\begin{equation}
\begin{aligned}
    &\lim_{T\rightarrow\infty}
        \operatorname{Cov}(\bar{\mathbf{x}}) \\
    &= \lim_{T\rightarrow\infty}
        s^2\left(
            \frac{\rho}{K}
            +\frac{1-\rho}{KT}
        \right)I_d \\
    &= s^2\left(
        \frac{\rho}{K}
        +\lim_{T\rightarrow\infty}
            \frac{1-\rho}{KT}
    \right)I_d \\
    &= s^2\left(\frac{\rho}{K}+0\right)I_d.
\end{aligned}
\end{equation}

Therefore:

\begin{equation}
    \boxed{
        \lim_{T\rightarrow\infty}
        \operatorname{Cov}(\bar{\mathbf{x}})
        = \frac{s^2\rho}{K}I_d
    }.
    \label{eq:app-fixed-k-covariance-limit}
\end{equation}

For the case where $\rho=0$, this limit is 
the zero matrix. However, for $\rho>0$, the 
limiting covariance matrix is non-zero.

This result can also be explained by considering 
the original dependence model. Substituting 
(\ref{eq:app-dependence-model}) into the expression 
for the embedding mean gives:

\begin{equation}
\begin{aligned}
    \bar{\mathbf{x}}
    &= \frac{1}{KT}\sum_{k=1}^{K}
        \sum_{t=1}^{T}
        \Big(
            \boldsymbol{\delta}
            +s\sqrt{\rho}\mathbf{u}_k \\
    &\qquad
            +s\sqrt{1-\rho}
                \boldsymbol{\epsilon}_{k,t}
        \Big) \\
    &= \boldsymbol{\delta}
        +\frac{s\sqrt{\rho}}{KT}
            \sum_{k=1}^{K}\sum_{t=1}^{T}
            \mathbf{u}_k \\
    &\quad +\frac{s\sqrt{1-\rho}}{KT}
        \sum_{k=1}^{K}\sum_{t=1}^{T}
            \boldsymbol{\epsilon}_{k,t}.
\end{aligned}
\end{equation}

Since $\mathbf{u}_k$ does not depend on $t$, 
we have:

\begin{equation}
    \sum_{t=1}^{T}\mathbf{u}_k
    = T\mathbf{u}_k.
\end{equation}

Consequently:

\begin{equation}
\begin{aligned}
    \bar{\mathbf{x}}
    &= \boldsymbol{\delta}
        +\frac{s\sqrt{\rho}}{K}
            \sum_{k=1}^{K}\mathbf{u}_k \\
    &\quad +\frac{s\sqrt{1-\rho}}{KT}
        \sum_{k=1}^{K}\sum_{t=1}^{T}
            \boldsymbol{\epsilon}_{k,t}.
\end{aligned}
\label{eq:app-fixed-k-mean-decomposition}
\end{equation}

Notice that increasing $T$ allows us to average 
over more of the independent terms 
$\boldsymbol{\epsilon}_{k,t}$, but does not 
increase the number of independent recording 
terms $\mathbf{u}_k$. In fact, by the strong law 
of large numbers, for each fixed recording $k$:

\begin{equation}
    \frac{1}{T}\sum_{t=1}^{T}
        \boldsymbol{\epsilon}_{k,t}
    \xrightarrow[T\rightarrow\infty]{\mathrm{a.s.}}
        \mathbf{0}_d.
\end{equation}

Since $K$ is fixed and finite, it follows from 
(\ref{eq:app-fixed-k-mean-decomposition}) that:

\begin{equation}
    \boxed{
        \bar{\mathbf{x}}
        \xrightarrow[T\rightarrow\infty]{\mathrm{a.s.}}
        \boldsymbol{\delta}
        +\frac{s\sqrt{\rho}}{K}
            \sum_{k=1}^{K}\mathbf{u}_k
    }.
    \label{eq:app-fixed-k-mean-limit}
\end{equation}

Therefore, when $\rho>0$, even if we were to 
obtain an infinite number of embeddings from 
each recording under this model, the estimated 
mean would still contain a random contribution 
from the finite number of recordings.

These results motivate the second recording 
allocation experiment in the main paper, where 
we fix the number of recording draws at $K=640$ 
and increase the number of embeddings retained 
per draw from one to five.

Although the preceding derivation is specific 
to the controlled dependence model, it provides 
a mathematical rationale for investigating 
whether retaining additional embeddings from 
existing recordings improves FAD estimation. 
As in Appendix~\ref{app:fixed-n}, the covariance 
of the embedding mean alone does not determine 
the estimation accuracy of FAD.

\subsection{Design Effect and Effective Sample Size}
\label{app:effective-sample-size}

Recall from (\ref{eq:app-original-mean-covariance}) 
that the covariance of the embedding mean under 
the controlled dependence model is given by:

\begin{equation}
    \operatorname{Cov}(\bar{\mathbf{x}})
    = \frac{s^2[1+(T-1)\rho]}{KT}I_d.
\end{equation}

Since the covariance matrix is a scalar multiple 
of the identity matrix, each component of the 
embedding mean has the same variance. Let 
$\bar{x}_j$ denote the $j$-th component of 
$\bar{\mathbf{x}}$, where $j=1,\ldots,d$. 
We therefore have:

\begin{equation}
    \operatorname{Var}(\bar{x}_j)
    = \frac{s^2[1+(T-1)\rho]}{KT}.
\end{equation}

For the case where the embeddings are independent, 
i.e. $\rho=0$, the corresponding variance is:

\begin{equation}
    \operatorname{Var}_{\rho=0}(\bar{x}_j)
    = \frac{s^2}{KT}.
\end{equation}

We can quantify the increase in variance due to 
within-recording dependence by taking the ratio 
of these two quantities. This ratio is referred 
to as the design effect \cite{gabler1999model}, 
which we denote by $\mathrm{DE}$:

\begin{equation}
    \mathrm{DE}
    = \frac{\operatorname{Var}(\bar{x}_j)}
        {\operatorname{Var}_{\rho=0}(\bar{x}_j)}.
\end{equation}

Substituting the preceding expressions into this 
ratio gives:

\begin{equation}
\begin{aligned}
    \mathrm{DE}
    &= \frac{
        \dfrac{s^2[1+(T-1)\rho]}{KT}
    }{
        \dfrac{s^2}{KT}
    } \\
    &= 1+(T-1)\rho.
\end{aligned}
\end{equation}

Therefore:

\begin{equation}
    \boxed{
        \mathrm{DE}=1+(T-1)\rho
    }.
    \label{eq:app-design-effect}
\end{equation}

This expression corresponds to Kish's design effect 
formula for equal-sized clusters with equal observation 
weights \cite{gabler1999model}. Notice that the design 
effect does not depend on the number of recordings $K$, 
the scale parameter $s$, or the dimension $d$ under the 
controlled dependence model. It depends only on the number 
of embeddings per recording and the dependence 
between these embeddings.

We can also express the effect of within-recording 
dependence in terms of an effective sample size. 
Let $N_{\mathrm{eff}}$ denote the number of 
independent embeddings that would give the same 
mean-estimation variance as the $KT$ potentially 
dependent embeddings in the observed corpus.

For $N_{\mathrm{eff}}$ independent embeddings 
with marginal covariance $s^2I_d$, the covariance 
of the mean would be:

\begin{equation}
    \operatorname{Cov}(\bar{\mathbf{x}}_{\mathrm{ind}})
    = \frac{s^2}{N_{\mathrm{eff}}}I_d.
\end{equation}

By equating this expression to the covariance 
of the embedding mean under the controlled 
dependence model, we obtain:

\begin{equation}
    \frac{s^2}{N_{\mathrm{eff}}}I_d
    = \frac{s^2[1+(T-1)\rho]}{KT}I_d.
\end{equation}

Since $s>0$, we can simplify this expression as 
follows:

\begin{equation}
\begin{aligned}
    \frac{1}{N_{\mathrm{eff}}}
    &= \frac{1+(T-1)\rho}{KT}, \\
    N_{\mathrm{eff}}
    &= \frac{KT}{1+(T-1)\rho}.
\end{aligned}
\end{equation}

Consequently, the effective sample size is 
given by:

\begin{equation}
    \boxed{
        N_{\mathrm{eff}}
        = \frac{KT}{1+(T-1)\rho}
        = \frac{N}{\mathrm{DE}}
    }.
    \label{eq:app-effective-sample-size}
\end{equation}

Let us now consider the behaviour of 
$N_{\mathrm{eff}}$ for different values of $\rho$ 
and $T$.

For the case where $\rho=0$, we obtain:

\begin{equation}
\begin{aligned}
    N_{\mathrm{eff}}
    &= \frac{KT}{1+(T-1)(0)} \\
    &= KT \\
    &= N.
\end{aligned}
\end{equation}

This is expected since all embeddings are 
independent in this case.

Similarly, when $T=1$, we obtain:

\begin{equation}
\begin{aligned}
    N_{\mathrm{eff}}
    &= \frac{K}{1+(1-1)\rho} \\
    &= K \\
    &= N.
\end{aligned}
\end{equation}

Since there is only one embedding per recording, 
there are no within-recording relationships 
between different embeddings.

Consider now the limiting case where $\rho$ 
approaches one from below:

\begin{equation}
\begin{aligned}
    \lim_{\rho\rightarrow 1^-}N_{\mathrm{eff}}
    &= \lim_{\rho\rightarrow 1^-}
        \frac{KT}{1+(T-1)\rho} \\
    &= \frac{KT}{1+(T-1)} \\
    &= \frac{KT}{T} \\
    &= K.
\end{aligned}
\label{eq:app-effective-sample-size-dependence-limit}
\end{equation}

Therefore, as the within-recording dependence 
becomes stronger, the effective sample size 
approaches the number of independent recordings 
rather than the total number of embeddings.

Furthermore, since $\rho\in[0,1)$, we have:

\begin{equation}
    1 \leq 1+(T-1)\rho \leq T.
\end{equation}

Taking the reciprocal and multiplying by $KT$ 
gives:

\begin{equation}
    \frac{KT}{T}
    \leq \frac{KT}{1+(T-1)\rho}
    \leq KT.
\end{equation}

Thus:

\begin{equation}
    \boxed{
        K\leq N_{\mathrm{eff}}\leq N
    }.
    \label{eq:app-effective-sample-size-bounds}
\end{equation}

For $T>1$ and $0<\rho<1$, both inequalities 
are strict.

Of interest also is the limiting behaviour of 
the effective sample size when the number of 
recordings is fixed, while the number of embeddings 
per recording approaches infinity. For $\rho>0$, 
we have:

\begin{equation}
\begin{aligned}
    \lim_{T\rightarrow\infty}N_{\mathrm{eff}}
    &= \lim_{T\rightarrow\infty}
        \frac{KT}{1+(T-1)\rho} \\
    &= \lim_{T\rightarrow\infty}
        \frac{KT}{1-\rho+T\rho} \\
    &= \lim_{T\rightarrow\infty}
        \frac{K}{\dfrac{1-\rho}{T}+\rho} \\
    &= \frac{K}{\rho}.
\end{aligned}
\end{equation}

Therefore:

\begin{equation}
    \boxed{
        \lim_{T\rightarrow\infty}N_{\mathrm{eff}}
        = \frac{K}{\rho},
        \qquad \rho>0
    }
    \label{eq:app-effective-sample-size-embedding-limit}
\end{equation}

Notice that even though the total number of 
embeddings $N=KT$ approaches infinity, the 
effective sample size remains finite when 
$K$ is fixed and $\rho>0$. This is consistent 
with the non-zero limiting covariance derived 
in (\ref{eq:app-fixed-k-covariance-limit}).

For the real-audio experiment using ESC-50, 
we calculate the design effect in terms of 
the total variance across the embedding 
coordinates. Let $\Sigma_{\mathrm{rec}}$ 
denote the population covariance matrix of 
the 911 recording mean vectors in the 
evaluation population, and let 
$\Sigma_{\mathrm{frame}}$ denote the population 
covariance matrix of all 4555 evaluation 
embeddings. Both covariance matrices are 
calculated using population covariance 
denominators.

When sampling $K$ recordings with replacement 
and retaining all $T$ embeddings from each 
recording, the covariance matrix of the 
estimated embedding mean is 
$\Sigma_{\mathrm{rec}}/K$. In contrast, 
when sampling $KT$ individual embeddings 
independently with replacement, the 
corresponding covariance matrix is 
$\Sigma_{\mathrm{frame}}/(KT)$.

Taking the ratio of the traces of these 
two covariance matrices gives the empirical 
design effect:
\begin{align*}
    \mathrm{DE}_{\mathrm{emp}}
    &= \frac{
        \mathrm{Tr}(\Sigma_{\mathrm{rec}})/K
    }{
        \mathrm{Tr}(\Sigma_{\mathrm{frame}})/(KT)
    }\\
    &= T\frac{
        \mathrm{Tr}(\Sigma_{\mathrm{rec}})
    }{
        \mathrm{Tr}(\Sigma_{\mathrm{frame}})
    }.
\end{align*}

Using the embeddings from the evaluation 
population with $T=5$, we obtain 
$\mathrm{DE}_{\mathrm{emp}}\approx 3.59$. 
This indicates that the total number of 
available embeddings overstates the 
effective sample size for estimating the 
mean when compared to independent embedding 
draws.

The effective sample size considered here is 
defined in terms of the covariance of the 
embedding mean. It should not be interpreted 
as an effective sample size for the complete 
FAD estimator, since FAD also depends on the 
estimated covariance matrix.

\subsection{Mean-Related Contribution to FAD Bias}
\label{app:mean-bias}

Recall that FAD consists of a mean-related term 
and a covariance-related term. Bi\'nkowski et al. 
derived the expected value of the mean-related term 
in FID under independent Gaussian sampling 
\cite{binkowski2018demystifying}. In this section, 
we examine the contribution of the estimated 
embedding mean to the bias of FAD in the presence 
of within-recording dependence.

Let $\boldsymbol{\mu}_r$ and $\boldsymbol{\mu}_x$ 
denote the reference and evaluation population 
mean vectors, respectively. The mean-related 
term in the population FAD is given by:

\begin{equation}
    D_{\mu}
    = \|\boldsymbol{\mu}_r-\boldsymbol{\mu}_x\|_2^2.
\end{equation}

Since the reference statistics remain fixed in 
our experiments, we consider only the error 
introduced by estimating $\boldsymbol{\mu}_x$. 
Replacing $\boldsymbol{\mu}_x$ with the sample 
mean $\bar{\mathbf{x}}$ gives:

\begin{equation}
    \widehat{D}_{\mu}
    = \|\boldsymbol{\mu}_r-\bar{\mathbf{x}}\|_2^2.
\end{equation}

To examine the expected value of 
$\widehat{D}_{\mu}$, let:

\begin{equation}
    \mathbf{e}_{\mu}
    = \bar{\mathbf{x}}-\boldsymbol{\mu}_x.
\end{equation}

From this definition, we have:

\begin{equation}
    \bar{\mathbf{x}}
    = \boldsymbol{\mu}_x+\mathbf{e}_{\mu}.
\end{equation}

Substituting this expression into 
$\widehat{D}_{\mu}$ gives:

\begin{equation}
\begin{aligned}
    \widehat{D}_{\mu}
    &= \|\boldsymbol{\mu}_r
        -(\boldsymbol{\mu}_x+\mathbf{e}_{\mu})\|_2^2 \\
    &= \|(\boldsymbol{\mu}_r-\boldsymbol{\mu}_x)
        -\mathbf{e}_{\mu}\|_2^2.
\end{aligned}
\end{equation}

Expanding the squared Euclidean norm gives:

\begin{equation}
\begin{aligned}
    \widehat{D}_{\mu}
    &= \left[
        (\boldsymbol{\mu}_r-\boldsymbol{\mu}_x)
        -\mathbf{e}_{\mu}
        \right]^\top \\
    &\qquad \cdot
        \left[
        (\boldsymbol{\mu}_r-\boldsymbol{\mu}_x)
        -\mathbf{e}_{\mu}
        \right] \\
    &= (\boldsymbol{\mu}_r-\boldsymbol{\mu}_x)^\top
        (\boldsymbol{\mu}_r-\boldsymbol{\mu}_x) \\
    &\quad -(\boldsymbol{\mu}_r-\boldsymbol{\mu}_x)^\top
        \mathbf{e}_{\mu} \\
    &\quad -\mathbf{e}_{\mu}^\top
        (\boldsymbol{\mu}_r-\boldsymbol{\mu}_x) \\
    &\quad +\mathbf{e}_{\mu}^\top\mathbf{e}_{\mu}.
\end{aligned}
\end{equation}

Since the two cross terms are scalars and are 
equal to one another, we can simplify this 
expression as follows:

\begin{equation}
\begin{aligned}
    \widehat{D}_{\mu}
    &= \|\boldsymbol{\mu}_r-\boldsymbol{\mu}_x\|_2^2 \\
    &\quad -2(\boldsymbol{\mu}_r
        -\boldsymbol{\mu}_x)^\top\mathbf{e}_{\mu} \\
    &\quad +\|\mathbf{e}_{\mu}\|_2^2.
\end{aligned}
\end{equation}

Taking the expectation of both sides gives:

\begin{equation}
\begin{aligned}
    \mathbb{E}[\widehat{D}_{\mu}]
    &= \|\boldsymbol{\mu}_r-\boldsymbol{\mu}_x\|_2^2 \\
    &\quad -2(\boldsymbol{\mu}_r
        -\boldsymbol{\mu}_x)^\top
        \mathbb{E}[\mathbf{e}_{\mu}] \\
    &\quad +\mathbb{E}[\|\mathbf{e}_{\mu}\|_2^2].
\end{aligned}
\label{eq:app-expected-mean-term-expansion}
\end{equation}

Suppose that $\bar{\mathbf{x}}$ is an unbiased 
estimator of $\boldsymbol{\mu}_x$. From the 
definition of $\mathbf{e}_{\mu}$, we then have:

\begin{equation}
\begin{aligned}
    \mathbb{E}[\mathbf{e}_{\mu}]
    &= \mathbb{E}[\bar{\mathbf{x}}
        -\boldsymbol{\mu}_x] \\
    &= \mathbb{E}[\bar{\mathbf{x}}]
        -\boldsymbol{\mu}_x \\
    &= \boldsymbol{\mu}_x-\boldsymbol{\mu}_x \\
    &= \mathbf{0}_d.
\end{aligned}
\end{equation}

Consequently, the cross term in 
(\ref{eq:app-expected-mean-term-expansion}) 
is zero, leaving:

\begin{equation}
    \mathbb{E}[\widehat{D}_{\mu}]
    = D_{\mu}
        +\mathbb{E}[\|\mathbf{e}_{\mu}\|_2^2].
\end{equation}

We now consider the second term in this 
expression. Using the identity:

\begin{equation}
    \mathbf{e}_{\mu}^\top\mathbf{e}_{\mu}
    = \operatorname{Tr}
        (\mathbf{e}_{\mu}\mathbf{e}_{\mu}^\top),
\end{equation}

we obtain:

\begin{equation}
\begin{aligned}
    \mathbb{E}[\|\mathbf{e}_{\mu}\|_2^2]
    &= \mathbb{E}[
        \mathbf{e}_{\mu}^\top\mathbf{e}_{\mu}] \\
    &= \mathbb{E}[\operatorname{Tr}
        (\mathbf{e}_{\mu}\mathbf{e}_{\mu}^\top)] \\
    &= \operatorname{Tr}\left(
        \mathbb{E}[
            \mathbf{e}_{\mu}\mathbf{e}_{\mu}^\top]
        \right).
\end{aligned}
\end{equation}

Substituting the definition of $\mathbf{e}_{\mu}$ 
into this expression gives:

\begin{equation}
\begin{aligned}
    \mathbb{E}[\|\mathbf{e}_{\mu}\|_2^2]
    &= \operatorname{Tr}\Big(
        \mathbb{E}[
        (\bar{\mathbf{x}}-\boldsymbol{\mu}_x) \\
    &\qquad \cdot
        (\bar{\mathbf{x}}-\boldsymbol{\mu}_x)^\top]
        \Big).
\end{aligned}
\end{equation}

Since $\mathbb{E}[\bar{\mathbf{x}}]
=\boldsymbol{\mu}_x$, the quantity inside the 
trace is simply the covariance matrix of 
$\bar{\mathbf{x}}$. Therefore:

\begin{equation}
    \mathbb{E}[\|\mathbf{e}_{\mu}\|_2^2]
    = \operatorname{Tr}
        (\operatorname{Cov}(\bar{\mathbf{x}})).
\end{equation}

It follows that:

\begin{equation}
    \boxed{
        \mathbb{E}[\widehat{D}_{\mu}]
        = D_{\mu}
        +\operatorname{Tr}
            (\operatorname{Cov}(\bar{\mathbf{x}}))
    }.
    \label{eq:app-expected-fad-mean-term}
\end{equation}

Subtracting $D_{\mu}$ from both sides gives 
the bias of the mean-related term:

\begin{equation}
\begin{aligned}
    \operatorname{Bias}(\widehat{D}_{\mu})
    &= \mathbb{E}[\widehat{D}_{\mu}]-D_{\mu} \\
    &= \operatorname{Tr}
        (\operatorname{Cov}(\bar{\mathbf{x}})).
\end{aligned}
\label{eq:app-general-mean-related-bias}
\end{equation}

Notice that although $\bar{\mathbf{x}}$ is an 
unbiased estimator of $\boldsymbol{\mu}_x$, 
the mean-related term in FAD is not necessarily 
unbiased. This is due to the squared Euclidean 
norm used in the calculation of FAD.

We now apply this result to the controlled 
dependence model. Recall that in this model:

\begin{equation}
    \boldsymbol{\mu}_r=\mathbf{0}_d,
    \qquad
    \boldsymbol{\mu}_x=\boldsymbol{\delta}.
\end{equation}

Furthermore, from 
(\ref{eq:app-original-mean-covariance}), we have:

\begin{equation}
    \operatorname{Cov}(\bar{\mathbf{x}})
    = \frac{s^2[1+(T-1)\rho]}{KT}I_d.
\end{equation}

Substituting this covariance matrix into 
(\ref{eq:app-general-mean-related-bias}) gives:

\begin{equation}
\begin{aligned}
    \operatorname{Bias}(\widehat{D}_{\mu})
    &= \operatorname{Tr}\left(
        \frac{s^2[1+(T-1)\rho]}{KT}I_d
        \right) \\
    &= \frac{s^2[1+(T-1)\rho]}{KT}
        \operatorname{Tr}(I_d) \\
    &= \frac{ds^2[1+(T-1)\rho]}{KT}.
\end{aligned}
\end{equation}

Therefore, under the controlled dependence 
model, the mean-related contribution to FAD 
bias is given by:

\begin{equation}
    \boxed{
        \operatorname{Bias}(\widehat{D}_{\mu})
        = \frac{ds^2[1+(T-1)\rho]}{KT}
    }.
    \label{eq:app-controlled-mean-related-bias}
\end{equation}

We can also express this result in terms of 
the effective sample size derived in 
(\ref{eq:app-effective-sample-size}):

\begin{equation}
\begin{aligned}
    \operatorname{Bias}(\widehat{D}_{\mu})
    &= ds^2\frac{1+(T-1)\rho}{KT} \\
    &= \frac{ds^2}{N_{\mathrm{eff}}}.
\end{aligned}
\label{eq:app-effective-sample-size-mean-bias}
\end{equation}

Thus, a reduction in the effective sample 
size due to within-recording dependence 
results in an increase in the mean-related 
bias of FAD.

For a fixed embedding budget $N=KT$, 
(\ref{eq:app-controlled-mean-related-bias}) 
becomes:

\begin{equation}
    \operatorname{Bias}(\widehat{D}_{\mu})
    = \frac{ds^2}{N}[1+(T-1)\rho].
\end{equation}

When $\rho>0$, increasing the number of 
embeddings per recording while maintaining 
the same total embedding count increases 
the mean-related bias.

Alternatively, when the number of recordings 
$K$ is fixed, we can re-write 
(\ref{eq:app-controlled-mean-related-bias}) as:

\begin{equation}
    \operatorname{Bias}(\widehat{D}_{\mu})
    = ds^2\left(
        \frac{\rho}{K}
        +\frac{1-\rho}{KT}
    \right).
\end{equation}

Taking the limit as $T$ approaches infinity 
gives:

\begin{equation}
\begin{aligned}
    \lim_{T\rightarrow\infty}
        \operatorname{Bias}(\widehat{D}_{\mu})
    &= ds^2\left(
        \frac{\rho}{K}+0
    \right) \\
    &= \frac{ds^2\rho}{K}.
\end{aligned}
\label{eq:app-mean-bias-fixed-k-limit}
\end{equation}

Consequently, when $\rho>0$, increasing the 
number of embeddings per recording cannot 
eliminate the mean-related bias of FAD if 
the number of recordings remains fixed.

The preceding results establish a direct 
relationship between within-recording 
dependence, recording allocation, and the 
mean-related contribution to FAD bias. 
However, these expressions account for only 
one of the two terms in FAD. The total bias 
of ordinary FAD also includes the contribution 
from estimating the covariance matrix, and 
the bias of the extrapolated and bootstrap 
corrected estimators additionally depends on 
their respective estimation procedures.


\section{Finite-Sample Ranking Reliability}
\label{app:ranking}

\subsection{Decomposition of FAD Gap Error}
\label{app:gap-error}

Bi\'nkowski et al. demonstrated that finite-sample 
estimation can reverse the ordering of FID scores 
\cite{binkowski2018demystifying}. To examine how 
estimation errors affect FAD comparisons, let 
$\mathcal{E}_A$ and $\mathcal{E}_B$ denote 
two evaluation populations, whose population FAD 
values relative to the same fixed reference 
population $\mathcal{R}$ are given by:

\begin{equation}
\begin{aligned}
    D_A &= D(\mathcal{R},\mathcal{E}_A), \\
    D_B &= D(\mathcal{R},\mathcal{E}_B).
\end{aligned}
\end{equation}

As defined in the main paper, the true FAD gap 
between these two populations is given by:

\begin{equation}
    \Delta_{A,B}=D_B-D_A.
    \label{eq:app-true-fad-gap}
\end{equation}

Since a lower FAD indicates a smaller distance 
from the reference population, the sign of 
$\Delta_{A,B}$ determines the ordering of the 
two evaluation populations. If $\Delta_{A,B}>0$, 
then $D_A<D_B$. Conversely, if $\Delta_{A,B}<0$, 
then $D_B<D_A$.

Now consider the case where we do not have access 
to the complete evaluation populations, but 
instead obtain finite samples from each population. 
Let $\widehat{D}_A$ and $\widehat{D}_B$ denote 
the FAD estimates obtained from these samples 
using the same estimation procedure.

The estimated FAD gap is therefore given by:

\begin{equation}
    \widehat{\Delta}_{A,B}
    = \widehat{D}_B-\widehat{D}_A.
    \label{eq:app-estimated-fad-gap}
\end{equation}

We define the individual estimation errors as:

\begin{equation}
\begin{aligned}
    e_A &= \widehat{D}_A-D_A, \\
    e_B &= \widehat{D}_B-D_B.
\end{aligned}
\label{eq:app-individual-fad-errors}
\end{equation}

Re-arranging these expressions gives:

\begin{equation}
\begin{aligned}
    \widehat{D}_A &= D_A+e_A, \\
    \widehat{D}_B &= D_B+e_B.
\end{aligned}
\end{equation}

Substituting into 
(\ref{eq:app-estimated-fad-gap}) gives:

\begin{equation}
\begin{aligned}
    \widehat{\Delta}_{A,B}
    &= (D_B+e_B)-(D_A+e_A) \\
    &= D_B+e_B-D_A-e_A \\
    &= (D_B-D_A)+(e_B-e_A) \\
    &= \Delta_{A,B}+e_B-e_A.
\end{aligned}
\label{eq:app-estimated-gap-decomposition}
\end{equation}

Let $e_{A,B}$ denote the error in the estimated 
FAD gap:

\begin{equation}
    e_{A,B}
    = \widehat{\Delta}_{A,B}-\Delta_{A,B}.
\end{equation}

From (\ref{eq:app-estimated-gap-decomposition}), 
we therefore have:

\begin{equation}
\begin{aligned}
    e_{A,B}
    &= (\Delta_{A,B}+e_B-e_A)
        -\Delta_{A,B} \\
    &= e_B-e_A.
\end{aligned}
\end{equation}

Thus, the error in the estimated FAD gap is 
given by:

\begin{equation}
    \boxed{
        e_{A,B}=e_B-e_A
    }.
    \label{eq:app-fad-gap-error}
\end{equation}

Notice that the error in the estimated FAD gap 
depends on the difference between the individual 
estimation errors, rather than their individual 
magnitudes alone.

For instance, consider the case where both 
individual estimates contain the same error, 
such that:

\begin{equation}
    e_A=e_B.
\end{equation}

Substitution into (\ref{eq:app-fad-gap-error}) 
gives:

\begin{equation}
    e_{A,B}=0.
\end{equation}

Consequently:

\begin{equation}
    \widehat{\Delta}_{A,B}=\Delta_{A,B}.
\end{equation}

In this case, neither individual FAD estimate 
needs to be equal to its respective population 
FAD for the estimated gap to be correct.

Conversely, when the individual estimation 
errors have opposite signs, their magnitudes 
add when calculating the absolute error in 
the estimated gap. For $e_Ae_B<0$, we have:

\begin{equation}
\begin{aligned}
    |e_{A,B}|
    &= |e_B-e_A| \\
    &= |e_B|+|e_A|.
\end{aligned}
\end{equation}

Therefore, the estimation errors of the two 
individual FAD values can either partially 
or completely cancel, or reinforce one 
another when calculating the estimated gap.

This result is of interest when comparing 
evaluation populations under unequal recording 
budgets. As discussed in the preceding 
appendices, the number of recordings used 
to estimate FAD can affect its finite-sample 
error. Consequently, even when the same FAD 
estimator is applied to both populations, 
the errors in their estimated FAD values 
need not be comparable when their recording 
budgets differ.

We next examine the conditions under which 
the error in the estimated FAD gap is 
sufficient to reverse the ordering of the 
two populations.

\subsection{Conditions for Ranking Reversal}
\label{app:reversal-condition}

Recall from (\ref{eq:app-true-fad-gap}) and
(\ref{eq:app-estimated-fad-gap}) that the true
and estimated FAD gaps are given by:

\begin{equation}
\begin{aligned}
    \Delta_{A,B} &= D_B-D_A, \\
    \widehat{\Delta}_{A,B}
    &= \widehat{D}_B-\widehat{D}_A.
\end{aligned}
\end{equation}

We first derive the reversal condition with zero tie
tolerance. For $\Delta_{A,B}\neq 0$, a reversal then
occurs whenever the estimated gap has the opposite sign
to the true gap. With the positive tolerance used in the
experiments, the estimated gap must also satisfy
$|\widehat{\Delta}_{A,B}|>\epsilon$. The zero-tolerance
condition is:

\begin{equation}
    \widehat{\Delta}_{A,B}\Delta_{A,B}<0.
    \label{eq:app-ranking-reversal-definition}
\end{equation}

Let us first consider the case where
$\Delta_{A,B}>0$. In this case, the true FAD
of population $A$ is lower than that of
population $B$, i.e.:

\begin{equation}
    D_A<D_B.
\end{equation}

A ranking reversal therefore occurs if:

\begin{equation}
    \widehat{\Delta}_{A,B}<0.
\end{equation}

From (\ref{eq:app-estimated-gap-decomposition}),
we can express this condition as:

\begin{equation}
    \Delta_{A,B}+e_B-e_A<0.
\end{equation}

Re-arranging gives:

\begin{equation}
\begin{aligned}
    e_B-e_A &< -\Delta_{A,B}, \\
    e_A-e_B &> \Delta_{A,B}.
\end{aligned}
\end{equation}

Thus, for $\Delta_{A,B}>0$, a ranking reversal
occurs if and only if:

\begin{equation}
    \boxed{
        e_A-e_B>\Delta_{A,B}
    }.
    \label{eq:app-positive-gap-reversal}
\end{equation}

Notice that it is not sufficient for either
individual estimation error to be large.
Rather, the difference between the two
estimation errors must exceed the true FAD
gap in the direction opposing the true
ordering.

Consider now the case where $\Delta_{A,B}<0$.
In this case, we have:

\begin{equation}
    D_B<D_A.
\end{equation}

A ranking reversal therefore occurs if:

\begin{equation}
    \widehat{\Delta}_{A,B}>0.
\end{equation}

Using (\ref{eq:app-estimated-gap-decomposition}),
we obtain:

\begin{equation}
    \Delta_{A,B}+e_B-e_A>0.
\end{equation}

Re-arranging gives:

\begin{equation}
\begin{aligned}
    e_B-e_A &> -\Delta_{A,B} \\
            &= |\Delta_{A,B}|.
\end{aligned}
\end{equation}

Therefore, for $\Delta_{A,B}<0$, a ranking
reversal occurs if and only if:

\begin{equation}
    \boxed{
        e_B-e_A>|\Delta_{A,B}|
    }.
    \label{eq:app-negative-gap-reversal}
\end{equation}

We can combine these two cases into a single
condition. Recall from
(\ref{eq:app-fad-gap-error}) that:

\begin{equation}
    e_{A,B}=e_B-e_A.
\end{equation}

Substituting
$\widehat{\Delta}_{A,B}=\Delta_{A,B}+e_{A,B}$
into (\ref{eq:app-ranking-reversal-definition})
gives:

\begin{equation}
\begin{aligned}
    (\Delta_{A,B}+e_{A,B})\Delta_{A,B}
    &<0, \\
    \Delta_{A,B}^2+e_{A,B}\Delta_{A,B}
    &<0, \\
    e_{A,B}\Delta_{A,B}
    &<-\Delta_{A,B}^2.
\end{aligned}
\end{equation}

Since $\Delta_{A,B}\neq 0$, we can divide
both sides of the inequality by
$|\Delta_{A,B}|$, giving:

\begin{equation}
    e_{A,B}\frac{\Delta_{A,B}}{|\Delta_{A,B}|}
    <-|\Delta_{A,B}|.
\end{equation}

Using the sign function, we can express this
condition as:

\begin{equation}
    \boxed{
        e_{A,B}\operatorname{sgn}(\Delta_{A,B})
        <-|\Delta_{A,B}|
    }.
    \label{eq:app-general-ranking-reversal}
\end{equation}

Therefore, two conditions must be satisfied
for a ranking reversal to occur. First,
the gap error must have the opposite sign
to the true FAD gap. Second, its magnitude
must exceed the magnitude of the true FAD
gap. Equivalently:

\begin{equation}
\begin{aligned}
    e_{A,B}\Delta_{A,B}&<0, \\
    |e_{A,B}|&>|\Delta_{A,B}|.
\end{aligned}
\label{eq:app-ranking-reversal-conditions}
\end{equation}

Notice that a large gap error does not
necessarily result in a ranking reversal.
If the error has the same sign as the true
gap, the estimated difference between the
two FAD values increases without changing
their ordering.

Conversely, when the population FAD values
are close to one another, even a relatively
small gap error can be sufficient to reverse
their ordering.

In addition to ranking reversals, the main
paper considers estimated FAD gaps whose
absolute values are within a tolerance
$\epsilon\geq 0$ to be ties:

\begin{equation}
    |\widehat{\Delta}_{A,B}|\leq\epsilon.
\end{equation}

Substituting the decomposition of the
estimated gap gives:

\begin{equation}
    |\Delta_{A,B}+e_{A,B}|\leq\epsilon.
\end{equation}

Expanding the absolute value inequality and
subtracting $\Delta_{A,B}$ gives:

\begin{equation}
    \boxed{
        -\Delta_{A,B}-\epsilon
        \leq e_{A,B}
        \leq -\Delta_{A,B}+\epsilon
    }.
    \label{eq:app-ranking-tie-condition}
\end{equation}

Since ranking failure is defined in the main
paper as either a reversal or a tie, a
successful ranking requires the estimated
gap to have the same sign as the true gap
and an absolute magnitude greater than
$\epsilon$.

For $\Delta_{A,B}>0$, this requires:

\begin{equation}
\begin{aligned}
    \widehat{\Delta}_{A,B}&>\epsilon, \\
    \Delta_{A,B}+e_{A,B}&>\epsilon, \\
    e_{A,B}&>\epsilon-\Delta_{A,B}.
\end{aligned}
\end{equation}

Similarly, for $\Delta_{A,B}<0$, a
successful ranking requires:

\begin{equation}
\begin{aligned}
    \widehat{\Delta}_{A,B}&<-\epsilon, \\
    \Delta_{A,B}+e_{A,B}&<-\epsilon, \\
    e_{A,B}&<-\epsilon-\Delta_{A,B}.
\end{aligned}
\end{equation}

Combining these two cases and taking the
complement gives the general condition
for ranking failure:

\begin{equation}
    \boxed{
        e_{A,B}\operatorname{sgn}(\Delta_{A,B})
        \leq\epsilon-|\Delta_{A,B}|
    }.
    \label{eq:app-ranking-failure-condition}
\end{equation}

The preceding results establish that ranking
reliability depends not only on the magnitude
of the estimation errors, but also on their
direction relative to the true FAD gap.
This is of particular interest when comparing
populations whose true FAD values are close
to one another, or whose FAD values are
estimated using different recording budgets.

\subsection{Bias of the Estimated FAD Gap}
\label{app:gap-bias}

Recall from (\ref{eq:app-individual-fad-errors})
that the individual estimation errors for
populations $A$ and $B$ are given by:

\begin{equation}
\begin{aligned}
    e_A &= \widehat{D}_A-D_A, \\
    e_B &= \widehat{D}_B-D_B.
\end{aligned}
\end{equation}

Let $b_A$ and $b_B$ denote the biases of
$\widehat{D}_A$ and $\widehat{D}_B$,
respectively. From the definition of bias,
we have:

\begin{equation}
\begin{aligned}
    b_A &= \mathbb{E}[\widehat{D}_A]-D_A \\
        &= \mathbb{E}[e_A], \\
    b_B &= \mathbb{E}[\widehat{D}_B]-D_B \\
        &= \mathbb{E}[e_B].
\end{aligned}
\label{eq:app-individual-fad-biases}
\end{equation}

We now consider the bias of the estimated
FAD gap:

\begin{equation}
    \operatorname{Bias}(\widehat{\Delta}_{A,B})
    = \mathbb{E}[\widehat{\Delta}_{A,B}]
        -\Delta_{A,B}.
\end{equation}

Substituting the expression for the estimated
gap derived in
(\ref{eq:app-estimated-gap-decomposition})
gives:

\begin{equation}
\begin{aligned}
    \operatorname{Bias}(\widehat{\Delta}_{A,B})
    &= \mathbb{E}[\Delta_{A,B}+e_B-e_A] \\
    &\quad -\Delta_{A,B}.
\end{aligned}
\end{equation}

Since $\Delta_{A,B}$ is constant across
trials, we can simplify this expression
as follows:

\begin{equation}
\begin{aligned}
    \operatorname{Bias}(\widehat{\Delta}_{A,B})
    &= \Delta_{A,B}
        +\mathbb{E}[e_B]
        -\mathbb{E}[e_A] \\
    &\quad -\Delta_{A,B} \\
    &= \mathbb{E}[e_B]-\mathbb{E}[e_A] \\
    &= b_B-b_A.
\end{aligned}
\end{equation}

Therefore, we obtain:

\begin{equation}
    \boxed{
        \operatorname{Bias}(\widehat{\Delta}_{A,B})
        = b_B-b_A
    }.
    \label{eq:app-fad-gap-bias}
\end{equation}

Notice that the bias of the estimated FAD
gap depends on the difference between the
individual biases, rather than their
individual magnitudes.

Consider the case where the two individual
FAD estimators have the same bias, i.e.:

\begin{equation}
    b_A=b_B.
\end{equation}

Substitution into (\ref{eq:app-fad-gap-bias})
gives:

\begin{equation}
\begin{aligned}
    \operatorname{Bias}(\widehat{\Delta}_{A,B})
    &= b_B-b_A \\
    &= 0.
\end{aligned}
\end{equation}

Therefore, even if both individual FAD
estimators are biased, the estimated FAD
gap can still be unbiased.

We can also examine the effect of unequal
biases on the expected ordering of the
two populations. From
(\ref{eq:app-fad-gap-bias}), we have:

\begin{equation}
\begin{aligned}
    \mathbb{E}[\widehat{\Delta}_{A,B}]
    &= \Delta_{A,B}
        +\operatorname{Bias}
            (\widehat{\Delta}_{A,B}) \\
    &= \Delta_{A,B}+b_B-b_A.
\end{aligned}
\label{eq:app-expected-fad-gap}
\end{equation}

Suppose that $\Delta_{A,B}>0$, such that
population $A$ has the lower population
FAD.

For the expected value of the estimated
gap to have the opposite sign to the
true gap, we require:

\begin{equation}
    \mathbb{E}[\widehat{\Delta}_{A,B}]<0.
\end{equation}

Substituting
(\ref{eq:app-expected-fad-gap}) gives:

\begin{equation}
    \Delta_{A,B}+b_B-b_A<0.
\end{equation}

Re-arranging this inequality gives:

\begin{equation}
    \boxed{
        b_A-b_B>\Delta_{A,B}
    }.
    \label{eq:app-expected-positive-gap-reversal}
\end{equation}

Similarly, for $\Delta_{A,B}<0$, the
expected value of the estimated gap has
the opposite sign to the true gap if:

\begin{equation}
\begin{aligned}
    \mathbb{E}[\widehat{\Delta}_{A,B}]&>0, \\
    \Delta_{A,B}+b_B-b_A&>0, \\
    b_B-b_A&>|\Delta_{A,B}|.
\end{aligned}
\label{eq:app-expected-negative-gap-reversal}
\end{equation}

Combining these two cases, for
$\Delta_{A,B}\neq 0$, we obtain:

\begin{equation}
    \boxed{
        (b_B-b_A)\operatorname{sgn}(\Delta_{A,B})
        <-|\Delta_{A,B}|
    }.
    \label{eq:app-expected-gap-reversal-condition}
\end{equation}

This condition is similar to the condition
derived in
(\ref{eq:app-general-ranking-reversal}),
except that we are now considering the
individual biases rather than the
individual estimation errors.

Note that
(\ref{eq:app-expected-gap-reversal-condition})
concerns the sign of the expected FAD gap.
It does not determine the probability
of a ranking reversal in an individual
trial, since the individual FAD estimates
also vary about their expected values.

The preceding results are of particular
interest when the two evaluation populations
are sampled using unequal recording budgets.
Let $K_A$ and $K_B$ denote the number of
recording draws used to estimate the FAD
of populations $A$ and $B$, respectively.

As discussed in Appendix~\ref{app:allocation},
the number of recordings can affect the
finite-sample bias of FAD. Consequently,
even when the same estimation procedure
is applied to both populations, the
individual biases may differ when
$K_A\neq K_B$.

We can express this dependence explicitly
by writing:

\begin{equation}
\begin{aligned}
    b_A(K_A)
    &= \mathbb{E}[\widehat{D}_A]-D_A, \\
    b_B(K_B)
    &= \mathbb{E}[\widehat{D}_B]-D_B,
\end{aligned}
\end{equation}

where the number of embeddings per recording
and the other experimental parameters are
held fixed.

The bias of the estimated gap can then
be expressed as:

\begin{equation}
    \operatorname{Bias}(\widehat{\Delta}_{A,B})
    = b_B(K_B)-b_A(K_A).
    \label{eq:app-budget-dependent-gap-bias}
\end{equation}

Therefore, changing the recording budget
of either population can change the bias
of the estimated FAD gap, even though the
population FAD values themselves remain
unchanged.

Matching the recording budgets removes
one source of potential differences in
the individual biases. It does not,
however, guarantee that these biases
are equal, since the underlying evaluation
distributions may differ. Such distribution-dependent
finite-sample bias has previously been demonstrated
for FID \cite{chong2020effectively}.

For this reason, when comparing audio generation 
models using FAD, we recommend using equal recording 
budgets wherever possible.

These results motivate the equal and
unequal recording budget comparisons in
the main paper. To further examine the
reliability of the estimated FAD gap,
we next consider its variance and mean
squared error.

\subsection{Variance and MSE of the Estimated FAD Gap}
\label{app:gap-variance}

Recall from (\ref{eq:app-estimated-fad-gap}) 
that the estimated FAD gap between populations 
$A$ and $B$ is given by:

\begin{equation}
    \widehat{\Delta}_{A,B}
    = \widehat{D}_B-\widehat{D}_A.
\end{equation}

Let $\sigma_A^2$ and $\sigma_B^2$ denote 
the variances of the individual FAD estimates:

\begin{equation}
\begin{aligned}
    \sigma_A^2 &= \operatorname{Var}(\widehat{D}_A), \\
    \sigma_B^2 &= \operatorname{Var}(\widehat{D}_B).
\end{aligned}
\end{equation}

We wish to express the variance of 
$\widehat{\Delta}_{A,B}$ in terms of these 
two quantities.

From the definition of variance, we have:

\begin{equation}
\begin{aligned}
    &\operatorname{Var}(\widehat{\Delta}_{A,B}) \\
    &= \mathbb{E}\left[
        \left(
            \widehat{\Delta}_{A,B}
            -\mathbb{E}[\widehat{\Delta}_{A,B}]
        \right)^2
    \right].
\end{aligned}
\end{equation}

Substituting the expression for 
$\widehat{\Delta}_{A,B}$ gives:

\begin{equation}
\begin{aligned}
    &\operatorname{Var}(\widehat{\Delta}_{A,B}) \\
    &= \mathbb{E}\Big[
        \big(
            (\widehat{D}_B-\widehat{D}_A) \\
    &\qquad -
            \mathbb{E}[\widehat{D}_B-\widehat{D}_A]
        \big)^2
    \Big] \\
    &= \mathbb{E}\Big[
        \big(
            \widehat{D}_B-\widehat{D}_A \\
    &\qquad -
            \mathbb{E}[\widehat{D}_B]
            +\mathbb{E}[\widehat{D}_A]
        \big)^2
    \Big] \\
    &= \mathbb{E}\Big[
        \big(
            (\widehat{D}_B-\mathbb{E}[\widehat{D}_B]) \\
    &\qquad -
            (\widehat{D}_A-\mathbb{E}[\widehat{D}_A])
        \big)^2
    \Big].
\end{aligned}
\end{equation}

Expanding the squared term gives:

\begin{equation}
\begin{aligned}
    &\operatorname{Var}(\widehat{\Delta}_{A,B}) \\
    &= \mathbb{E}\left[
        (\widehat{D}_B-\mathbb{E}[\widehat{D}_B])^2
    \right] \\
    &\quad +\mathbb{E}\left[
        (\widehat{D}_A-\mathbb{E}[\widehat{D}_A])^2
    \right] \\
    &\quad -2\mathbb{E}\Big[
        (\widehat{D}_B-\mathbb{E}[\widehat{D}_B]) \\
    &\qquad \cdot
        (\widehat{D}_A-\mathbb{E}[\widehat{D}_A])
    \Big].
\end{aligned}
\end{equation}

Notice that the first two terms are the 
variances of $\widehat{D}_B$ and $\widehat{D}_A$, 
respectively, while the expectation in the 
third term is their covariance. Therefore:

\begin{equation}
\begin{aligned}
    \operatorname{Var}(\widehat{\Delta}_{A,B})
    &= \operatorname{Var}(\widehat{D}_B)
        +\operatorname{Var}(\widehat{D}_A) \\
    &\quad -2\operatorname{Cov}
        (\widehat{D}_A,\widehat{D}_B).
\end{aligned}
\label{eq:app-general-gap-variance}
\end{equation}

For the ranking experiments in this study, 
the samples from the two evaluation populations 
are obtained independently, and the reference 
statistics remain fixed. Furthermore, any 
randomization involved in estimating the 
individual FAD values is performed independently 
for the two samples. Under these conditions:

\begin{equation}
    \operatorname{Cov}
    (\widehat{D}_A,\widehat{D}_B)=0.
\end{equation}

Substitution into 
(\ref{eq:app-general-gap-variance}) gives:

\begin{equation}
    \boxed{
        \operatorname{Var}(\widehat{\Delta}_{A,B})
        = \sigma_A^2+\sigma_B^2
    }.
    \label{eq:app-independent-gap-variance}
\end{equation}

Thus, unlike the individual biases which 
can cancel when calculating the estimated 
FAD gap, the individual variances add 
when the FAD estimates are independent.

We now consider the mean squared error 
(MSE) of the estimated FAD gap. From the 
definition of MSE, we have:

\begin{equation}
    \operatorname{MSE}(\widehat{\Delta}_{A,B})
    = \mathbb{E}\left[
        (\widehat{\Delta}_{A,B}-\Delta_{A,B})^2
    \right].
\end{equation}

By adding and subtracting 
$\mathbb{E}[\widehat{\Delta}_{A,B}]$ inside 
the squared term, we obtain:

\begin{equation}
\begin{aligned}
    &\operatorname{MSE}(\widehat{\Delta}_{A,B}) \\
    &= \mathbb{E}\Big[
        \big(
            \widehat{\Delta}_{A,B}
            -\mathbb{E}[\widehat{\Delta}_{A,B}] \\
    &\qquad +
            \mathbb{E}[\widehat{\Delta}_{A,B}]
            -\Delta_{A,B}
        \big)^2
    \Big].
\end{aligned}
\end{equation}

Expanding the squared term gives:

\begin{equation}
\begin{aligned}
    &\operatorname{MSE}(\widehat{\Delta}_{A,B}) \\
    &= \mathbb{E}\left[
        (\widehat{\Delta}_{A,B}
        -\mathbb{E}[\widehat{\Delta}_{A,B}])^2
    \right] \\
    &\quad +2
        (\mathbb{E}[\widehat{\Delta}_{A,B}]
        -\Delta_{A,B}) \\
    &\qquad \cdot
        \mathbb{E}[
            \widehat{\Delta}_{A,B}
            -\mathbb{E}[\widehat{\Delta}_{A,B}]
        ] \\
    &\quad +
        (\mathbb{E}[\widehat{\Delta}_{A,B}]
        -\Delta_{A,B})^2.
\end{aligned}
\end{equation}

Consider the expectation in the second term:

\begin{equation}
\begin{aligned}
    &\mathbb{E}[
        \widehat{\Delta}_{A,B}
        -\mathbb{E}[\widehat{\Delta}_{A,B}]] \\
    &= \mathbb{E}[\widehat{\Delta}_{A,B}]
        -\mathbb{E}[\widehat{\Delta}_{A,B}] \\
    &= 0.
\end{aligned}
\end{equation}

Consequently, the second term is zero, leaving:

\begin{equation}
\begin{aligned}
    \operatorname{MSE}(\widehat{\Delta}_{A,B})
    &= \operatorname{Var}(\widehat{\Delta}_{A,B}) \\
    &\quad +
        [\operatorname{Bias}
        (\widehat{\Delta}_{A,B})]^2.
\end{aligned}
\label{eq:app-gap-mse-decomposition}
\end{equation}

Recall from (\ref{eq:app-fad-gap-bias}) 
that the bias of the estimated FAD gap is:

\begin{equation}
    \operatorname{Bias}(\widehat{\Delta}_{A,B})
    = b_B-b_A.
\end{equation}

Substituting this result and 
(\ref{eq:app-general-gap-variance}) into 
(\ref{eq:app-gap-mse-decomposition}) gives 
the general expression:

\begin{equation}
\begin{aligned}
    \operatorname{MSE}(\widehat{\Delta}_{A,B})
    &= \sigma_A^2+\sigma_B^2 \\
    &\quad -2\operatorname{Cov}
        (\widehat{D}_A,\widehat{D}_B) \\
    &\quad +(b_B-b_A)^2.
\end{aligned}
\label{eq:app-general-gap-mse}
\end{equation}

Under independent FAD estimates, the 
covariance term is zero. We therefore obtain:

\begin{equation}
    \boxed{
        \operatorname{MSE}(\widehat{\Delta}_{A,B})
        = \sigma_A^2+\sigma_B^2+(b_B-b_A)^2
    }.
    \label{eq:app-independent-gap-mse}
\end{equation}

Taking the square root of both sides gives:

\begin{equation}
    \boxed{
        \operatorname{RMSE}(\widehat{\Delta}_{A,B})
        = \sqrt{\sigma_A^2+\sigma_B^2+(b_B-b_A)^2}
    }.
    \label{eq:app-independent-gap-rmse}
\end{equation}

Of interest now is the relationship between 
the MSE of the individual FAD estimates 
and that of the estimated FAD gap.

For the individual FAD estimates, we have:

\begin{equation}
\begin{aligned}
    \operatorname{MSE}(\widehat{D}_A)
    &= \sigma_A^2+b_A^2, \\
    \operatorname{MSE}(\widehat{D}_B)
    &= \sigma_B^2+b_B^2.
\end{aligned}
\end{equation}

Expanding the squared bias term in 
(\ref{eq:app-independent-gap-mse}) gives:

\begin{equation}
\begin{aligned}
    \operatorname{MSE}(\widehat{\Delta}_{A,B})
    &= \sigma_A^2+\sigma_B^2+(b_B-b_A)^2 \\
    &= \sigma_A^2+\sigma_B^2
        +b_B^2-2b_Ab_B+b_A^2 \\
    &= (\sigma_A^2+b_A^2)
        +(\sigma_B^2+b_B^2) \\
    &\quad -2b_Ab_B.
\end{aligned}
\end{equation}

Therefore, under independent FAD estimates:

\begin{equation}
\begin{aligned}
    \operatorname{MSE}(\widehat{\Delta}_{A,B})
    &= \operatorname{MSE}(\widehat{D}_A) \\
    &\quad +\operatorname{MSE}(\widehat{D}_B) \\
    &\quad -2b_Ab_B.
\end{aligned}
\label{eq:app-gap-individual-mse-relation}
\end{equation}

Notice that the MSE of the estimated FAD 
gap is not simply the sum of the individual 
FAD estimation MSEs when both estimators 
are biased. If the individual biases have 
the same sign, then $b_Ab_B>0$, and the 
last term in 
(\ref{eq:app-gap-individual-mse-relation}) 
is negative. Conversely, if the individual 
biases have opposite signs, then $b_Ab_B<0$, 
and the last term is positive.

These results show why it is of interest 
to evaluate the estimation error of the 
FAD gap separately from the estimation 
errors of the individual FAD values.

Furthermore, recall from 
Appendix~\ref{app:reversal-condition} that 
a ranking reversal depends on both the 
magnitude and the direction of the gap 
error. Since MSE does not account for 
the direction of individual errors, a 
reduction in the MSE of the estimated 
FAD gap does not necessarily imply a 
reduction in the probability of ranking 
reversal.

We examine this relationship further in 
the following section.

\subsection{Estimation Accuracy versus Ranking Reliability}
\label{app:ranking-reliability}

We use zero tie tolerance for the reversal probability
and counterexample derived below. The resulting upper
bound also applies with positive tie tolerance, since
every reversal counted with positive tolerance is also
a reversal at zero tolerance. From
Appendix~\ref{app:reversal-condition}, for
$\Delta_{A,B}\neq 0$ the zero-tolerance reversal
condition is:

\begin{equation}
    e_{A,B}\operatorname{sgn}(\Delta_{A,B})
    <-|\Delta_{A,B}|.
\end{equation}

Consequently, the probability of a ranking reversal
can be expressed as:

\begin{equation}
\begin{aligned}
    P_{\mathrm{rev}}
    = \mathbb{P}\Big(
        e_{A,B}\operatorname{sgn}(\Delta_{A,B})
        <-|\Delta_{A,B}|
    \Big).
\end{aligned}
\label{eq:app-reversal-probability}
\end{equation}

In contrast, from Appendix~\ref{app:gap-variance},
the MSE of the estimated FAD gap is given by:

\begin{equation}
\begin{aligned}
    \operatorname{MSE}(\widehat{\Delta}_{A,B})
    &= \mathbb{E}\left[
        (\widehat{\Delta}_{A,B}-\Delta_{A,B})^2
    \right] \\
    &= \mathbb{E}[e_{A,B}^2].
\end{aligned}
\end{equation}

Notice that when calculating MSE, the direction
of the error is not taken into consideration,
since each error is squared. However, from
(\ref{eq:app-reversal-probability}), the probability
of a ranking reversal depends on both the
magnitude and direction of the error.

To demonstrate this, consider two estimators,
denoted by superscripts $(1)$ and $(2)$.
Without loss of generality, suppose that:

\begin{equation}
    \Delta_{A,B}>0.
\end{equation}

Furthermore, suppose that the individual estimation
errors of the first estimator are constants
given by:

\begin{equation}
\begin{aligned}
    e_A^{(1)} &= a, \\
    e_B^{(1)} &= a+h,
\end{aligned}
\end{equation}

where $a>0$ and $h>0$. From
(\ref{eq:app-fad-gap-error}), the gap error
of the first estimator is:

\begin{equation}
\begin{aligned}
    e_{A,B}^{(1)}
    &= e_B^{(1)}-e_A^{(1)} \\
    &= (a+h)-a \\
    &= h.
\end{aligned}
\end{equation}

Therefore, the estimated gap is given by:

\begin{equation}
\begin{aligned}
    \widehat{\Delta}_{A,B}^{(1)}
    &= \Delta_{A,B}+e_{A,B}^{(1)} \\
    &= \Delta_{A,B}+h.
\end{aligned}
\end{equation}

Since both $\Delta_{A,B}$ and $h$ are positive,
the estimated gap is also positive. Consequently,
the first estimator gives the correct ordering
of the two populations.

Now consider the second estimator, whose
individual estimation errors are constants
given by:

\begin{equation}
\begin{aligned}
    e_A^{(2)} &= c, \\
    e_B^{(2)} &= 0,
\end{aligned}
\end{equation}

where $a>c$, $h>c$, and $c>\Delta_{A,B}$.

The gap error of the second estimator is:

\begin{equation}
\begin{aligned}
    e_{A,B}^{(2)}
    &= e_B^{(2)}-e_A^{(2)} \\
    &= 0-c \\
    &= -c.
\end{aligned}
\end{equation}

Consequently, the estimated gap is:

\begin{equation}
\begin{aligned}
    \widehat{\Delta}_{A,B}^{(2)}
    &= \Delta_{A,B}+e_{A,B}^{(2)} \\
    &= \Delta_{A,B}-c.
\end{aligned}
\end{equation}

Since $c>\Delta_{A,B}$, we have:

\begin{equation}
    \widehat{\Delta}_{A,B}^{(2)}<0.
\end{equation}

Therefore, the second estimator results in a
ranking reversal.

Let us now compare the estimation accuracy
of these two estimators. For population $A$,
since $0<c<a$, we have:

\begin{equation}
\begin{aligned}
    |e_A^{(2)}|
    &= c \\
    &< a \\
    &= |e_A^{(1)}|.
\end{aligned}
\end{equation}

Similarly, for population $B$, we have:

\begin{equation}
\begin{aligned}
    |e_B^{(2)}|
    &= 0 \\
    &< a+h \\
    &= |e_B^{(1)}|.
\end{aligned}
\end{equation}

Thus, the second estimator gives smaller
individual estimation errors for both
populations.

Furthermore, since $c<h$, the absolute
error in the estimated gap is also smaller
for the second estimator:

\begin{equation}
\begin{aligned}
    |e_{A,B}^{(2)}|
    &= |-c| \\
    &= c \\
    &< h \\
    &= |e_{A,B}^{(1)}|.
\end{aligned}
\end{equation}

Since the errors in this example are constants,
the corresponding gap MSEs are given by:

\begin{equation}
\begin{aligned}
    \operatorname{MSE}
        (\widehat{\Delta}_{A,B}^{(1)})
    &= h^2, \\
    \operatorname{MSE}
        (\widehat{\Delta}_{A,B}^{(2)})
    &= c^2.
\end{aligned}
\end{equation}

Consequently:

\begin{equation}
    \operatorname{MSE}
        (\widehat{\Delta}_{A,B}^{(2)})
    <
    \operatorname{MSE}
        (\widehat{\Delta}_{A,B}^{(1)}).
\end{equation}

However, the first estimator always gives
the correct ordering, whereas the second
estimator always gives the incorrect ordering.
Therefore:

\begin{equation}
\begin{aligned}
    P_{\mathrm{rev}}^{(1)} &= 0, \\
    P_{\mathrm{rev}}^{(2)} &= 1.
\end{aligned}
\end{equation}

This example demonstrates that even when the
estimation errors of both individual FAD values
and the estimated FAD gap are reduced, the
probability of a ranking reversal need not
decrease.

Although gap MSE does not determine the
probability of a ranking reversal, we can
use it to obtain an upper bound on this
probability.

Recall that a necessary condition for a
ranking reversal is:

\begin{equation}
    |e_{A,B}|>|\Delta_{A,B}|.
\end{equation}

Therefore:

\begin{equation}
    P_{\mathrm{rev}}
    \leq
    \mathbb{P}(|e_{A,B}|>|\Delta_{A,B}|).
\end{equation}

Squaring both sides of the inequality inside
the probability gives:

\begin{equation}
    P_{\mathrm{rev}}
    \leq
    \mathbb{P}(e_{A,B}^2>\Delta_{A,B}^2).
\end{equation}

Since $e_{A,B}^2$ is non-negative, and
$\Delta_{A,B}^2>0$, we can apply Markov's
inequality to obtain:

\begin{equation}
\begin{aligned}
    P_{\mathrm{rev}}
    &\leq \frac{\mathbb{E}[e_{A,B}^2]}
        {\Delta_{A,B}^2} \\
    &= \frac{
        \operatorname{MSE}(\widehat{\Delta}_{A,B})
    }{
        \Delta_{A,B}^2
    }.
\end{aligned}
\end{equation}

Furthermore, since a probability cannot
exceed one, we obtain:

\begin{equation}
    \boxed{
        P_{\mathrm{rev}}
        \leq
        \min\left\{
            1,
            \frac{
                \operatorname{MSE}
                    (\widehat{\Delta}_{A,B})
            }{
                \Delta_{A,B}^2
            }
        \right\}
    }.
    \label{eq:app-reversal-probability-bound}
\end{equation}

Under independent FAD estimates, substitution
of (\ref{eq:app-independent-gap-mse}) into
(\ref{eq:app-reversal-probability-bound}) gives:

\begin{equation}
    P_{\mathrm{rev}}
    \leq
    \min\left\{
        1,
        \frac{
            \sigma_A^2+\sigma_B^2+(b_B-b_A)^2
        }{
            \Delta_{A,B}^2
        }
    \right\}.
\end{equation}

Notice that although reducing the gap MSE
reduces or leaves unchanged the upper bound
in (\ref{eq:app-reversal-probability-bound}),
it does not necessarily reduce the actual
probability of a ranking reversal.

Furthermore, when the true FAD gap is small
relative to the gap RMSE, this upper bound
may simply be one, in which case it provides
no useful restriction on the probability
of a ranking reversal.

These results are of interest when interpreting
the ranking experiments in the main paper.
For the six unequal recording budget comparisons,
recording-level bootstrap correction reduces
the gap RMSE by approximately 44--51\% relative
to ordinary FAD. However, this does not always
result in a reduction in the ranking reversal
rate.

One possible explanation for this observation
is that the bias in the original estimated gap
may have been in the same direction as the
true gap. Reducing this bias can therefore
remove a contribution that previously favoured
the correct ordering.

For this reason, when comparing FAD estimators,
we recommend evaluating not only the accuracy
of the individual FAD estimates, but also
the accuracy of the estimated FAD gaps and
the resulting ranking reversal rates when
known population targets are available.

In practical comparisons where these population
targets are unknown, small differences between
estimated FAD values should be interpreted
with caution, even when a bias correction
procedure has been applied.

\end{document}